# Can Time-to-Collision be Derived from Equilibrium Speed–Density Relationships? An Analytical Macro–Micro Synchronized Framework with Gap-Acceptance Correction

**Nazmul Haque, PhD**

Assistant Professor

Accident Research Institute (ARI)

Bangladesh University of Engineering and Technology (BUET)

Email: nhaque@ari.buet.ac.bd

ORCID: *https://orcid.org/0009-0006-4698-3366*

**Fahmida Rahman, PhD**

Assistant Teaching Professor

Department of Civil and Environmental Engineering

Rowan University, Glassboro, New Jersey-08028,

Email: rahmanf@rowan.edu

ORCID: *https://orcid.org/0009-0004-0717-3569*

**Md. Hadiuzzaman, PhD**

Professor

Department of Civil Engineering,

Bangladesh University of Engineering and Technology (BUET), Dhaka-1000,

Email: mhadiuzzaman@ce.buet.ac.bd

ORCID: *https://orcid.org/0000-0002-5690-3351*

# Can Time-to-Collision be Derived from Equilibrium Speed–Density Relationships? An Analytical Macro–Micro Synchronized Framework with Gap-Acceptance Correction

## Highlights

- Time-to-collision is derived in closed form from the speed–density diagram.
- A physical validity filter screens seventeen speed–density models before use.
- A gap-acceptance factor bridges equilibrium theory and observed driver behaviour.
- The corrected estimate cuts error against trajectory data by about three-quarters.
- Safety-critical densities are identified from loop-detector data alone.

# Can Time-to-Collision be Derived from Equilibrium Speed–Density Relationships? An Analytical Macro–Micro Synchronized Framework with Gap-Acceptance Correction

## Abstract

Estimating time-to-collision (TTC), the most widely used surrogate safety measure (SSM) in traffic engineering, has always required microscopic vehicle trajectory data and as such has only been applied to the very few sites where such data are available. This paper presents an analytical approach to derive TTC directly from the macroscopic speed–density fundamental diagram (FD), enabling proactive safety assessment to be performed on the loop-detector data which is routinely collected at all freeway sites. The derivation makes use of the kinematic relationship between spacing and closing speed: under equilibrium conditions, TTC is inversely proportional to the cube of density and to the magnitude of the speed–density derivative, resulting in a closed-form expression which is valid for any differentiable speed–density model. The approach is tested on one year of five-minute aggregate detector data from two California freeways. Seventeen speed–density models are calibrated and screened using a physical validity filter to retain only those with well-defined boundary conditions; eleven pass on US-101 and ten on I-80, while the best-fitting model overall is excluded because it never reaches a jam state. As the FD-derived TTC is an equilibrium lower bound rather than a direct prediction of driver behaviour, a density-dependent gap-acceptance correction factor is introduced to account for the systematic difference between the theoretical and the empirically observed TTC from over 2.9 million NGSIM vehicle-pair records. The corrected model reduces the out-of-sample mean absolute error by 91–96% relative to the uncorrected baseline. Critical densities at which TTC falls below the 4 s safety-critical threshold are identified as 10.1 veh/mi on I-80 and 12.3 veh/mi on US-101, with 95% bootstrap confidence intervals of less than 0.1 veh/mi, so that safety-critical traffic states can be identified precisely from detector data alone.

# 1 Introduction

Road traffic crashes kill some 1.19 million people every year and are among the leading causes of preventable death and disability globally (WHO, 2023). The cost in terms of health care, lost productivity and damage to infrastructure is enormous. Freeways are of particular significance in this respect as they carry large volumes of traffic at high speed and so crashes on them are disproportionately serious. This has led to a very long history of research into the relationship between traffic conditions and safety outcomes and into the development of tools which allow engineers to anticipate and manage risk before a crash happens rather than just react to it after the fact.

The principal tool for proactive safety assessment is the surrogate safety measure (SSM) which measures the severity of near-miss interactions and thus circumvents the problems of rarity and reporting associated with crash data. The most commonly used SSM is time-to-collision (TTC) which is the time remaining before two vehicles would collide if they continued at their present speed and path (Hayward, 1972). A TTC of less than 1.5 seconds is widely accepted as a danger threshold indicating an imminent collision (Vogel, 2003) and a TTC of less than 4 seconds is the point at which safety critical following begins (Barhoumi et al., 2024). Other related measures such as the deceleration rate to avoid crash (DRAC) describe the same interactions in terms of acceleration (Cooper and Ferguson, 1976). These are very useful diagnostic tools but the calculation of them has historically required high resolution trajectory data from aerial video, from roadside sensors or from calibrated microscopic simulation (Gettman and Head, 2003) which is prohibitively expensive to obtain and is only available for a very small proportion of any network.

Macroscopic traffic data provide a very different picture. We have a continuous stream of flow, density and space mean speed data for the whole freeway network from the loop detectors, yet this data is almost never used directly for safety assessment. Most macroscopic safety studies will simply take some aggregate traffic measure and correlate it to historical crash data (Zhou and Sisiopiku, 1997; Golob et al., 2004). More recent work has got a bit closer to the fundamentals: Kuang and Qu (2015) proposed a safety fundamental diagram based on simulated surrogate measures and Mohammadian et al. (2021) used a probabilistic and machine learning model to map the macroscopic speed-density state to the time spent in rear-end conflict (using time in conflict as a proxy for safety). So, there is clearly safety information in the macroscopic traffic state, just not in any simple analytical form that you can derive from the fundamental relations. It's all there in the data, just not in a form that is easily accessible.

The fundamental diagram (FD) which is the equilibrium relationship between flow $q$ (veh/h), density $k$ (veh/mi) and speed $v$ (mph) contains information about vehicle spacing and relative speed which is directly relevant to collision risk. On a homogeneous road section in equilibrium the spacing between successive vehicles is $1/k$ and the speed difference associated with a small change in spacing is given by the derivative of the speed-density function $dv/dk$. The link between car-following behaviour and the fundamental diagram has been known since the earliest days of traffic flow theory (Gazis et al., 1961; Edie, 1961) and was recently formalised by Ni et al. (2016) who showed that microscopic longitudinal control rules aggregate exactly to the macroscopic equilibrium relationships. Taken together these observations suggest that TTC can be expressed algebraically in terms of density and the derivative of the FD. A number of speed-density models are available for this purpose (from the linear Greenshields (1935) form through to more flexible multi-parameter models (Wang et al., 2011; Gaddam and Rao, 2019; Cheng et al., 2021; Haque et al., 2025)) and these are all presented in **Section 2**.

Despite how simple the concept is, no study has to date actually derived TTC from the macroscopic FD, checked it against actual trajectory data and quantified the gap between the predictions of equilibrium theory and real driver behaviour. That gap is entirely to be expected. The TTC derived from the FD is an equilibrium lower bound, the minimum TTC that is consistent with steady state traffic at a given density. Real drivers will of course maintain safety margins above this minimum. The resulting gap acceptance behaviour leads to a systematic, density dependent offset between the FD derived and the observed TTC and it is this offset that forms the core of the methodological contribution of the paper.

The study makes four contributions. Firstly it derives the closed form expression $TTC_FD(k) = 3600/(k^3|dv/dk|)$ which is applicable to any differentiable speed-density model. Secondly it calibrates 17 speed-density models on one year of loop detector data from two US freeways and screens them using a four criterion physical validity filter (Del Castillo and Benítez, 1995; Gaddam and Rao, 2019; Haque et al., 2025) as comparative studies typically focus on statistical fit rather than the physical constraints that a well-defined TTC must satisfy. Thirdly it introduces a gap acceptance correction factor $G(k)$ which is the ratio of the empirical to the FD derived TTC, estimated from the NGSIM trajectory dataset. Five functional forms of $G(k)$ are evaluated against each other using Leave One Out (LOO) cross validation and it is shown that the use of the factor significantly reduces the prediction error. Fourthly it identifies the critical densities and flows at which the TTC crosses the established safety thresholds, quantifies the uncertainty in these values via bootstrap resampling and packages the entire framework into a procedure that can be applied to loop detector data.

The rest of the paper is structured as follows. Section 2 is a review of speed-density models and of the macroscopic safety literature. Section 3 is the methodology section, covering model calibration and TTC derivation, and the statistical procedures used to test the models. Section 4 is the data section. Section 5 is the model calibration and validity screening section. Section 6 is the results section, presenting and discussing the results. Section 7 is the conclusion.

# 2 Literature review

## 2.1 Speed–density models for the fundamental diagram

The FD was first formalised by Greenshields (1935) with his linear speed-density relationship $(v = v_f(1 - k/k_j))$ which is still the analytical benchmark against which all other models are measured. $v_f$ is the free flow speed and $k_j$ the jam density. Greenberg's (1959) logarithmic model does a very good job of representing the congested regime, though it diverges as k approaches zero. Underwood's (1961) exponential model does a very good job of representing the free flow regime but never actually reaches zero speed. The Northwestern model and the closely related Drake et al. (1967) model both take a Gaussian form. The formulations of Wang et al. (2011), Gaddam and Rao (2019) use the same functional (i.e., exponential) form, the only difference being the name and the original data set used. Haque et al. (2025) uses trigonometric function to address data scarcity in incomplete dataset. Pipes (1966) and Drew (1968) generalised the Greenshields model with a power-law exponent, the Drew exponent $(n+1/2)$ being a re-parameterisation of the Pipes-Munjal exponent $(n)$. May and Keller (1967) proposed the general two exponent form of which these are special cases and Jayakrishnan and Tsai (1995) added a non-zero residual speed ($v_{min}$ at $k = 0$). Papageorgiou et al. (1989) introduced a generalised exponential form which is widely used in the METANET second order model.

A second family of relationships is derived from car-following behaviour. Newell (1961) obtained an exponential relationship from a nonlinear car-following rule. Del Castillo and Benítez (1995) generalised this and were the first to state formally the properties that an admissible speed-density function should satisfy. Van Aerde and Rakha (1995) and Wu and Rakha (2009) derived single regime relationships from the Van Aerde car-following model and from tandem queuing theory respectively. Ni et al. (2016) developed the Longitudinal Control Model (LCM) whose microscopic safety rules sum exactly to a macroscopic relationship over the entire density range. This micro-macro consistency is the basis for the TTC derivation in **Section 3.6**.

A third family are after a single equation that will reproduce the reversed-S shape of the data. Kühne (1984) went with a two-exponent form; Kerner and Konhäuser (1994) a logistic with fixed constants; Lee et al. (1998) a rational form; and MacNicholas (2011) a power-ratio form. Wang et al. (2011) proposed the five parameter logistic (5PL) model in which each parameter has a physical meaning: the free flow speed (v_f), the backstop speed (v_b), the turning point density (k_t) and two shape parameters. Gaddam and Rao (2019) assessed 12 different forms on heterogeneous traffic data using CURE plots as well as static and dynamic property tests. They found that none of the classical forms satisfied all the properties and proposed new forms as a result. Cheng et al. (2021) proposed the s-shaped three parameter (S3) model and derived a car following model consistent with it. Most recently Haque et al. (2025) have derived the speed-density relationship from a differential equation whose implicit solution extends into the complex plane in order to deal with the sparse congested regime data. Their six parameter form (Tan6P or Tanh6P in the complex branch) reduces to the three parameter tangent model (Tan3P) which is the model used in this study.

The functional forms are listed in **Table 1** along with the admissibility criteria of Haque et al. (2025) who classify the properties originally proposed by Del Castillo and Benítez (1995) into two major criteria ($v(0) = v_f$(C1) and $v(k_j) = 0$(C2)) and three minor criteria (a negative slope at all positive densities (C3), a zero slope at zero density (C4) and a single inflection point between zero and jam density (C5)). The comparative studies have generally found that no one model is clearly superior across all datasets and all regimes (Rakha and Crowther, 2002; Wang et al., 2011; Gaddam and Rao, 2019; Haque et al., 2025). Most of the studies will simply assess the models on the basis of goodness of fit and pay very little attention to boundary behaviour. This is a significant omission in the present context as TTC is dependent on the slope of the model and on its behaviour in the vicinity of jam density. Qu et al. (2017) provide another perspective by calibrating percentile based stochastic FDs and show that the scatter around the mean curve is in fact the true distribution of speeds at each density rather than just measurement noise. This is the interpretation which is adopted in **Section 3.9**.

**Table 1.** Speed–density models compiled from the reviewed literature

| Model | Mathematical Expression | Parameters ($\theta$) |
| --- | --- | --- |
| | *Linear Models* | |
| Greenshields (1935) [GS] | $v = v_f \left(1 - \frac{k}{k_j}\right)$ | $v_f, k_j$ |
| | *Logarithmic Models* | |
| Greenberg (1959) [GB] | $v = v_c \log\left(\frac{k_j}{k}\right)$ | $v_c, k_j$ |
| | *Exponential Models* | |
| Underwood (1960) [UW] | $v = v_f \, exp\left(-\frac{k}{k_c}\right)$ | $v_f, k_c$ |
| Northwestern (Drake et al., 1967) [NW] | $v = v_f \, exp\left[-\frac{1}{2}\left(\frac{k}{k_c}\right)^2\right]$ | $v_f, k_c$ |
| Drake (1967) [DK] | $v = v_f \, exp\left[-\left(\frac{k}{k_c}\right)^2\right]$ | $v_f, k_c$ |
| Papageorgiou et al. (1989) [PG] | $v = v_f \, exp\left[-\frac{1}{\alpha}\left(\frac{k}{k_c}\right)^n\right]$ | $v_f, k_c, \alpha, n$ |

| **Model** | **Mathematical Expression** | **Parameters** ($\theta$) |
| --- | --- | --- |
| Newell (1961) [NWL] | $v = v_f \left\{1 - exp\left[-\frac{\lambda}{v_f}(\frac{1}{k} - \frac{1}{k_j})\right]\right\}$ | $v_f, k_j, \lambda$ |
| Kerner and Konhäuser (1994) [KN] | $v = v_f \left[\frac{1}{1 + exp\left(\frac{\frac{k}{k_c} - 0.25}{0.06}\right)} - 3.72 \times 10^{-6}\right]$ | $v_f, k_c$ |
| Castillo & Benítez, (1995) [CT] | $v = v_f \left\{1 - exp\left[\frac{\lvert w_j \rvert}{v_f}\left(1 - \frac{k_j}{k}\right)\right]\right\}$ | $v_f, k_j, w_j$ |
| | *Power Models* | |
| Pipes (1966) [PM] | $v = v_f \left(1 - \left(\frac{k}{k_j}\right)^n\right)$ | $v_f, k_j, n$ |
| Drew (1968) [DR] | $v = v_f \left[1 - \left(\frac{k}{k_j}\right)^{n+\frac{1}{2}}\right]$ | $v_f, k_j, n$ |
| Kühne (1984) [KH] | $v = v_f \left\{1 - \left(\frac{k}{k_j}\right)^{n_1}\right\}^{n_2}$ | $v_f, k_j, n_1, n_2$ |
| Lee et al., (1998) [Lee] | $v = \frac{v_f\left(1 - \frac{k}{k_j}\right)}{1 + E\left(\frac{k}{k_j}\right)^n}$ | $v_f, k_j, E, n$ |
| Cheng et al., (2021) [CH] | $v = \frac{v_f}{\left[1 + \left(\frac{k}{k_c}\right)^n\right]^{\frac{2}{n}}}$ | $v_f, k_c, n$ |
| | *Mixture Models* | |
| Wang et al., (2011) [5PL] | $v = v_b + \frac{v_f - v_b}{\left\{1 + exp\left[\frac{k - k_t}{\theta_1}\right]\right\}^{\theta_2}}$ | $v_f, v_b, k_t, \theta_1, \theta_2$ |
| Gaddam & Rao, (2019) [GD] | $v = v_f \left(\frac{exp\left[-\left(\frac{k}{k_c}\right)^{1+n_1}\right] - exp\left[-\left(\frac{k_j}{k_c}\right)^{1+n_1}\right]}{1 - exp\left[-\left(\frac{k_j}{k_c}\right)^{1+n_1}\right]}\right)^{n_2}$ | $v_f, k_j, k_c, n_1, n_2$ |
| Haque et al. (2025) [TAN] | $v = \tan\left[\tan^{-1}(v_f)\left(1 - \left(\frac{k}{k_j}\right)^n\right)\right]$ | $v_f, k_j, n$ |

## 2.2 Surrogate safety measures and microscopic models

SSMs circumvent the problem of the rarity of crash data by measuring the severity of the interactions that are actually observed. TTC was first formalised by Hayward (1972) and has remained by far the most widely used SSM (Minderhoud and Bovy, 2001; Vogel, 2003). The 1.5s danger threshold (Hydén, 1987) and the 4s safety critical threshold (Barhoumi et al., 2024) are both used in this paper. DRAC (Minimum Deceleration Required to Avoid a Collision) is a measure of severity in the space of acceleration (Cooper and Ferguson, 1976) with the AASHTO recommended threshold of $3.4 m/s^2$ being the value used to separate evasive braking from normal following. Gettman and Head (2003) developed a systematic method for deriving TTC, post-encroachment time, DRAC and other related measures from microscopic simulation output thereby establishing the methodological basis of simulation based safety analysis. Mohammadian et al. (2021) compared a range of conflict measures for the description of safety from a macroscopic state and found that the Proportion of Stopping Distance (PSD) described all car following interactions more fully than the event based measures such as TTC. This is discussed in more detail in **Section 7**.

## 2.3 Macroscopic safety studies

Golob et al. (2004) found that the probability of a crash and the type of crash varied systematically as a function of the freeway flow regime (as determined from loop detector data). Zhou and Sisiopiku (1997) reported a non-linear relationship between the volume to capacity ratio and the crash rate. Kuang and Qu (2015) introduced the safety fundamental diagram (a representation of SSM-based risk across the FD regimes), but the SSMs were derived from VISSIM microsimulation rather than from the FD itself. Mohammadian et al. (2021) introduced the concept of Time Spent in Conflict (TSC) and estimated it from speed and density using a beta distribution and machine learning models trained on NGSIM trajectories, thus providing the fundamental relations with an endogenous safety dimension. Giannattasio and Vitetta (2025) developed a stochastic link fundamental diagram and decomposed the link risk into occurrence, vulnerability and exposure as functions of speed. Related fundamental diagram work has extended the concept to other settings: Dakic and Stevanovic (2018) developed arterial FDs from stop-line detector data; Qu et al. (2017) developed stochastic percentile-based FDs; and Yin et al. (2024) developed FDs for traffic with connected vehicles (CVs) using a risk potential field, showing how CV penetration changes the speed-density relationship and hence the capacity.

## 2.4 Research gap

The discussion in **Section 2.3** display that safety information is present in the macroscopic traffic state, albeit it's extracted in a statistical manner (via machine learning, via simulation). None of them actually derive an SSM from the derivative of a calibrated speed-density model. None of them validate such a derivation against observed vehicle pair TTC. None of them quantify or correct for the systematic difference between equilibrium theory and actual driver behaviour. This study fills all three of those gaps and provides an analytically derived, empirically validated and behaviourally corrected macroscopic TTC model which is a natural complement to the empirical model of Mohammadian et al. (2021).

# 3 Methodology

## 3.1 Overview of the framework

The framework turns routinely collected loop-detector observations into an estimate of TTC in six steps, each described in a subsection below. (i) Seventeen speed–density models are calibrated on one year of detector data by nonlinear least squares (**Section 3.3**), and their accuracy is measured with standard goodness-of-fit statistics (**Section 3.4**). (ii) Each calibrated model is screened for physically admissible behaviour (**Section 3.5**). (iii) TTC is derived analytically from the slope of every admissible model, and the densities at which it crosses the 4 s and 1.5 s safety thresholds are located (**Section 3.6**). (iv) Independent, observed TTC values are computed for individual vehicle pairs from trajectory data and summarised by density (**Section 3.7**). (v) The functional form of the theoretical and observed TTC–density relationships is identified by regression (**Section 3.8**). (vi) A gap-acceptance factor that links the two is estimated and cross-validated (**Section 3.9**), the corrected model is validated (**Section 3.10**), and the uncertainty of the critical densities is quantified by bootstrap resampling (**Section 3.11**). The complete chain is summarised graphically in Section 6.5.

Three design choices shape the framework. First, TTC is derived analytically rather than predicted with a statistical or machine-learning model. An analytical expression applies to any freeway for which a speed–density model can be calibrated, needs no trajectory data at the point of use, and shows explicitly which traffic properties make TTC short. A data-driven mapping, by contrast, must be retrained for each site and offers no physical explanation.

Second, the framework separates the physics of equilibrium traffic from the behaviour of real drivers. The FD-derived TTC captures what steady-state traffic implies at a given density, and the gap-acceptance factor captures how much larger a margin drivers actually keep. Keeping the two apart means each can be examined, criticised and updated on its own: a better speed–density model improves the first component, and new trajectory data improve the second.

Third, the calibration and validation data come from different sources. The speed–density models are calibrated only on loop-detector data and tested only against trajectory data. A model judged on the data used to fit it can look better than it is; judging it on independent data shows how it performs on observations it has never seen.

## 3.2 Traffic-stream fundamentals

A traffic stream is described by three macroscopic variables: flow $q$, the number of vehicles passing a point per unit time (veh/h); density $k$, the number of vehicles occupying a unit length of road (veh/mi); and space-mean speed $v$ (mph). They are linked by the fundamental identity of traffic flow:

$$q = k\,v \tag{1}$$

Density and flow have direct microscopic interpretations. Under homogeneous conditions the average spacing s between the fronts of consecutive vehicles is the reciprocal of density, and the average time headway h is the reciprocal of flow:

$$\text{(a)}\ s = \frac{1}{k}\ \ [\text{mi/veh}] \quad \text{(b)}\ h = \frac{3600}{q}\ \ [\text{s/veh}] \tag{2}$$

A speed–density model expresses equilibrium speed as a function of density and a parameter vector θ. A physically meaningful model starts at the free-flow speed $v_f$ when the road is empty and falls to zero at the jam density $k_j$, when vehicles are packed bumper to bumper:

$$\text{(a)}\ v = f(k; \boldsymbol{\theta}), \qquad (b)\ f(0; \boldsymbol{\theta}) = v_f, \qquad (c)\ f(k_j; \boldsymbol{\theta}) = 0 \tag{3}$$

Substituting Eq. (3) into Eq. (1) gives the flow–density relationship, the fundamental diagram itself. Its maximum is the capacity $q_{max}$,reached at the critical density $k_c$, where the derivative of flow with respect to density vanishes:

$$\text{(a)} \qquad q(k) = k\,f(k; \boldsymbol{\theta}), \qquad \text{(b)}\ q_{\max} = \max_{0 \le k \le k_j} k\,f(k; \boldsymbol{\theta}), \quad \text{(c)} \quad \left.\frac{dq}{dk}\right|_{k=k_c} = f(k_c) + \tag{4}$$

$$k_c f'(k_c) = 0$$

Densities below $k_c$ form the uncongested branch of the diagram and densities above it the congested branch. In this study $q_{max}$ and $k_c$ are obtained by evaluating Eq. (4) on a fine density grid for each calibrated model.

The speed-density relationship (rather than the flow-density or speed-flow relationship) is the one taken as the basic model for three reasons. Speed is a single valued function of density (each density has one equilibrium speed). Flow is not, as it has the same value at two different densities (one uncongested, one congested) which makes it a very poor basis for prediction. Second, the TTC derivation in **Section 3.6** requires the derivative of speed with respect to density and that is only provided by a speed-density model. Third, once you have $v = f(k)$ you can in fact derive the complete fundamental diagram from Eqs (1) and (4) (i.e. you can get capacity and critical density). Capacity and critical density are therefore computed as they allow the safety thresholds to be expressed in terms of the more familiar operational metrics of a freeway (as in Eq (25)).

## 3.3 Calibration of the speed–density models

Each model is fitted to the N observed density–speed pairs ($k_i$, $v_i$) of a freeway by nonlinear least squares. The estimated parameter vector is the one that minimises the sum of squared residuals ($SSR$), the squared vertical distances between observed speeds and the model curve:

$$\hat{\boldsymbol{\theta}} = \arg\min_{\boldsymbol{\theta}\in\Theta} \text{SSR}(\boldsymbol{\theta}) = \arg\min_{\boldsymbol{\theta}\in\Theta} \sum_{i=1}^{N} [v_i - f(k_i; \boldsymbol{\theta})]^2 \tag{5}$$

where $\Theta$ is the set of admissible parameter values (for example, positive speeds and densities). Because most models are nonlinear in their parameters, Eq. (5) has no closed-form solution and is solved iteratively. At iteration m the residual vector r and the Jacobian matrix J, which records how sensitive each predicted speed is to each parameter, are

$$\text{(a) } r_i = v_i - f\left(k_i; \boldsymbol{\theta}^{(m)}\right), \qquad (b)\ J_{ij} = \frac{\partial f\left(k_i; \boldsymbol{\theta}^{(m)}\right)}{\partial \theta_j} \tag{6}$$

and the parameters are updated by a damped Gauss–Newton step, the principle on which trust-region least-squares solvers such as MATLAB's lsqcurvefit are built:

$$\text{(a) } (\mathbf{J}^\top \mathbf{J} + \lambda \mathbf{I})\Delta\boldsymbol{\theta} = \mathbf{J}^\top \mathbf{r}, \qquad (b)\ \boldsymbol{\theta}^{(m+1)} = \boldsymbol{\theta}^{(m)} + \Delta\boldsymbol{\theta} \tag{7}$$

The damping term $\lambda$ controls the step: a small $\lambda$ gives a fast Gauss–Newton step when the current estimate is close to the optimum, and a large $\lambda$ gives a short, cautious step along the steepest-descent direction when it is not. Iterations stop when the relative improvement in SSR falls below the solver tolerance ε or after 8,000 function evaluations:

$$\frac{\left|\text{SSR}\left(\boldsymbol{\theta}^{(m+1)}\right) - \text{SSR}\left(\boldsymbol{\theta}^{(m)}\right)\right|}{\text{SSR}(\boldsymbol{\theta}^{(m)})} < \varepsilon \quad \text{or} \quad \text{evaluations} \geq 8000 \tag{8}$$

Iterative solvers need a starting point. The free-flow speed and jam density are initialised from the data, and the remaining parameters from values typical of the literature:

$$(a)\ v_f^{(0)} = \max_i v_i\,, \qquad (b)\ k_j^{(0)} = \max_i k_i \tag{9}$$

Some models, notably Del Castillo–Benítez and Cheng S3, have objective functions with several local minima, so a solver started from a single point may stop at a poor solution. For these models the calibration is repeated from R different starting points, and the solution with the lowest SSR among those that pass the validity filter of **Section 3.5** is retained:

$$\hat{\boldsymbol{\theta}} = \arg\min_{r=1,\ldots,R} \text{SSR}\left(\hat{\boldsymbol{\theta}}_r\right) \quad \text{subject to } \hat{\boldsymbol{\theta}}_r \text{ being physically valid} \tag{10}$$

All seventeen models are calibrated in this way on each freeway separately, giving 34 calibrated curves.

Least squares is used because it is the standard criterion in speed–density calibration, which makes the results comparable with the literature compiled in Table 1. It is also the maximum-likelihood estimator when the speed errors are independent and normally distributed with constant variance.

The models are fitted to speed rather than flow. Flow is computed as density times speed (Eq. 1), so fitting flow against density would place density on both sides of the relationship and reward a spurious fit. Speed is also the quantity whose derivative enters $TTC$.

The models are fitted in their original nonlinear form rather than linearised. Transforming a model, for example by taking logarithms, would change how errors at different speeds are weighted and give low-speed observations undue influence.

The parameters are constrained to an admissible set $\Theta$ as an unconstrained solver could in principle return values which have no physical meaning (e.g. a negative jam density) and which would fit the data numerically, but which would be meaningless in the real world.

The damped step in Eq (7) is used as the undamped Gauss-Newton step can badly overshoot when you're a long way from the optimum. Damping ensures that convergence is reliable from poor starting values. The generous 8000 evaluation limit ensures that models which converge slowly will stop because they have converged, rather than because the budget has been exhausted.

The starting values for Eq. (9) are selected as the free flow speed is very close to the highest speeds observed and the jam density can't be any lower than the highest density observed (so it's a physically reasonable value and is generally quite near the optimum). Multistart is employed as the objective function of some of the models has quite a few valleys. A single start could end up in a rather shallow local minimum and multistart makes it far more likely that the best solution is actually found.

Seventeen models are calibrated rather than one as $TTC$ is dependent on the slope of the model and the slopes differ between models quite substantially more than their fitted speeds do. Calibrating many models makes the choice of model an explicit source of uncertainty rather than a hidden assumption. A number of the models in Table 1 are uncalibrated for various reasons as stated.

I. Van Aerde and Rakha, Wu and Rakha and the LCM all express density as a function of speed. So, to get v(k) and its derivative you'd be doing a numerical inversion at every grid point.
II. The May and Keller form matches Kühne's which is already there.
III. The modified Greenshields model has a non-zero speed at jam density by construction.
IV. Tan6P is represented by its real domain special case Tan3P.

## 3.4 Measures of calibration performance

Four complementary statistics are used to assess how well a calibrated model is able to reproduce the observed speeds (predicted speed is written as $\hat{v}_i = f(k_i; \hat{\theta})$). The coefficient of determination $R^2$ compares the model's SSR with the total sum of squares ($SST$), i.e. the variation of the observed speeds about their mean $\bar{v}$:

$$\text{(a) SST} = \sum_{i=1}^{N} (v_i - \bar{v})^2 , \qquad (b)\ \bar{v} = \frac{1}{N} \sum_{i=1}^{N} v_i \tag{11}$$

$$R^2 = 1 - \frac{\text{SSR}}{\text{SST}} \tag{12}$$

$R^2$ is 1 for a perfect fit and 0 for a model no better than the constant mean speed. It can be interpreted as the proportion of the speed variation that the model accounts for. As $R^2$ is dependent on the amount of variation in the data, it is supplemented by three error measures expressed in the units of the data. The root mean square error ($RMSE$) is a typical prediction error in mph and places a heavy weighting on large errors. The mean absolute error ($MAE$) is the average error size in mph and is less sensitive to outliers. The mean absolute percentage error ($MAPE$) is the average error as a percentage of the observed speed:

$$\text{RMSE} = \sqrt{\frac{1}{N} \sum_{i=1}^{N} (v_i - \hat{v}_i)^2} \tag{13}$$

$$\text{MAE} = \frac{1}{N} \sum_{i=1}^{N} |v_i - \hat{v}_i| \tag{14}$$

$$\text{MAPE} = \frac{100}{N} \sum_{i=1}^{N} \frac{|v_i - \hat{v}_i|}{v_i} \ \ [\%] \tag{15}$$

No one statistic really describes fit in any satisfying way, so four are given. $R^2$ is scale-free and therefore comparable between models on the same data, though it is strongly affected by the amount of variation in the data and therefore isn't really comparable between freeways. $RMSE$ is in mph and is very penalizing of large errors (which is, of course, the key issue in this case,, as the largest errors are in the congested regime where safety is most at issue). $MAE$is in mph but treats all the errors in the same way, so a few very extreme observations can't dominate it. $MAPE$ is the error expressed as a proportion of speed and is used as a supplementary measure rather than the main one, as it becomes very large at very low speeds in the congested case.

## 3.5 Physical validity filter

A model which fits the data well can still behave in an unphysical manner outside the bulk of the observations and $TTC$(which is a function of the slope of the model) is particularly sensitive to this. A calibrated model m is therefore only admitted into the $TTC$analysis if it is a member of the set $\mathcal{V}$ of physically valid models.

$$\mathcal{V} = \left\{ m:\ f_m(0) > 0,\ \ 0 \leq f_m(k_j) < 5\ \text{mph},\ \ f_m(k) \geq 0\ \ \forall k \in [0, k_j],\ \ f_m{}'(k) \leq 0\ \ \forall k \in [0, k_j] \right\} \tag{16}$$

The four conditions require respectively: a positive free flow speed; a speed very close to zero (but not negative) at the jam density as supported by the data; no negative speeds over the whole density range; and a speed which never increases with density. The first two are the empirical equivalents of the main criteria C1 and C2 in Table 1 and the last two are C3. The filter is applied to the calibrated parameters rather than to the analytical form. A model which in principle satisfies C2 (e.g. Greenshields) will fail when its fitted jam density is below the highest observed density and a model whose fitted jam density is outside the range of the data will have a residual speed at the upper end of the data.

Choosing models on the basis of $R^2$ alone would be a very poor basis for $TTC$ analysis. The goodness of fit is overwhelmingly determined by the large number of observations at the low and moderate density end of the range, whereas the $TTC$ is a function of the slope of the curve and of the behaviour of the curve near jam density (where the data are very sparse and an unconstrained curve could in fact behave in any manner whatsoever). Each of these is a separate consideration. A positive free flow speed is required for the curve to represent an empty road. The 5mph tolerance is there to allow for the fact that 5-minute average speeds of around 5mph or less are effectively indistinguishable from stopped traffic and are subject to detector error. It would be unreasonable to demand a value of zero in that case as the difference would be unmeasurable; a larger residual speed would indicate traffic moving in a standing queue and would therefore give a finite $TTC$ where there should be none. Negative speeds are physically impossible and would render Eq (19) meaningless. A speed which increased with density would cause dv/dk to change sign so that |dv/dk| would pass through zero and Eq (19) would give an infinite TTC at that density.

## 3.6 Derivation of TTC from the fundamental diagram

Consider a following vehicle $A$ and a leading vehicle $B$ travelling in equilibrium on a homogeneous road section, so that each travels at the speed given by the speed–density function. Following the micro–macro consistency principle of Ni et al. (2016), the minimum safe spacing of a microscopic car-following rule corresponds to the macroscopic equilibrium spacing $s = 1/k$ of Eq. (2). Because density is the reciprocal of spacing, $dk/ds = -1/s^2 = -k^2$, and the rate at which equilibrium speed changes with spacing, which governs the closing speed between consecutive vehicles, follows from the chain rule:

$$\frac{dv}{ds} = \frac{dv}{dk} \cdot \frac{dk}{ds} = -k^2 \, \frac{dv}{dk} \tag{17}$$

The sign is positive because dv/dk is negative: greater spacing means higher equilibrium speed. TTC is the ratio of the spacing to the closing speed:

$$\mathrm{TTC}_{FD}(k) = \frac{s}{|dv/ds|} = \frac{1/k}{k^2 \, |dv/dk|} = \frac{1}{k^3 \, |dv/dk|} \quad [\mathrm{h}] \tag{18}$$

With density in veh/mi and speed in mph, multiplying by 3600 s/h gives TTC in seconds:

$$\mathrm{TTC}_{FD}(k) = \frac{s}{|dv/ds|} = \frac{1/k}{k^2 \, |dv/dk|} = \frac{1}{k^3 \, |dv/dk|} \quad [\mathrm{h}] \tag{18}$$

$$\mathrm{TTC}_{FD}(k) = \frac{3600}{k^3 \, |dv/dk|} \tag{19}$$

Eq. (19) holds for any differentiable, monotonically non-increasing speed–density model, which is why the filter of **Section 3.5** is applied first. The factor $k^3$ in the denominator makes $TTC$ very large in free flow and small in congestion, and the factor $|dv/dk|$ makes $TTC$ short wherever speed drops quickly with density, typically on the approach to capacity. For the three simplest models in Table 1 the derivative is available in closed form, and Eq. (19) becomes

$$\mathrm{TTC}_{FD}(k) = \begin{cases} \dfrac{3600 \, k_j}{v_f \, k^3}, & \text{Greenshields} \\ \dfrac{3600}{v_c \, k^2}, & \text{Greenberg} \\ \dfrac{3600 \, k_c \, e^{k/k_c}}{v_f \, k^3}, & \text{Underwood} \end{cases} \tag{20}$$

For Tan3P the derivative contains a secant-squared term:

$$\left|\frac{dv}{dk}\right| = \frac{n \tan^{-1}(v_f)\, k^{n-1}}{k_j^{n}} \sec^2 \left\{ \tan^{-1}(v_f) \left[ 1 - \left( \frac{k}{k_j} \right)^n \right] \right\} \tag{21}$$

To treat all seventeen models identically, the derivative is evaluated numerically on a fine uniform density grid $k_g = g\Delta k$ by central differences, with one-sided differences at the two ends of the grid, and Eqs. (20) and (21) are used to check the result:

$$\left.\frac{dv}{dk}\right|_{k_g} \approx \frac{f(k_{g+1}) - f(k_{g-1})}{2\,\Delta k} \tag{22}$$

The critical density for a safety threshold $\tau$ is the density at which the FD-derived $TTC$ falls to $\tau$. Two thresholds are used: $\tau = 4s$, the onset of safety-critical following, and $\tau$ = 1.5 s, the danger threshold (Hydén, 1987):

$$\text{TTC}_{FD}(k_\tau^*) = \tau, \qquad \tau \in \{4,\ 1.5\}\ \text{s} \tag{23}$$

Because $TTC_{FD}$ decreases monotonically on the physical branch, Eq. (23) has a single solution. It lies between the grid points g and g + 1 at which TTC crosses $\tau$ and is refined by linear interpolation, with $T_g = TTC_{FD}(k_g) and T_g \geq \tau > T_{(g+1)}$:

$$k_\tau^* = k_g + (\tau - T_g) \frac{k_{g+1} - k_g}{T_{g+1} - T_g} \tag{24}$$

The corresponding critical flow and its share of capacity follow from Eqs. (1) and (4):

$$\text{(a)}\ q_\tau^* = k_\tau^* f(k_\tau^*), \qquad (b) \psi_\tau = 100\, \frac{q_\tau^*}{q_{\max}}\ [\%] \tag{25}$$

For display, $TTC$ values are capped at 60 s.

The equilibrium assumption is used as the fundamental diagram is an equilibrium relationship by definition and the five minute detector averages smooth out any transient fluctuations. It gives the result a clear interpretation in that in equilibrium every vehicle will maintain the spacing which its speed allows so $TTC_{FD}$ is the shortest margin that is consistent with the traffic state, a lower bound against which real behaviour can be compared rather than a prediction of each individual interaction. The closing speed is expressed via the derivative with respect to spacing as this is the rate at which a small perturbation will grow. A vehicle which finds itself slightly closer to its predecessor than the equilibrium spacing should be travelling at a slower speed than the leader; if it isn't then the gap will close at a rate determined by the rate at which the equilibrium speed changes with spacing. The derivative is calculated numerically for each model (even where a closed form is available) so that differences between models are due to the models themselves and not the method of calculation, and central differences are used as the error in this method shrinks with the square of the grid spacing. Two thresholds are employed as they have very different and well defined meanings: 4s is the point at which drivers start to regard the situation as critical and 1.5s is the point at which a conflict is imminent. Interpolation is used to make the critical density independent of the grid spacing. It is expressed as a flow and as a proportion of capacity (Eq 25) so that it can be related to the variable that operators actually look at and so that freeways of differing capacity can be compared. The 60s cap is the same as the cap applied to the empirical data (Eq 27) as interactions more than a minute from collision have no practical conflict potential.

## 3.7 Empirical TTC from vehicle trajectories

The NGSIM trajectories record, every 0.1 s, the position, speed and lane of each vehicle and the identity of the vehicle ahead. For every observation i, the following vehicle ($F$) is paired with its leader ($L$) and the closing speed is computed:

$$\Delta V_i = V_{F,i} - V_{L,i} \tag{26}$$

$TTC$ is computed only when the follower is faster than its leader, as the ratio of the front-to-front space headway $S_i$ to the closing speed, and values between 0 and 60 s are retained:

$$\text{TTC}_i = \frac{S_i}{\Delta V_i}, \qquad \Delta V_i > 0, \qquad 0 < \text{TTC}_i < 60 \text{ s} \tag{27}$$

Each observation is assigned a local density from the follower's time headway $h_{T,i}(s)$and speed $V_i$ (ft/s), where 5280 converts feet to miles:

$$k_i = \frac{5280}{h_{T,i}\, V_i} \ [\text{veh/mi}] \tag{28}$$

When the time headway is missing or zero, density is estimated instead from the net gap $g_i$ (ft) plus the mean vehicle length $\bar{L}$ = 14.5 ft of the NGSIM fleet:

$$k_i = \frac{5280}{g_i + \bar{L}} \ [\text{veh/mi}] \tag{29}$$

The n retained values are summarised by their mean and standard deviation, and by the share falling below each threshold, where $\mathbb{1}[\cdot]$is the indicator function, equal to 1 when its condition holds and 0 otherwise:

$$\overline{\text{TTC}} = \frac{1}{n} \sum_{i=1}^{n} \text{TTC}_i, \qquad s_T = \sqrt{\frac{1}{n-1} \sum_{i=1}^{n} \left(\text{TTC}_i - \overline{\text{TTC}}\right)^2} \tag{30}$$

$$\hat{P}(\text{TTC} < \tau) = \frac{1}{n} \sum_{i=1}^{n} \mathbb{1}[\text{TTC}_i < \tau] \tag{31}$$

Finally, the observations are grouped into density bins $\mathcal{B}_b = i: k_b{}^- \leq k_i < k_b{}^+\}$, each summarised by its centre $\bar{k}_b$, mean TTC and standard deviation. Bins with fewer than 20 observations are discarded, leaving B = 24 bins:

$$\text{(a) } \overline{\text{TTC}}_b = \frac{1}{n_b} \sum_{i \in \mathcal{B}_b} \text{TTC}_i, \qquad (b) s_b = \sqrt{\frac{1}{n_b - 1} \sum_{i \in \mathcal{B}_b} \left(\text{TTC}_i - \overline{\text{TTC}}_b\right)^2}, \qquad (c) n_b \geq 20 \tag{32}$$

$TTC$ is computed only for closing pairs because other pairs are not on a collision course and their $TTC$ is undefined. The 60 s limit removes pairs with a tiny closing speed, whose enormous $TTC$ values would dominate any average while saying nothing about safety. The front-to-front headway is used because it matches the macroscopic spacing $s = 1/k$ of Eq. (2), so that empirical and FD-derived $TTC$ rest on the same notion of distance. Local density is estimated from each vehicle's own headway because trajectory data contain no detector measurements. Eq. (28) is the microscopic counterpart of Eq. (2) and places every interaction on the same density axis as the FD, and Eq. (29) is used only so that records with a missing headway are not discarded. The observations are binned because the FD describes average behaviour at a given density, whereas individual $TTC$ values vary enormously; bin means are therefore the quantity with which the FD-derived $TTC$ should be compared. At least 20 observations are required per bin because the uncertainty of a mean, $s_b/\sqrt{n_b}$, becomes unacceptably large in sparser bins.

## 3.8 Power-law and log-linear regression

The Greenshields case of Eq. (20) gives $TTC_{FD} \propto k^{-3}$, suggesting that $TTC$ may in general decay as a power of density. Two candidate forms, both linear after taking logarithms, are compared:

$$\ln \text{TTC} = a + b \ln k + \varepsilon \qquad \Longleftrightarrow \qquad \text{TTC} = e^{a}\, k^{b} \tag{33}$$

$$\ln \text{TTC} = a + b\,k + \varepsilon \qquad \Longleftrightarrow \qquad \text{TTC} = e^{a}\, e^{bk} \tag{34}$$

where $\varepsilon$ is a random error term. With $x = lnk$ (Eq. 33) or $x = k$ (Eq. 34) and $y = ln\,(TTC)$, the parameters are estimated by ordinary least squares (OLS):

$$\hat{b} = \frac{\sum_i (x_i - \bar{x})(y_i - \bar{y})}{\sum_i (x_i - \bar{x})^2}, \qquad \hat{a} = \bar{y} - \hat{b}\,\bar{x} \tag{35}$$

The regressions are applied to the FD-derived curves of all valid models, over the grid points of their physical branch, and to the NGSIM data, both for individual pairs and for the bin means of Eq. (32). The two forms are compared with the Akaike information criterion ($AIC$), which rewards fit and penalises the number of parameters p:

$$AIC = n \ln\left(\frac{\text{SSR}}{n}\right) + 2p \tag{36}$$

The form with the lower $AIC$ is preferred, and the strength of the preference is measured by

$$\Delta AIC = \text{AIC}_{\text{log-linear}} - \text{AIC}_{\text{log–log}} \tag{37}$$

with a difference above 10 conventionally regarded as decisive.

The two forms represent different mechanisms. A power law means that a given percentage increase in density always reduces $TTC$ by the same percentage, the behaviour implied by the $k^3$ term of Eq. (19); an exponential means that each additional vehicle per mile reduces $TTC$ by the same percentage. Identifying which holds matters because the form determines how a behavioural correction can be built (**Section 3.9**). Logarithms are taken because both forms then become straight lines with a unique closed-form OLS solution, and because the scatter of $TTC$ grows with its level across several orders of magnitude, which the logarithm stabilises. The exponent $\hat{\text{b}}$ of Eq. (33) states by what percentage $TTC$ falls when density rises by 1%, a dimensionless number comparable between models, between freeways, and between theory and observation. $AIC$ is used because a more flexible form always fits at least as well, so fit alone cannot settle the choice; both regressions share the dependent variable ln $TTC$, so their $AIC$ values are directly comparable. Fitting the NGSIM data at both the individual and the bin level shows whether an average relationship exists beneath the large individual variability, which is the level at which a macroscopic model operates.

## 3.9 Gap-acceptance correction factor

The FD-derived TTC is an equilibrium lower bound. The stochastic FD of Qu et al. (2017) provides this with a direct interpretation. If the scatter around the mean speed-density relationship is a true distribution of driver behaviour then the mean relationship gives the mean equilibrium $TTC$ and the more cautious drivers will be maintaining larger spacings and will have a longer $TTC$. Real drivers will also have a safety buffer (in terms of reaction time, risk aversion and anticipation of deceleration). The magnitude of this safety buffer at any given density is given by the ratio of the observed bin mean $TTC$ (Eqn 32) to the FD-derived $TTC$ (Eqn 19) at the bin centre:

$$G_b = \frac{\overline{\text{TTC}}_b}{\text{TTC}_{FD}(\bar{k}_b)}, \qquad b = 1, \ldots, B \tag{38}$$

$G_b = 1$ means that drivers behave as equilibrium theory predicts; $G_b > 1$ means that they keep a larger margin. Five candidate forms are fitted to the B points ($\bar{k}_b$, $G_b$):

$$
\begin{aligned}
&(i) Power law: G(k) = Ak^B; \\
&(ii) Exponential: G(k) = Ae^{(Bk)}; \\
&(iii) Generalised: G(k) = Ak^B e^{(Ck)}; \\
&(iv) Normalised power law: G(k) = A(k/k_0)^B; \\
&(v) Log-linear: G(k) = exp(A + Bln(k))
\end{aligned} \tag{39}
$$

Forms (iv) and (v) are reparameterisations of the power law, with $k_0$ a reference density, and serve as a check on the numerical stability of the fitting. For the Newell model a logistic form, representing a buffer that saturates at high density, is also tested:

$$G(k) = \frac{A}{1 + \exp[-B(k - C)]} \tag{40}$$

Each form, with parameter vector $\varphi$, is fitted by the nonlinear least-squares procedure of **Section 3.3**:

$$\widehat{\boldsymbol{\phi}} = \arg\min_{\boldsymbol{\phi}} \sum_{b=1}^{B} \left[G_b - G(\bar{k}_b; \boldsymbol{\phi})\right]^2 \tag{41}$$

The forms are ranked by leave-one-out (LOO) cross-validation. Each bin is removed in turn, the form is refitted to the remaining $B - 1$ bins, and the refitted curve predicts the omitted bin:

$$\text{LOO-RMSE} = \sqrt{\frac{1}{B} \sum_{b=1}^{B} \left[G_b - G(\bar{k}_b; \widehat{\boldsymbol{\phi}}_{(-b)})\right]^2} \tag{42}$$

where $\hat{\varphi}_{(-b)}$ is the estimate obtained without bin b. The corrected $TTC$ is then

$$\text{TTC}_{real}(k) = \text{TTC}_{FD}(k) \times G(k) \tag{43}$$

If $TTC_{FD}$ behaves approximately as a power law with exponent $b_{FD}$ (Eq. 33) and $G(k)$ as a power law with exponent $B_G$, their product is a power law whose exponents add:

$$\text{TTC}_{real}(k) \approx \left(e^a \, k^{b_{FD}}\right)\left(A \, k^{B_G}\right) = A \, e^a \, k^{\,b_{FD}+B_G}, \qquad b_{\text{eff}} = b_{FD} + B_G \tag{44}$$

In practice $b_{eff}$ is estimated by applying Eq. (33) to the corrected curve and is compared with the exponent of the observed data.

The correction is a ratio rather than a difference as $TTC$ spans many orders of magnitude from free flow to congestion so a fixed number of seconds would have very different implications at different densities. A multiplicative correction can't produce negative $TTC$ and as per Eq (44) it acts directly on the exponent which is the one that separates theory from observation. Several forms are tried as there is no a priori reason to prefer one over another and each one embodies a different kind of behaviour: steady growth (power law), accelerating growth (exponential), growth that eventually slows (generalised) and saturation (logistic). LOO cross validation is employed as there are only 24 bins available. A separate test set would leave too few points to fit the three parameter forms and LOO uses every bin for both fitting and testing giving a very nearly unbiased estimate of the prediction error and thus protects against a form that simply wins by fitting the noise. The form that gives the best cross validation is used for validation and the two parameter power law is kept as a simpler alternative for practice as the exponent has the direct interpretation of Eq (44).

## 3.10 Validation of the corrected model

The corrected model is compared with the $B'$ bins used for validation. Low-density bins are excluded because there the empirical $TTC$ is truncated at 60 s while $TTC_{FD}$ diverges. Agreement in shape is measured with the Pearson correlation coefficient between the observed bin means $x_b$ and the model predictions $y_b$:

$$r = \frac{\sum_b (x_b - \bar{x})(y_b - \bar{y})}{\sqrt{\sum_b (x_b - \bar{x})^2 \; \sum_b (y_b - \bar{y})^2}} \tag{45}$$

It ranges from −1 (perfect negative linear relationship) through 0 (no linear relationship) to +1 (perfect positive linear relationship). Agreement in level is measured with the $MAE$ of the uncorrected and corrected models:

$$\text{(a) } \mathrm{MAE}_{FD} = \frac{1}{B'} \sum_{b=1}^{B'} \left| \overline{\mathrm{TTC}}_b - \mathrm{TTC}_{FD}(\bar{k}_b) \right|, \quad (b) \quad \mathrm{MAE}_{real} = \frac{1}{B'} \sum_{b=1}^{B'} \left| \overline{\mathrm{TTC}}_b - \mathrm{TTC}_{real}(\bar{k}_b) \right| \tag{46}$$

The contribution of the correction is the percentage reduction in MAE:

$$\Delta \mathrm{MAE} = 100 \, \frac{\mathrm{MAE}_{FD} - \mathrm{MAE}_{real}}{\mathrm{MAE}_{FD}} \; [\%] \tag{47}$$

The same correlation is also computed at the level of individual vehicle pairs, between $TTC_i$ and $TTC_{real}(k_i)$.

The low-density bins are excluded because their errors reflect the truncation artefact rather than model performance. $MAE$ is the main measure because it is expressed in seconds, the unit of the $TTC$ thresholds, and is not dominated by a few large errors; the percentage reduction of Eq. (47) states the benefit of the correction independently of the absolute size of the errors. Pearson's r complements $MAE$ because a model can follow the shape of the observed relationship perfectly yet be offset by a constant amount, which $MAE$ penalises but r does not. The individual-level correlation is reported deliberately, although it is low, to make clear that a macroscopic model reproduces the average $TTC$ at a given density, not the outcome of each interaction.

## 3.11 Uncertainty of the critical densities

The uncertainty of the critical densities is quantified by bootstrap resampling. For $\beta = 1, \ldots, 500$, a resample of the $N$ detector records of the same size is drawn with replacement, so that some records appear more than once and others not at all. The model is recalibrated on the resample with Eq. (5), and the critical density is recomputed with Eqs. (23) and (24):

$$\mathcal{D}^{*(\beta)} = \{(k_i^*, v_i^*)\}_{i=1}^{N} \xrightarrow{\text{Eq. (5)}} \hat{\boldsymbol{\theta}}^{*(\beta)} \xrightarrow{\text{Eqs. (23)–(24)}} k_\tau^{*(\beta)}, \qquad \beta = 1, \ldots, 500 \tag{48}$$

The 95% confidence interval (CI) is formed by the 2.5th and 97.5th percentiles of the 500 bootstrap values:

$$\mathrm{CI}_{95\%} = \left[ k^*_{\tau,(0.025)}, \; k^*_{\tau,(0.975)} \right] \tag{49}$$

The critical density results from a long, nonlinear chain of calibration, numerical differentiation and root finding, for which no standard-error formula exists, and approximations would rest on assumptions that cannot be checked. The bootstrap needs no such assumptions: it lets the data show how much the result would vary across samples with the same characteristics. Whole records are resampled, rather than speeds and densities separately, so that the observed pairing between density and speed is preserved, and 500 replicates are sufficient for stable 2.5th and 97.5th percentiles.

# 4 Data

## 4.1 Data sources

Two complementary data sources are used. The macroscopic data, used to calibrate the speed–density models, come from the Caltrans Performance Measurement System (PeMS). PeMS archives loop-detector measurements across California's freeway network and aggregates them into five-minute, per-lane flow, density and space-mean speed, the three variables linked by Eq. (1). One full year of records was extracted for each site, so that the calibration covers every condition that occurs there, from night-time free flow through peak-period congestion to occasional incidents.

The microscopic data are vehicle trajectories from the Next Generation Simulation (NGSIM) programme of the US Federal Highway Administration. NGSIM recorded traffic with roadside video cameras and extracted, for every vehicle at 0.1 s intervals, its position, speed, lane and length, the vehicle ahead, and the spacing and headway to it. These records provide the observed TTC against which the FD-derived TTC is tested. They are not used for calibration, so the validation is independent of it.

## 4.2 Study sites

Two Californian freeways are the subject of the study: I-80 in Emeryville (San Francisco Bay Area) and US-101 (the Hollywood Freeway) in LA. The PeMS and NGSIM data both cover the same corridors so the theoretical and observed TTCs refer to the same roads, same drivers and same traffic. The two sites are quite different in terms of congestion severity, density range and free flow speed so the framework's transferability can be assessed rather than it being tuned to a particular location.

## 4.3 Loop-detector data

Records with zero or missing density, missing speed or negative flow were removed as detector faults. This leaves 104,460 valid records for I-80 and 103,079 for US-101.

On I-80 (Fig. 1(a)), density ranges from 1.06 to 58.42 veh/mi (mean 11.90) and speed from 9.70 to 75.30 mph (mean 58.91). A median speed (62.60 mph) above the mean indicates that free flow dominates, with congested states forming a sparse tail.

US-101 (Fig. 1(b)) is markedly more congested. Density reaches 92.59 veh/mi, with a mean of 18.15 veh/mi and a standard deviation more than twice that of I-80, which gives richer data in the capacity and congested regimes. Flow ranges up to 2,008 veh/h per lane.

On both freeways the congested regime is under-represented relative to free flow (Haque et al., 2025). Because least-squares calibration weights every observation equally, this is one reason the validity filter of **Section 3.5** is required.

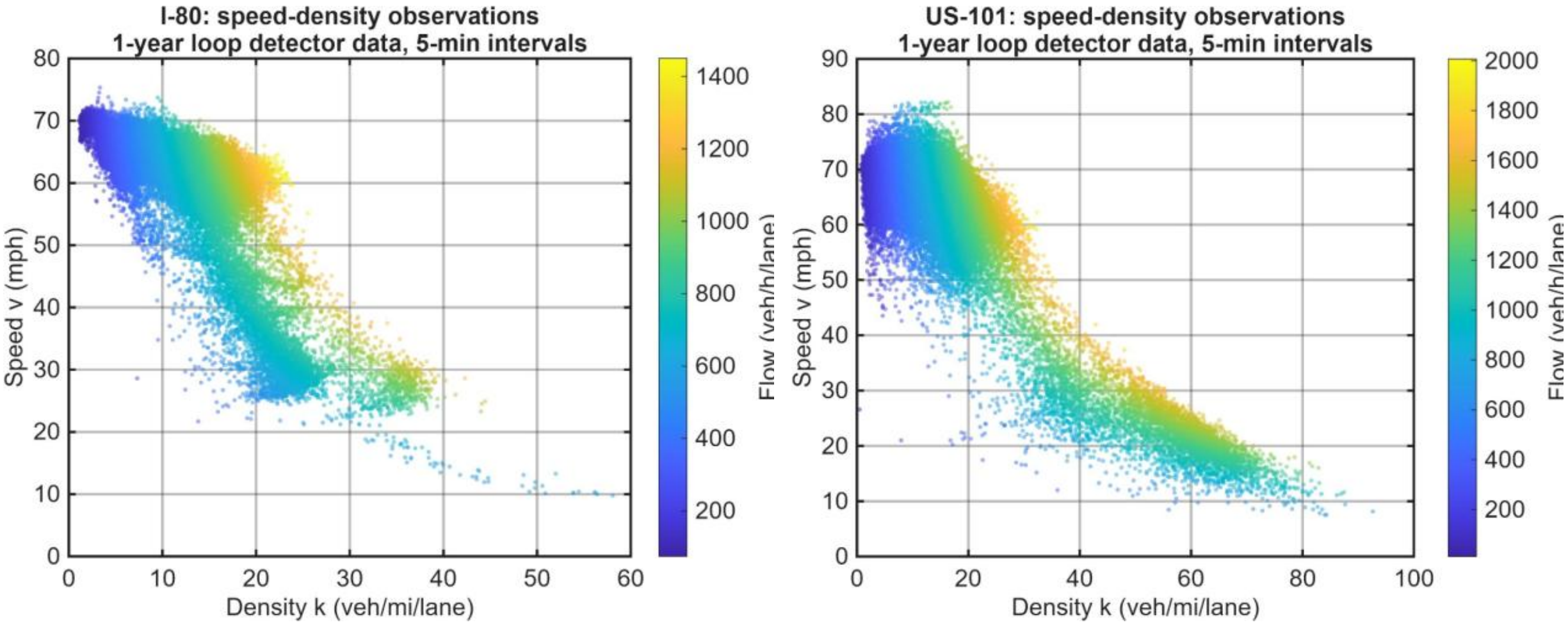

(a) (b)

**Fig. 1** Speed-Density Observations from PeMS across two sites (a) I-80 and (b) US-101

## 4.4 NGSIM vehicle trajectory data

Each site's trajectories were processed in four steps. First, duplicate vehicle-time records were removed, with time steps identified by $Global_{Time}$ and $Frame_{ID}$ because $Global_{Time}$ is rounded in the source files. Second, each follower was matched with its leader in the same time step. Third, only closing pairs ($\Delta V > 0$) were retained. Fourth, $TTC$ was computed with Eqs. (26)–(29) and kept between 0 and 60s. Each record was assigned a local density from the vehicle spacing and binned with Eq. (32). US-101 yields 1,311,262 valid $TTC$ records from 4,098,933 unique vehicle-time records (704,000 duplicates removed). I-80 yields 1,625,718 from 4,566,387. Together they provide 2,936,980 records. Mean TTC is 20.72 s on US-101 and 19.13 s on I-80. Only 0.1% of records at either site fall below 1.5 s, while 2.0% (US-101) and 3.4% (I-80) fall below 4 s. Local densities, with means of 97.0 and 117.0 veh/mi, far exceed the typical detector values, and follower speeds are low (means of 21.2 and 14.7 mph). This is because NGSIM recorded peak-period congestion. The trajectories therefore concentrate on exactly the regime the detector data represent most sparsely, so the two sources complement each other.

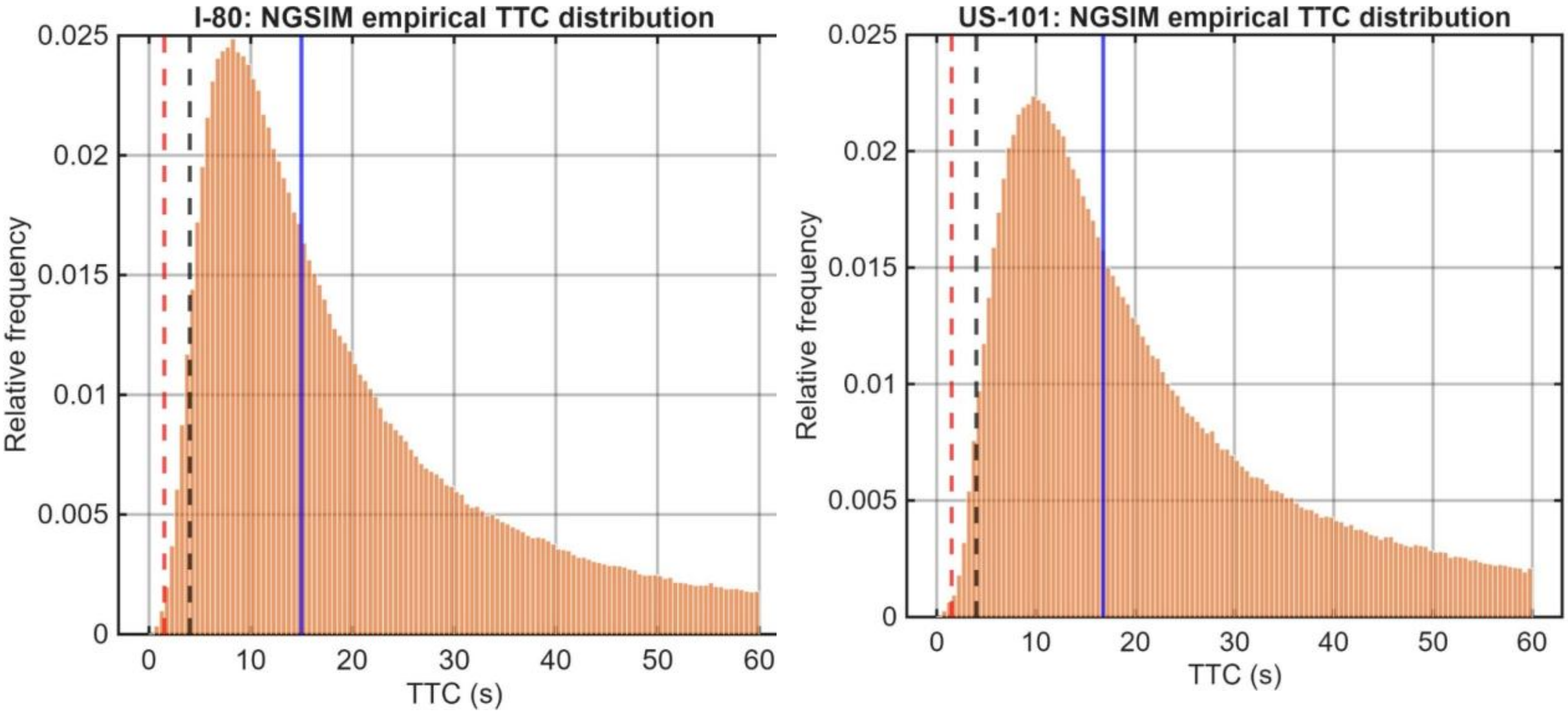

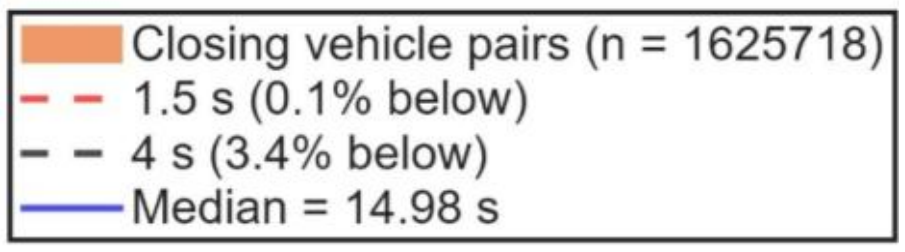

(a)

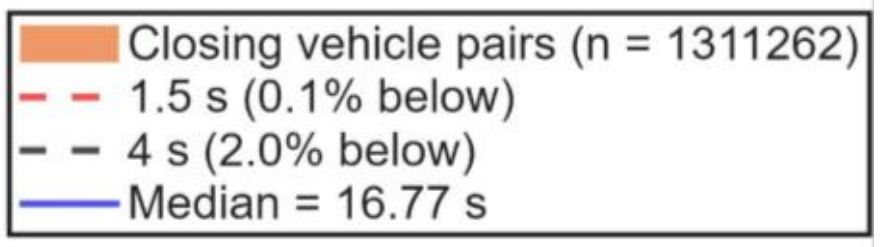

(c)

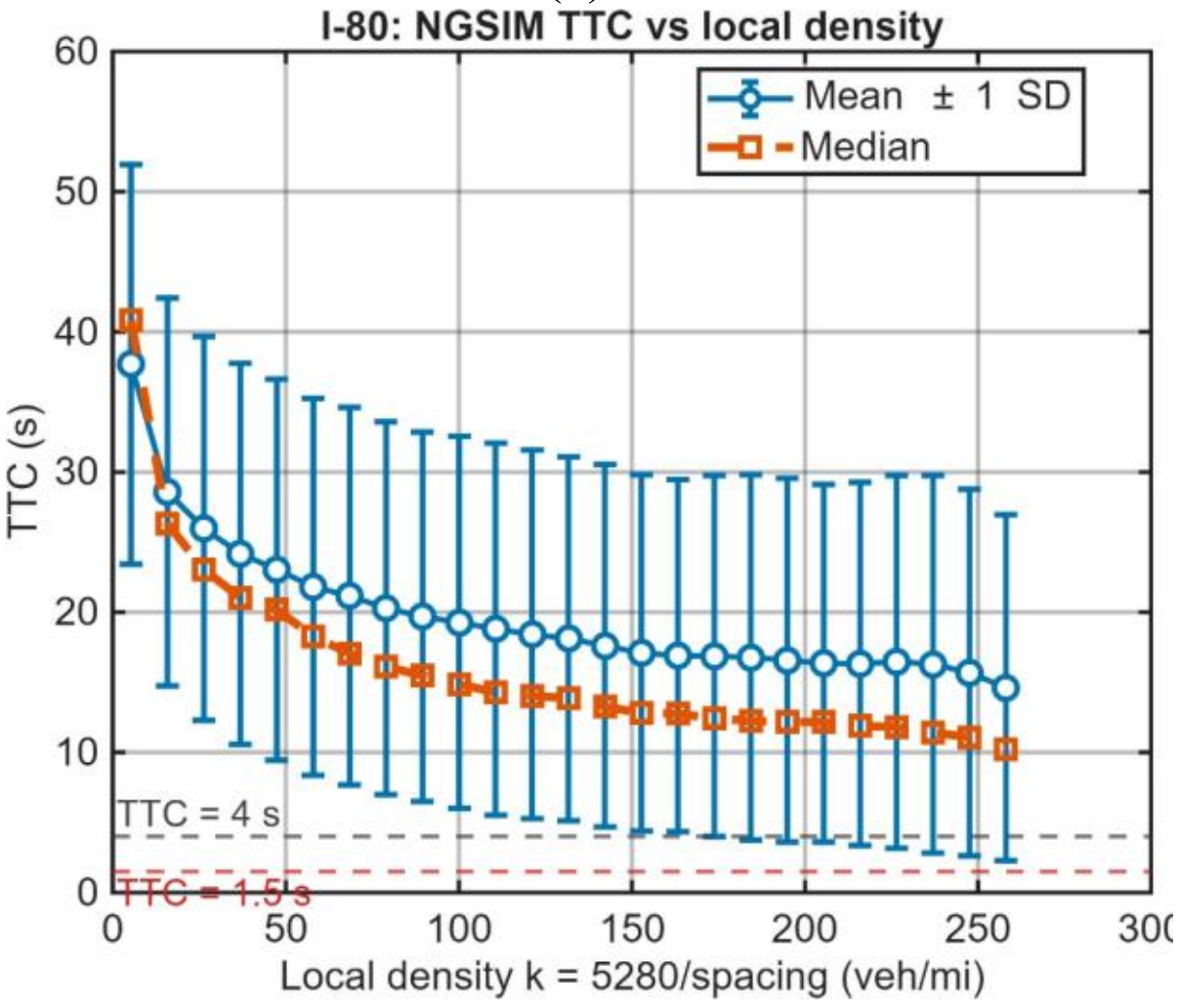

(b)

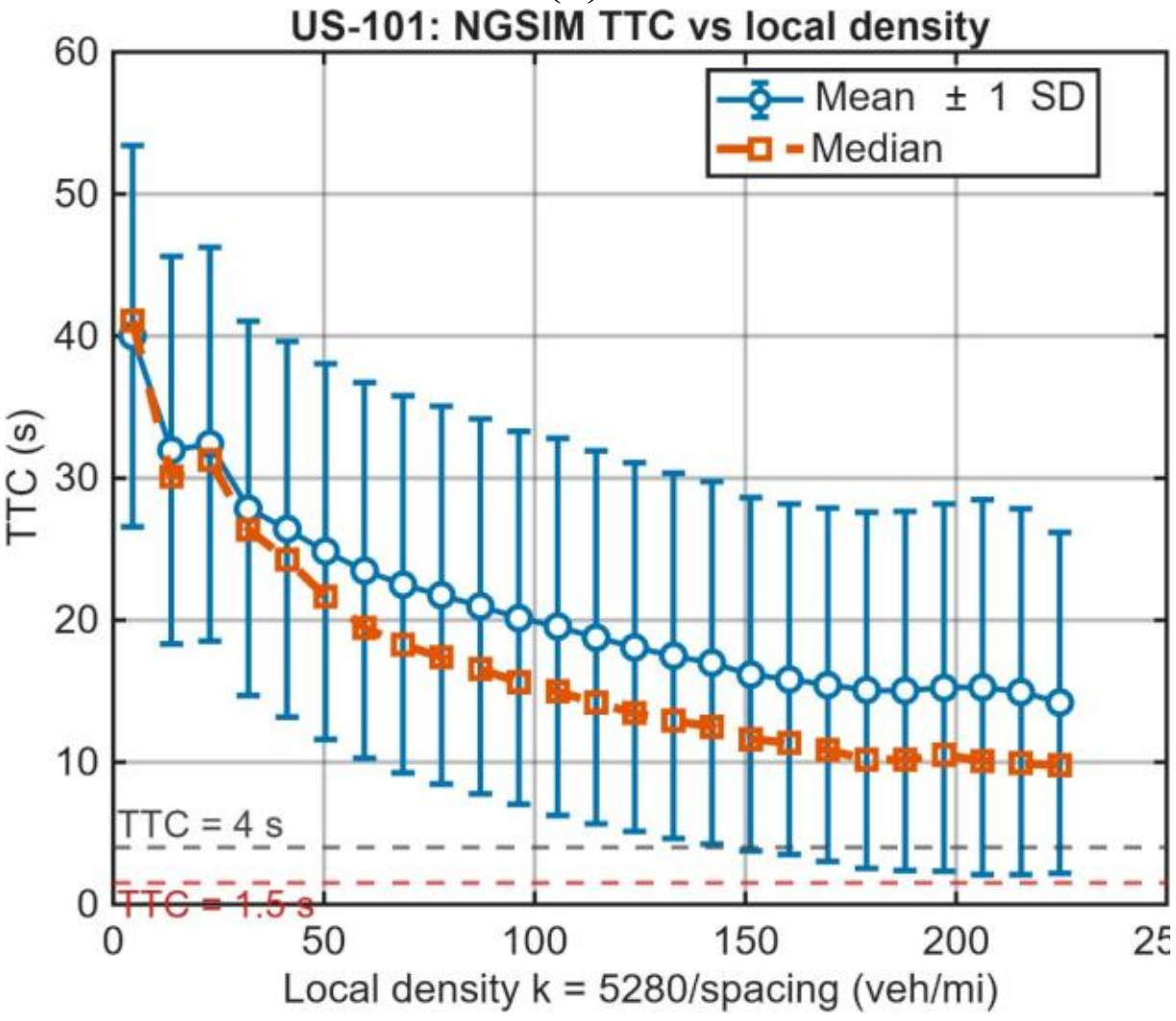

(d)

**Fig. 2** Speed-Density data points from NGSIM across two sites (a)-(b) I-80 and (c)-(d) US-101; (a,c) NGSIM empirical TTC distribution; (b,d) NGSM TTC vs local density

**Table 2. Descriptive statistics of the datasets.**

**Panel A:** PeMS loop-detector data (five-minute, per-lane, one year)

| Site | Variable | Min | Max | Mean | Median | Std |
| --- | --- | --- | --- | --- | --- | --- |
| I-80 (n = 104,460) | Density (veh/mi) | 1.06 | 58.42 | 11.90 | 11.36 | 6.52 |
| | Speed (mph) | 9.70 | 75.30 | 58.91 | 62.60 | 10.84 |
| | Flow (veh/h) | 74 | 1,488 | 643 | 674 | 253 |
| US-101 (n = 103,079) | Density (veh/mi) | 0.06 | 92.59 | 18.15 | 16.01 | 15.62 |
| | Speed (mph) | 7.40 | 82.20 | 60.07 | 65.30 | 15.16 |
| | Flow (veh/h) | 4 | 2,008 | 876 | 992 | 429 |

**Panel B:** NGSIM vehicle trajectories

| Item | I-80 | US-101 |
| --- | --- | --- |
| Unique vehicle-time records | 4,566,387 | 4,098,933 |
| Records with leader | 4,359,292 | 3,915,011 |
| Closing pairs ($\Delta V > 0$) | 2,040,837 | 1,731,440 |
| Valid TTC (0–60 s) | 1,625,718 | 1,311,262 |
| TTC mean / median / std (s) | 19.13 / 14.98 / 13.36 | 20.72 / 16.77 / 13.52 |
| TTC < 1.5 s / < 4 s | 0.1% / 3.4% | 0.1% / 2.0% |
| Local density mean (veh/mi) | 117.0 | 97.0 |
| Follower speed mean (mph) | 14.7 | 21.2 |

# 5 Speed–density model calibration

## 5.1 Calibration outcomes

The seventeen models from **Table 1** were calibrated on each freeway with the procedure of **Section 3.3** and evaluated with the measures of **Section 3.4**, giving 34 calibrated curves (Fig. 2) for I-80 (Fig 2(a)) and US-101(Fig 2(b)). Although many models reach similar $R^2$ values, their curves differ markedly in shape, and the differences grow with density.

The two-parameter models (Greenshields, Greenberg, Underwood and Northwestern/Drake) have too little flexibility to reproduce both the nearly flat free-flow branch and the steep fall in speed near capacity. They therefore trade accuracy in one regime against accuracy in the other. Greenshields, for instance, approximates the whole range with a single straight line. Greenberg follows the congested branch reasonably well but overshoots badly as density approaches zero.

Models with three or more parameters capture both regimes closely over the bulk of the data. Beyond the densest observations, however, where few data points constrain them, they diverge considerably: some fall steeply to zero, while others decay slowly towards it. Several pairs of models with equivalent functional forms produce identical fits on both freeways: Northwestern and Drake, Pipes–Munjal and Drew, and Papageorgiou and Gaddam.

The large scatter of the five-minute observations, particularly in congested conditions, limits the attainable $R^2$ to about 0.77 on I-80 and 0.89 on US-101. The higher values on US-101 do not indicate better model behaviour on that freeway. They reflect its wider observed density range, which raises the total variation in speed (SST, Eq. 11) that a model can explain.

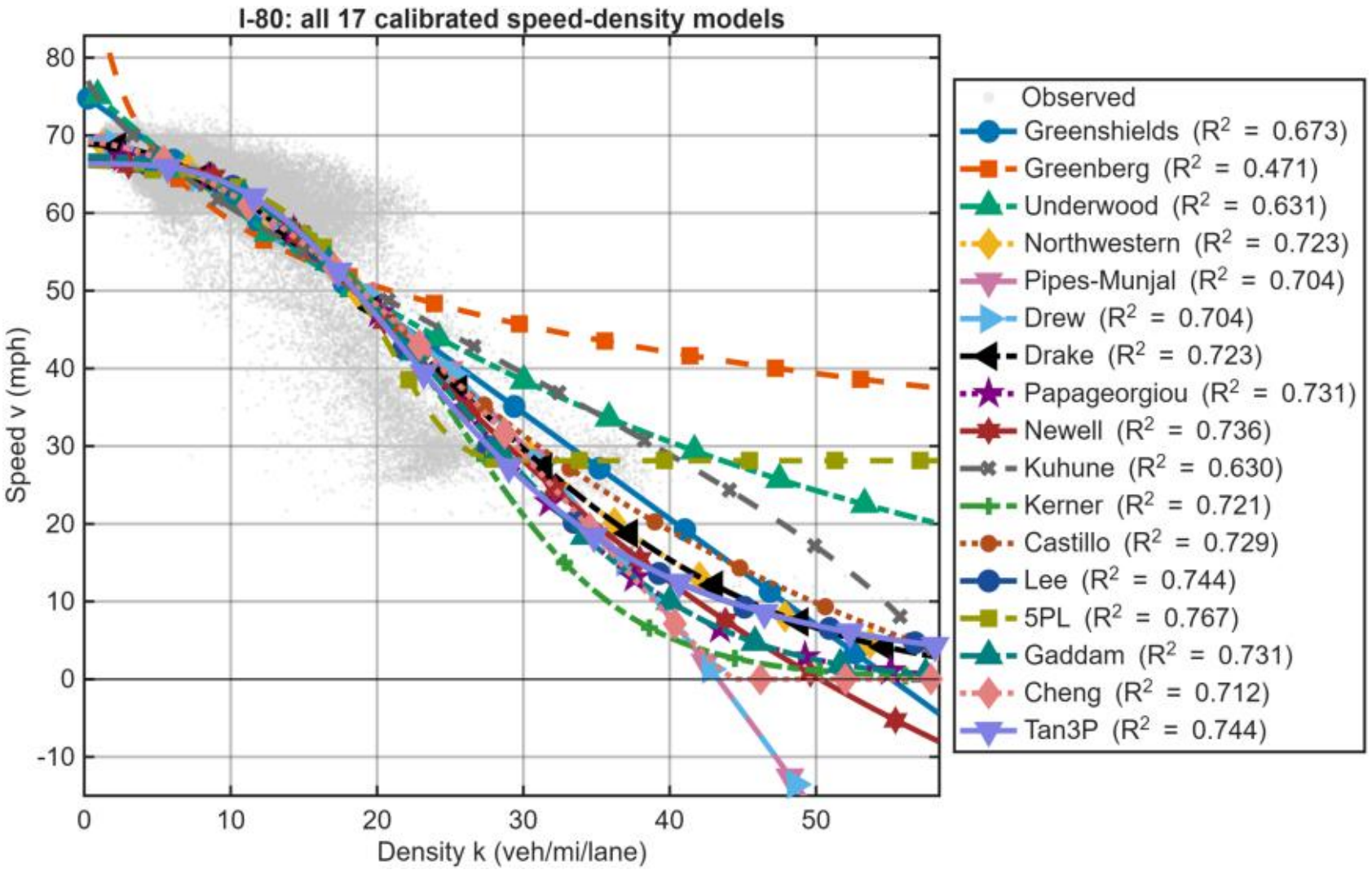

(a)

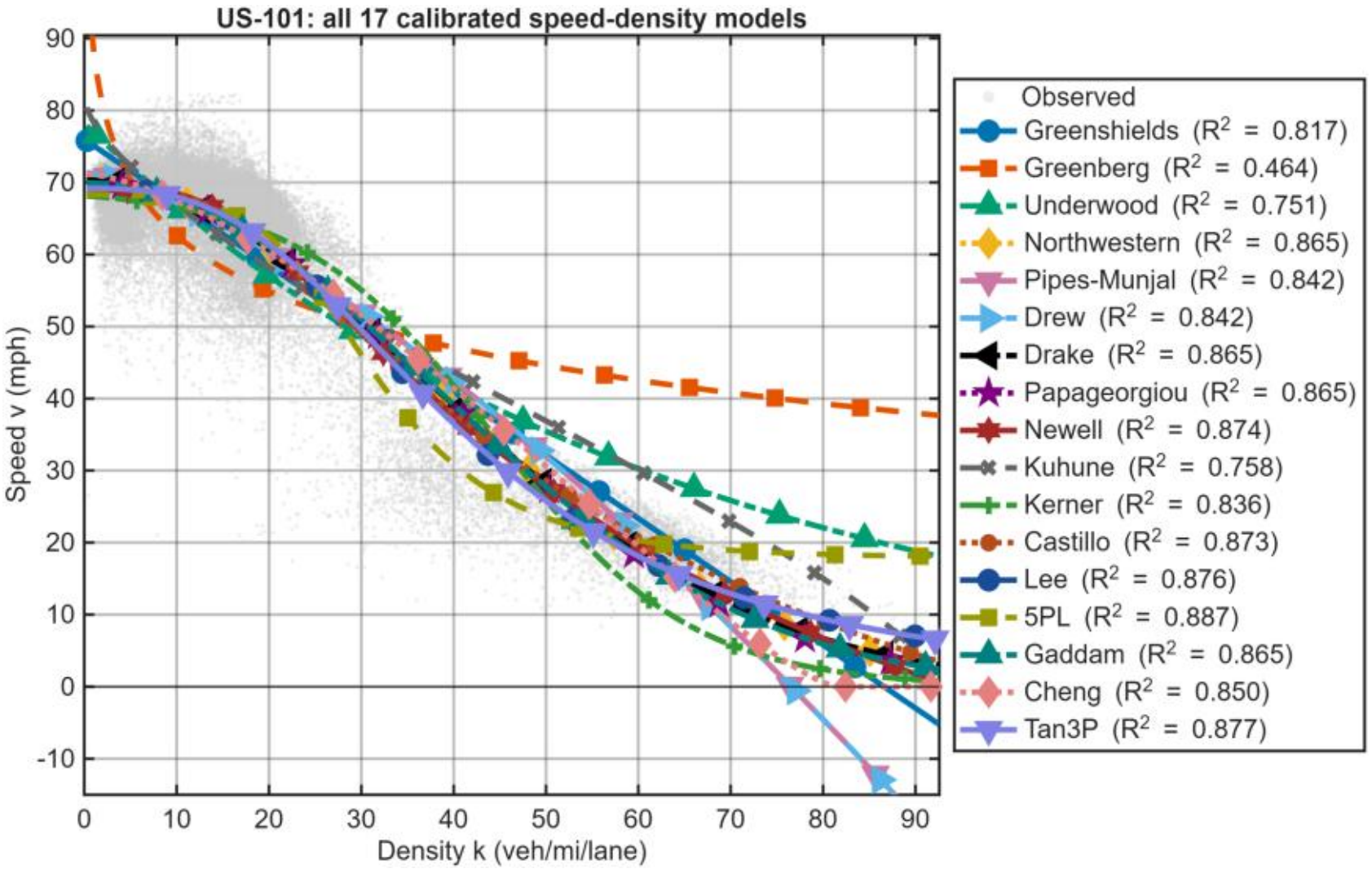

(b)

**Fig. 2.** Speed–density relationships of the seventeen calibrated models against one year of aggregate loop-detector data: (a) I-80; (b) US-101. $R^2$ values are given in the legends.

## 5.2 Goodness of fit

Fig 3 ranks the 17 models by $R^2$ on both freeways (I-80 and US-101). On US-101 (Fig 3b) the models are all clustered between $R^2$ = 0.84 and 0.89 with $RMSE$ values between 5.1 and 6.1 mph. The outliers are Greenberg ($R^2$ = 0.464, $RMSE$ = 11.1 mph), Underwood ($R^2$ = 0.751) and Kühne ($R^2$ = 0.758) whose very rigid functional forms are not able to capture the transition from free flow to congestion. The ranking on I-80 is similar though much more compressed with the best models lying between $R^2$ = 0.72 and 0.77 and Greenberg again performing the worst ($R^2$ = 0.471). On both freeways the 5PL achieves the highest $R^2$ (0.887 on US-101 and 0.768 on I-80) which is a testament to the flexibility of its five parameters.

Goodness of fit on its own doesn't guarantee that you have a curve which is capable of supporting $TTC$ analysis. The screening in **Section 3.5** shows that 11 of the models are physically valid on US-101 and 10 on I-80. The failures fall into three groups.

First, four models reach zero speed inside the observed density range: Greenshields, Pipes–Munjal, Drew and Cheng S3. Their fitted jam densities lie below the highest observed density (for example, 86.6 veh/mi for Greenshields against an observed maximum of 92.6 veh/mi on US-101), so they predict negative speeds for traffic states that actually occurred. Newell fails for the same reason on I-80 alone, where its fitted jam density (50.3 veh/mi) falls short of the observed maximum of 58.4 veh/mi. On US-101 its jam density (94.0 veh/mi) only just exceeds the observed maximum, and it passes. Second, Greenberg implies an unbounded free-flow speed, more than 165 mph at near-zero density, far beyond any observed speed. Third, 5PL never reaches a jam state. Its speed levels off at about 18 mph on US-101 and 28 mph on I-80 however high the density, which would imply moving traffic in a standing queue.

Greenshields illustrates most clearly why fit and physical validity must be judged separately: its $R^2$ of 0.817 on US-101 exceeds that of several valid models, yet it predicts negative speeds within the data. Conversely, some valid models, such as Underwood and Kühne, fit relatively poorly but behave correctly at the boundaries.

Among the valid models, Tan3P fits best on both freeways (**Table 3**). It achieves $R^2$ = 0.877 on US-101 ($RMSE$ 5.33 mph, $MAPE$ 8.21%) and $R^2$ = 0.744 on I-80 ($RMSE$ 5.48 mph, $MAPE$ 7.97%), with fitted jam densities of 218.3 and 106.9 veh/mi respectively. Lee is practically indistinguishable from Tan3P on both freeways ($R^2$ = 0.876 and 0.744). Its fit is within 0.003 mph RMSE of Tan3P, and its critical density at 4 s differs by only 0.01 veh/mi. Tan3P is adopted as the primary model for the $TTC$ analysis at both sites. It satisfies all four validity criteria, its parameters have a direct physical interpretation, and using the same model on both freeways allows the results to be compared directly between sites.

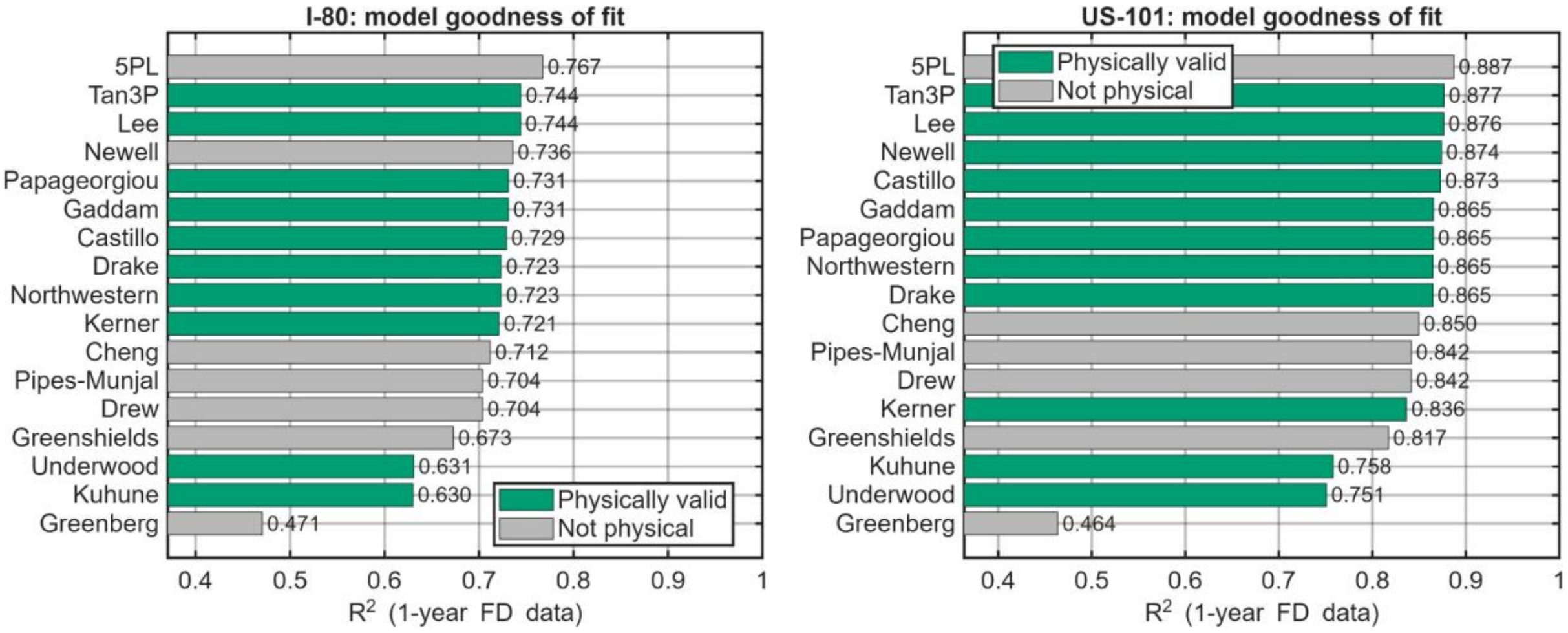

(a) (b)

**Fig. 3.** $R^2$ of the seventeen calibrated models on the one-year loop-detector data for I-80 and US-101.

**Table 3.** Best overall and best physically valid models on the one-year loop-detector data.

| Site | Best overall | $R^2$ | Best valid | $R^2$ | RMSE (mph) | MAE (mph) | MAPE (%) |
|---|---|---|---|---|---|---|---|
| US-101 | 5PL | 0.887 | Tan3P | 0.877 | 5.33 | 4.02 | 8.21 |
| I-80 | 5PL | 0.768 | Tan3P | 0.744 | 5.48 | 3.83 | 7.97 |

# 6 Results and discussion

## 6.1 FD gradients and the onset of safety deterioration

The FD-derived $TTC$ of Eq (19) is a function of the speed sensitivity $|dv/dk|$. The second derivative of the TTC and the gradient of the $TTC$ itself tell us where along the PeMS fundamental diagrams safety starts to break down and at what rate. Fig 4 shows these gradients for I-80 (Fig 4 (a-c)) and US-101 (Fig 4 (d-f)).

**Speed sensitivity.** Most physically plausible models have a unimodal sensitivity profile (Fig 4(a), 4(d)). $|dv/dk|$ is essentially zero in free flow, peaks as you approach capacity and then falls off in congestion. For Tan3P the peak is about 2.3 mph per veh/mi at about 22 veh/mi on I-80 and about 1.3 mph per veh/mi at about 32 veh/mi on US-101.

The lower and later peak on US-101 is indicative of a much more gradual transition into congestion, spread over a much wider range of densities. Kerner–Konhäuser concentrates the transition much more sharply and as a result produces the highest peaks on both freeways. Two of the models break the mould in this respect:

• Underwood sensitivity decreases monotonically from its maximum at zero density, so there is no transition zone.

• Kühne is U-shaped with large values both at low density and at jam density. That's why it hits the TTC thresholds at the lowest densities and exhibits artefacts near jam.

**Curvature.** The second derivative of the Tan3P model gives the inflection point on the speed-density curve (the point of maximum sensitivity) (Fig 4(b), 4(e)). This occurs at 21.4 veh/mi on I-80 and 31.9 veh/mi on US-101, again in agreement with the sensitivity peaks. Below the inflection point the curve is concave ($d^2v/dk^2 < 0$) so speed is falling at an accelerating rate, with the greatest rate of acceleration occurring at approximately 12 and 15 veh/mi respectively. Above the inflection point the curve becomes convex and the rate of speed loss decreases as the traffic moves into congestion.

The critical densities at TTC = 4s (10.1 and 12.3 veh/mi) and at 1.5s (12.3 and 15.3 veh/mi) all fall well within this concave region prior to the inflection point. Safety critical conditions therefore arise as speed is still decreasing at an accelerating rate, prior to the steepest part of the transition. A speed based warning would be too late.

**Rate of safety deterioration.** The gradient $|d(TTC_{FD})/dk|$indicates how much TTC is lost for each additional vehicle per mile (Fig. 4(c), 4(f)). It is very large at low density on both freeways (of the order of 10^4 s per veh/mi) and falls by several orders of magnitude as density increases. At the 4s and 1.5s thresholds it has dropped down to around 1s per veh/mi or less.

This is a very real effect. In free flow small changes in density lead to huge changes in $TTC$ (Time to Collision), but those changes occur at TTCs well above any safety threshold. Right near the threshold, each additional vehicle per mile removes a fraction of a second to a second of margin. The transition from being in the safety critical zone to being in the dangerous zone therefore occurs over a very narrow range of just 2 to 3 vehicles per mile. That's a very narrow window for traffic management to operate within.

Each gradient curve has a very sharp cusp at around 40 veh/mi on I-80 and 78 veh/mi on US-101. That's where $k^3|dv/dk|$ peaks and TTC_FD hits a minimum. Beyond that point $|dv/dk|$ decays faster than $k^3$ increases so TTC_FD actually increases very slightly. This is well into the congestion regime where $TTC_{FD}$ is already way below 1.5s so it has no practical effect on the thresholds. It does however mark the region in which the equilibrium formula ceases to have any physical meaning whatsoever which is precisely what you'd expect if you're treating $TTC_{FD}$ as a lower bound rather than a prediction.

The three gradients taken together show that the safety thresholds are defined by the concave, accelerating portion of the speed-density curve. The density at which safety fails can therefore be identified from the shape of the FD alone, prior to the speed collapse which is the very thing that conventional congestion indicators are designed to detect.

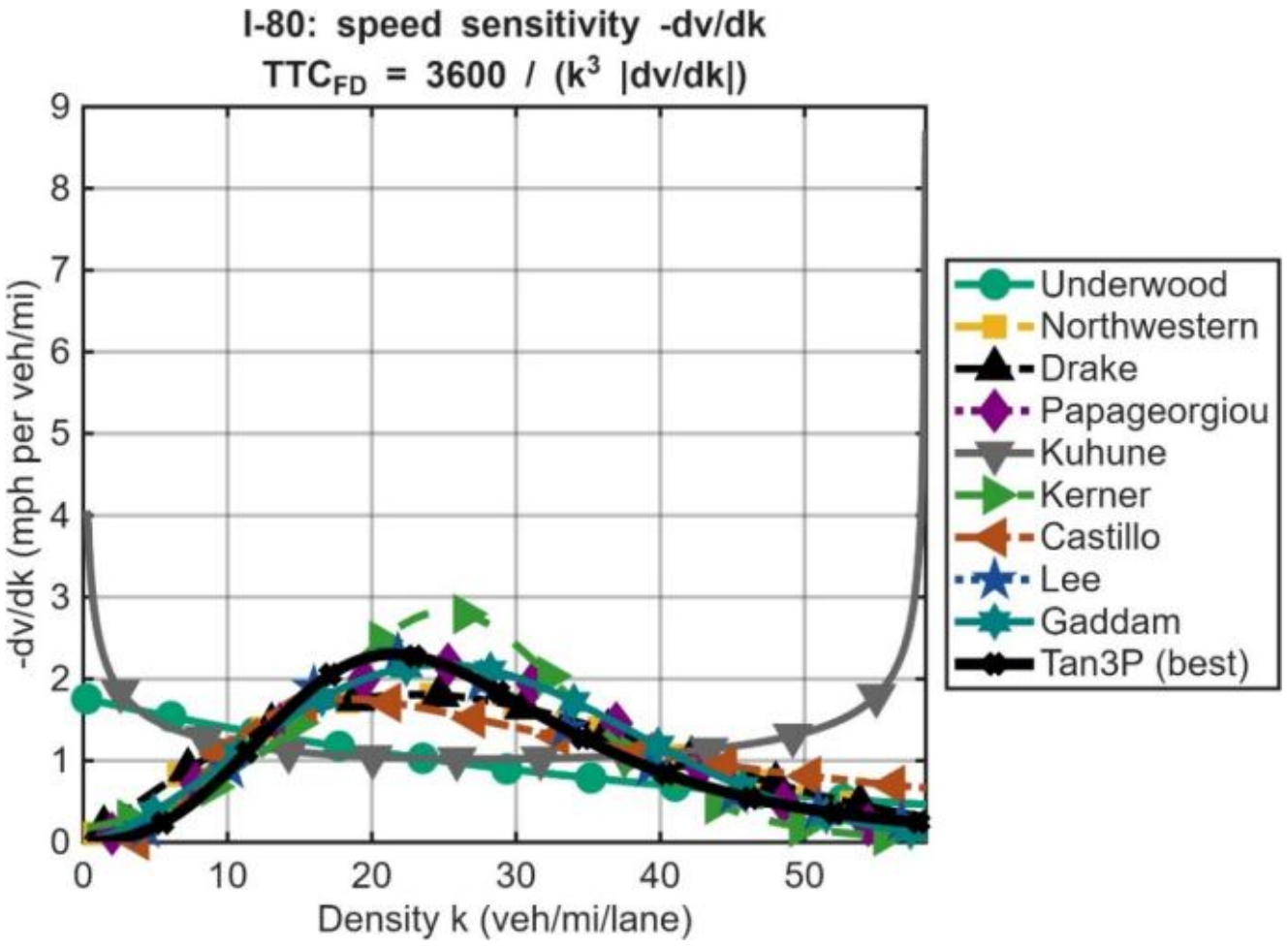

(a)

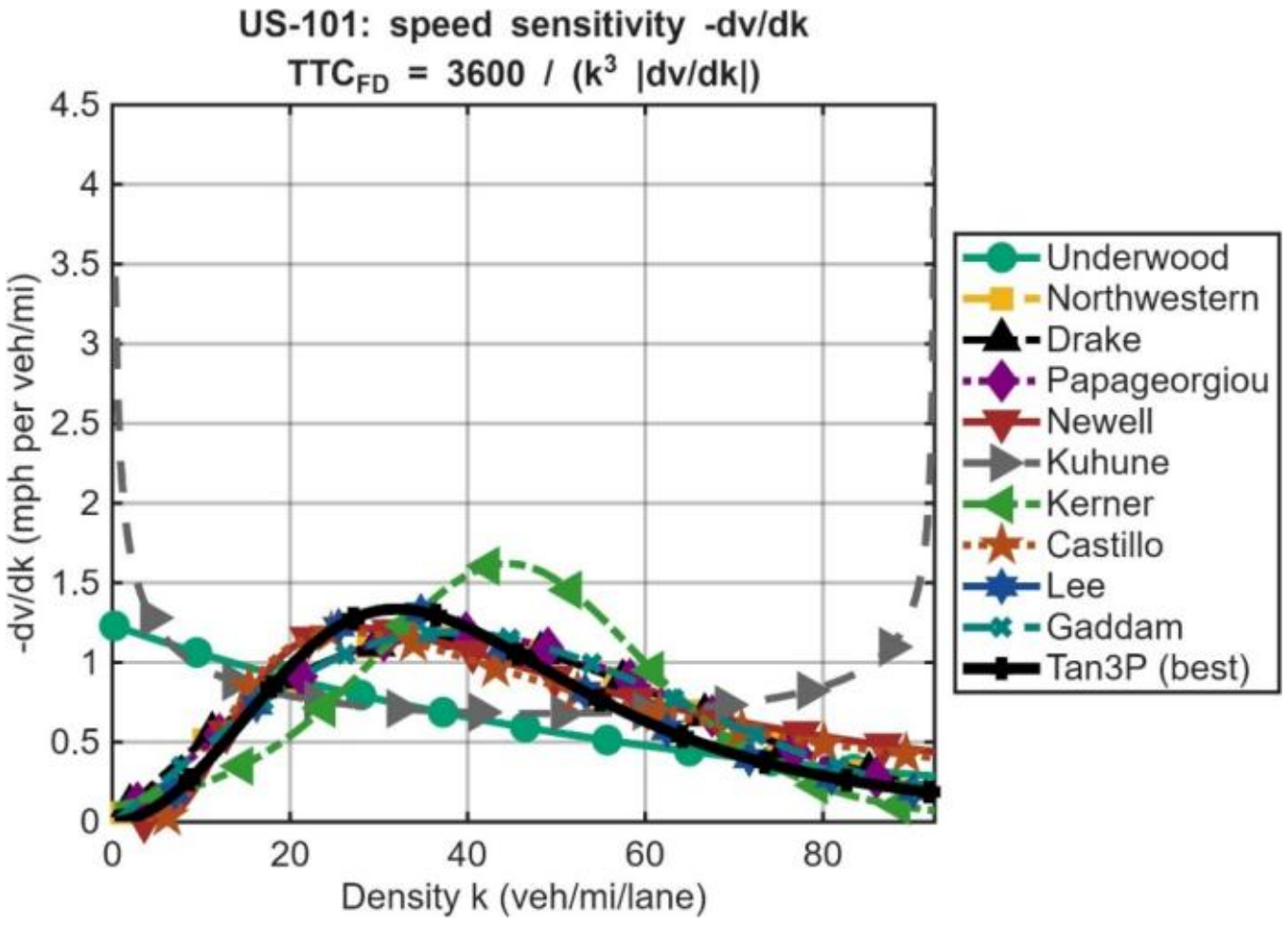

(d)

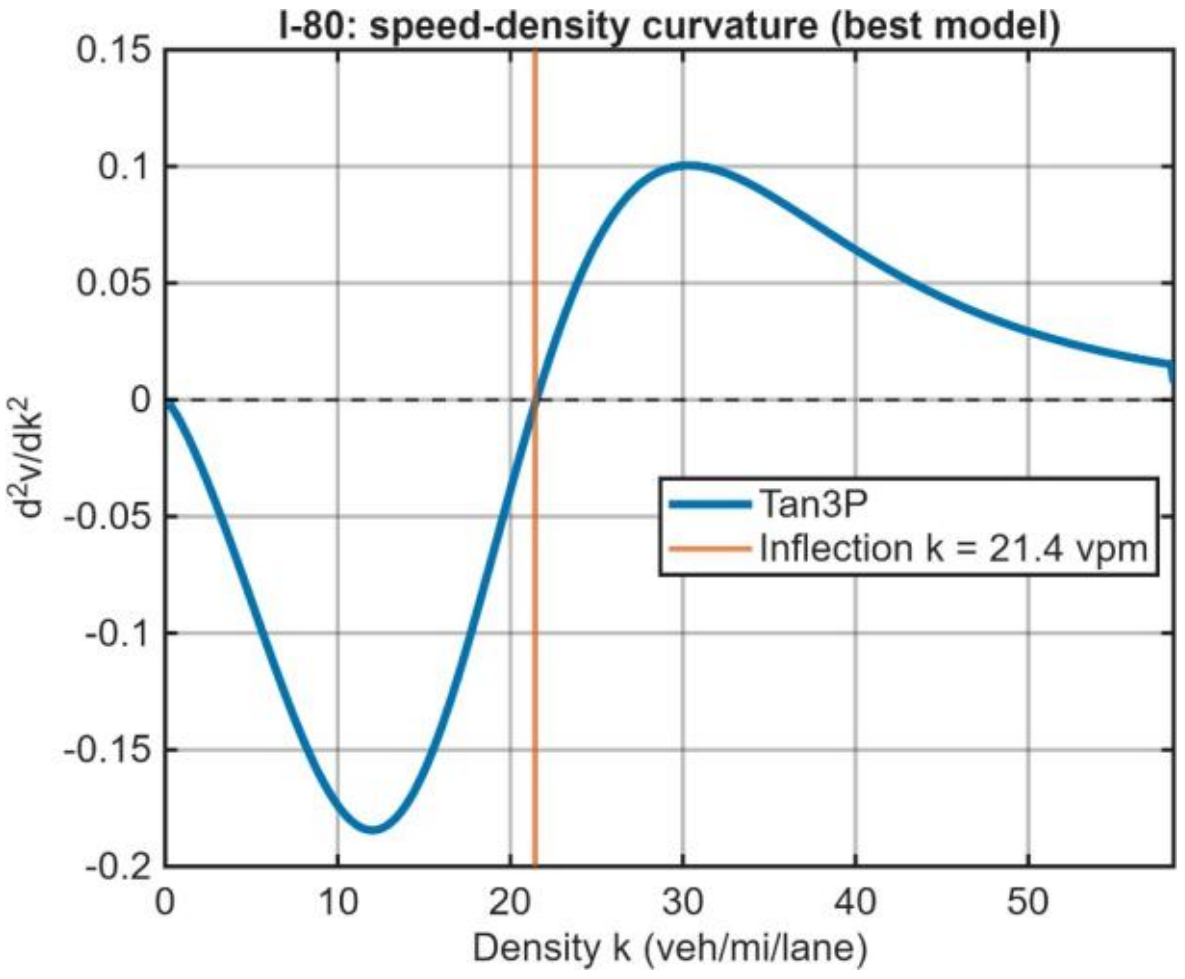

(b)

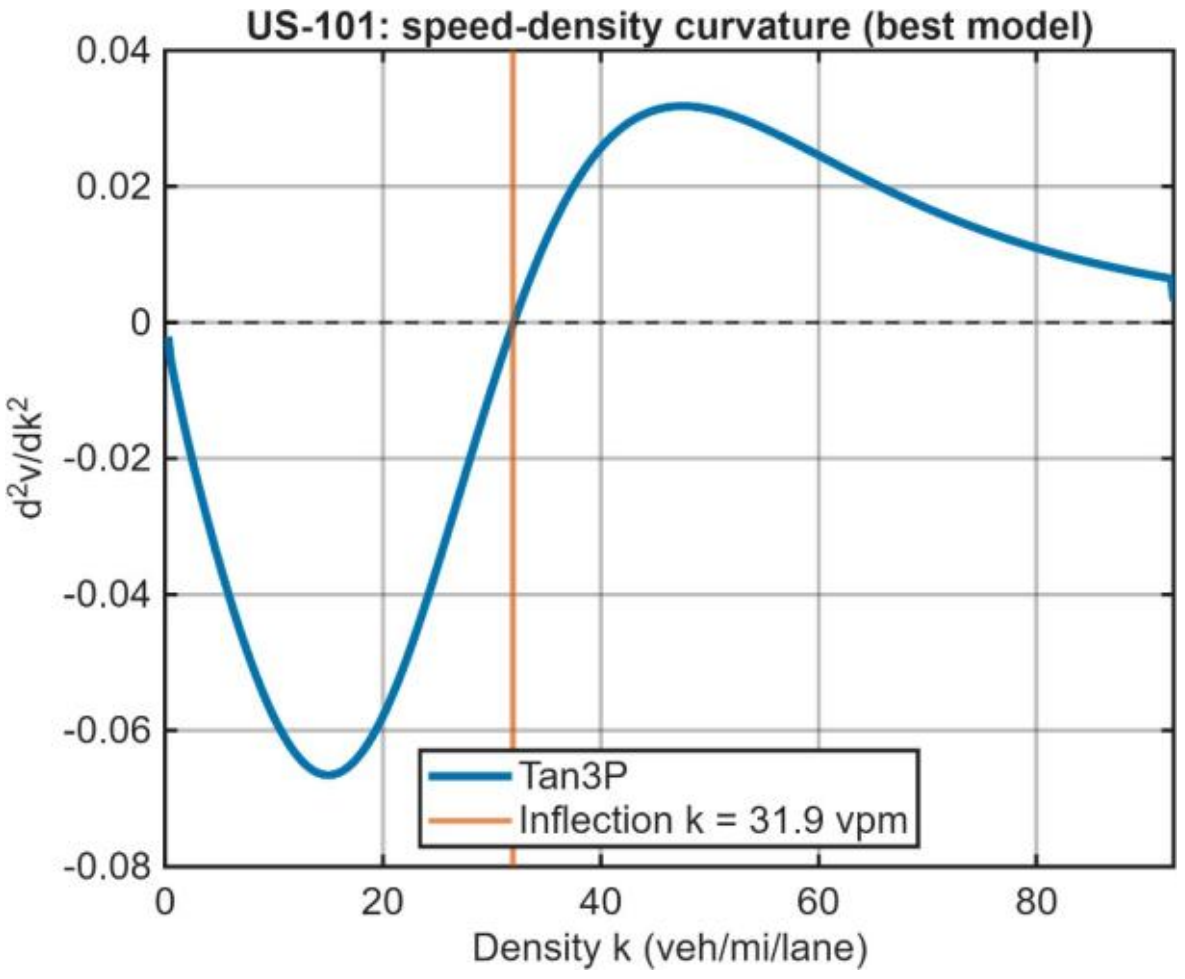

(e)

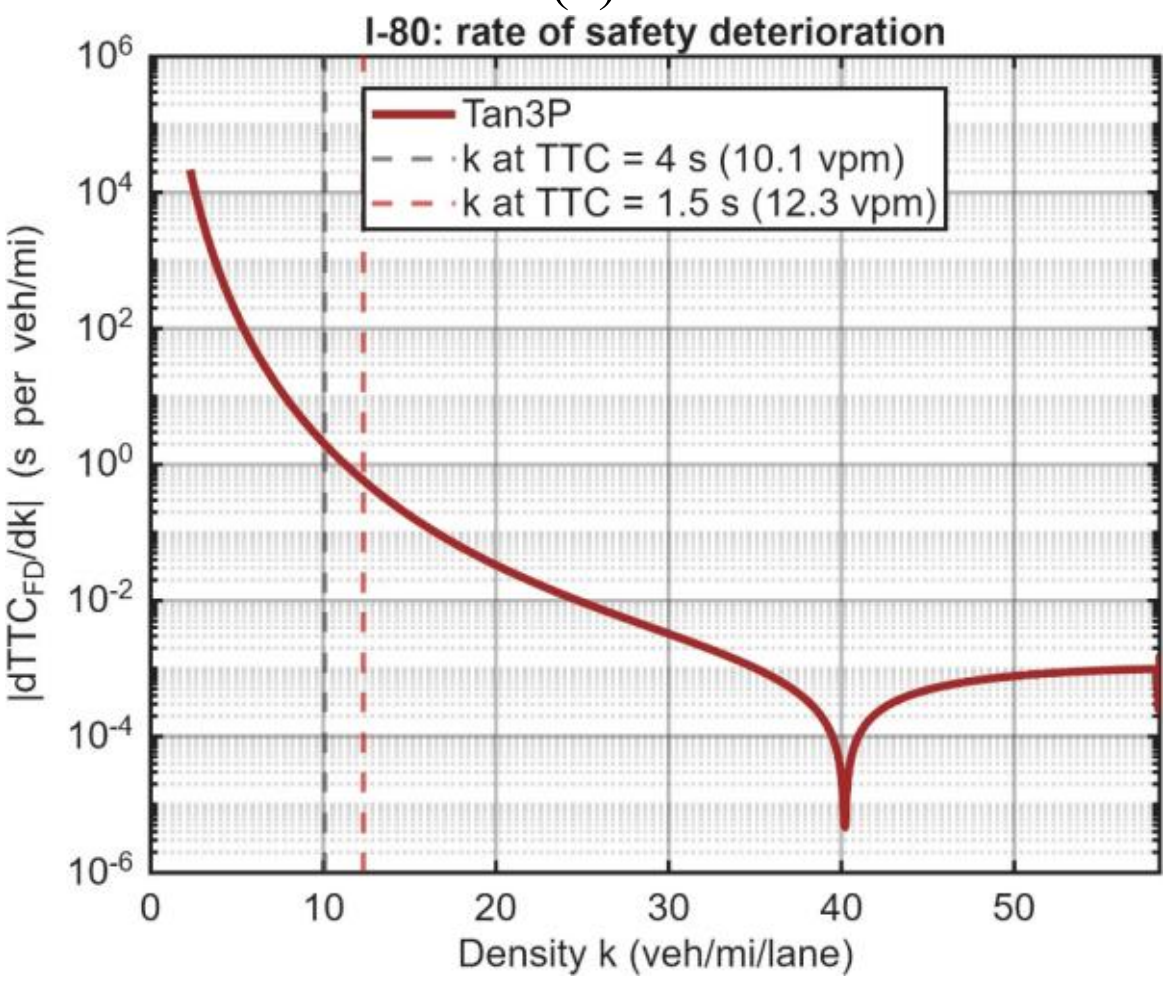

(c)

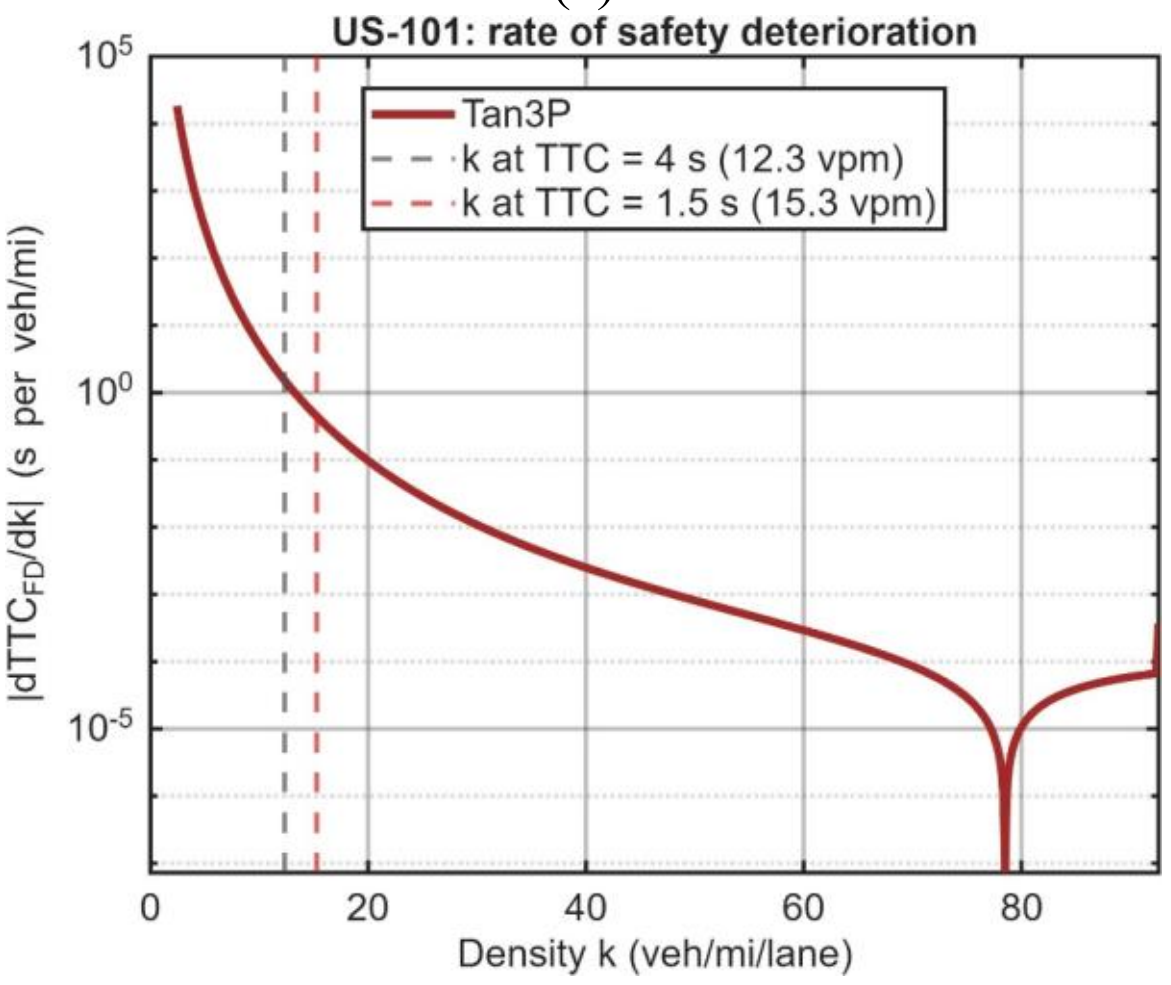

(f)

**Fig. 4.** Gradients of the PeMS speed–density relationships and the resulting rate of safety deterioration for I-80 (a–c) and US-101 (d–f). (a, d) Speed sensitivity $-dv/dk$ of the physically valid models; Tan3P, the best physically valid model, is shown as a bold black line. (b, e) Curvature $d^2v/dk^2$ of the Tan3P model, with the vertical line marking the inflection point of the speed–density curve (21.4 veh/mi on I-80; 31.9 veh/mi on US-101). (c, f) Rate of change of FD-derived TTC, $|dTTC_FD/dk|$, for Tan3P on a logarithmic scale. The dashed vertical lines mark the critical densities at $TTC_{FD}$= 4 s (10.1 and 12.3 veh/mi) and $TTC_{FD}$ = 1.5 s (12.3 and 15.3 veh/mi). The cusps near 40 veh/mi (I-80) and 78 veh/mi (US-101) mark the density at which $TTC_{FD}$ reaches its minimum.

## 6.2 FD-derived TTC and safety-critical density thresholds

Fig. 5 shows the FD-derived $TTC$ obtained by applying Eq. (19) to the physically valid speed-density models, together with the comparison to the observed $TTC$ and the resulting critical densities and their uncertainties for I-80 (Figs. 5(a-d)) and US-101 (Figs. 5(e-h)).

**Shape of the TTC-density relationship.** All the valid models produce the same characteristic shape on both freeways (Fig. 5(a), 5(e)). $TTC_{FD}$ is very large in free flow, drops steeply as density approaches the transition zone and is effectively zero in congestion. Each curve drops from the 60s display limit down to below 4s over a very narrow range: approximately 8.5 to 10.5 veh/mi on I-80 and 9.5 to 14 veh/mi on US-101. The models are in very close agreement as to the shape of the curve and the only real difference is in the point at which the decline starts. This is of course exactly what you would expect from Eq. (19). The $k^3$ term drives the $TTC$ down as density increases and the increasing speed sensitivity as you approach capacity causes the decline to accelerate.

**Comparison with observed TTC.** Fig 5(b) and 5(f) put the FD derived curves in the context of the mean NGSIM TTC in each density bin. On both freeways the IQR across the valid models is very narrow and the median and Tan3P curves are virtually on top of each other, which again confirms the consensus between the models. The observed $TTC$ is quite different though.

I. **I-80.** The bin time goes from approximately 50 seconds at the lowest densities down to about 30 seconds at 15 veh/mi, then declines gradually to about 22 seconds at the 57 veh/mi level.

II. **US-101.** They decline from about 34s to about 21s near 90 veh/mi.

Standard deviations within the bin are quite large on both freeways (around 12-15 seconds). Above about 10 veh/mi, every observed mean is a long way above every FD derived curve.

$TTC_{FD}$ is the minimum margin that equilibrium traffic would leave at a given density. Real drivers will leave larger gaps and will adjust as congestion builds. It's therefore best interpreted as a lower bound which tells you where the safety margin starts to erode rather than as a prediction of the actual TTC that you'll see.

**Critical densities.** The densities at which $TTC_{FD}$ crosses the two thresholds are given in Figs 5(c) and 5(g) along with **Table 4**.

I. **I-80.** The critical density at $TTC$ = 4s is in the range 8.5 to 10.3 veh/mi (Underwood to Kerner–Konhäuser) with a median of 9.6 veh/mi. At 1.5s it is in the range 11.9 to 12.8 veh/mi.

II. **US-101.** Values are higher and more spread out: 9.5 to 14.0 veh/mi at 4s (median 11.9 veh/mi) and 13.4 to 17.5 veh/mi at 1.5s.

For Tan3P, TTC drops below 4s at 10.1 veh/mi on I-80 and 12.3 veh/mi on US-101 (corresponding to about 640 and 830 veh/h per lane respectively). It drops below 1.5s at 12.3 and 15.3 veh/mi (or about 750 and 1,000 veh/h per lane). The higher thresholds on US-101 are again in keeping with its higher free flow speed and more gradual onset of congestion. On both freeways there's only about 2–3 veh/mi between the point at which safety critical following (4s) begins and the point at which it becomes dangerous (1.5s) so the situation can go from being a matter of caution to being dangerous with a very small increase in density.

**Uncertainty of the critical density.** The bootstrap distributions of the Tan3P critical density at $TTC$ = 4s (Fig 5(d), 5(h)) are unimodal and approximately symmetric about the point estimates with all 200 refits converging on both freeways. The 95% CIs are 10.06 to 10.10 veh/mi on I-80 and 12.30 to 12.36 veh/mi on US-101 (widths of just 0.04 and 0.06 veh/mi respectively). The one year data therefore fix the thresholds very precisely. The spread between the models is much larger at around 1.8 veh/mi on I-80 and 4.5 veh/mi on US-101. The choice of speed-density model is therefore the dominant source of uncertainty and this highlights the importance of calibrating a number of models and checking them for physical plausibility. The systematic gap between $TTC_{FD}$ and the observed $TTC$ is quantified and corrected by the gap acceptance factor.

**Table 4.** Critical densities (veh/mi/lane) and flows (veh/h/lane) at which FD-derived TTC falls below 4 s and 1.5 s, for the physically valid models.

| Model | US-101 $k_4$ | US-101 $q_4$ | US-101 $k_{1.5}$ | US-101 $q_{1.5}$ | I-80 $k_4$ | I-80 $q_4$ | I-80 $k_{1.5}$ | I-80 $q_{1.5}$ |
| --- | --- | --- | --- | --- | --- | --- | --- | --- |
| Underwood | 9.46 | 637 | 13.39 | 847 | 8.53 | 538 | 12.16 | 705 |
| Northwestern | 11.63 | 779 | 14.99 | 971 | 9.33 | 592 | 12.09 | 726 |
| Drake | 11.63 | 779 | 14.99 | 971 | 9.33 | 592 | 12.09 | 726 |
| Papageorgiou | 11.87 | 793 | 15.20 | 984 | 9.77 | 619 | 12.31 | 745 |
| Newell | 12.19 | 823 | 14.76 | 973 | — | — | — | — |
| Kühne | 9.72 | 653 | 14.00 | 885 | 8.97 | 556 | 12.82 | 736 |
| Kerner–Konhäuser | 13.95 | 913 | 17.54 | 1,124 | 10.31 | 648 | 12.80 | 774 |
| Del Castillo–Benítez | 11.96 | 809 | 14.56 | 960 | 9.49 | 607 | 11.86 | 723 |
| Lee | 12.32 | 826 | 15.27 | 997 | 10.07 | 640 | 12.33 | 753 |
| Gaddam | 11.87 | 793 | 15.20 | 984 | 9.77 | 619 | 12.31 | 745 |
| **Tan3P** | **12.33** | **827** | **15.27** | **998** | **10.08** | **641** | **12.32** | **753** |
| Range (median) of $k_4$ | 9.46–13.95 (11.87) | | | | 8.53–10.31 (9.63) | | | |

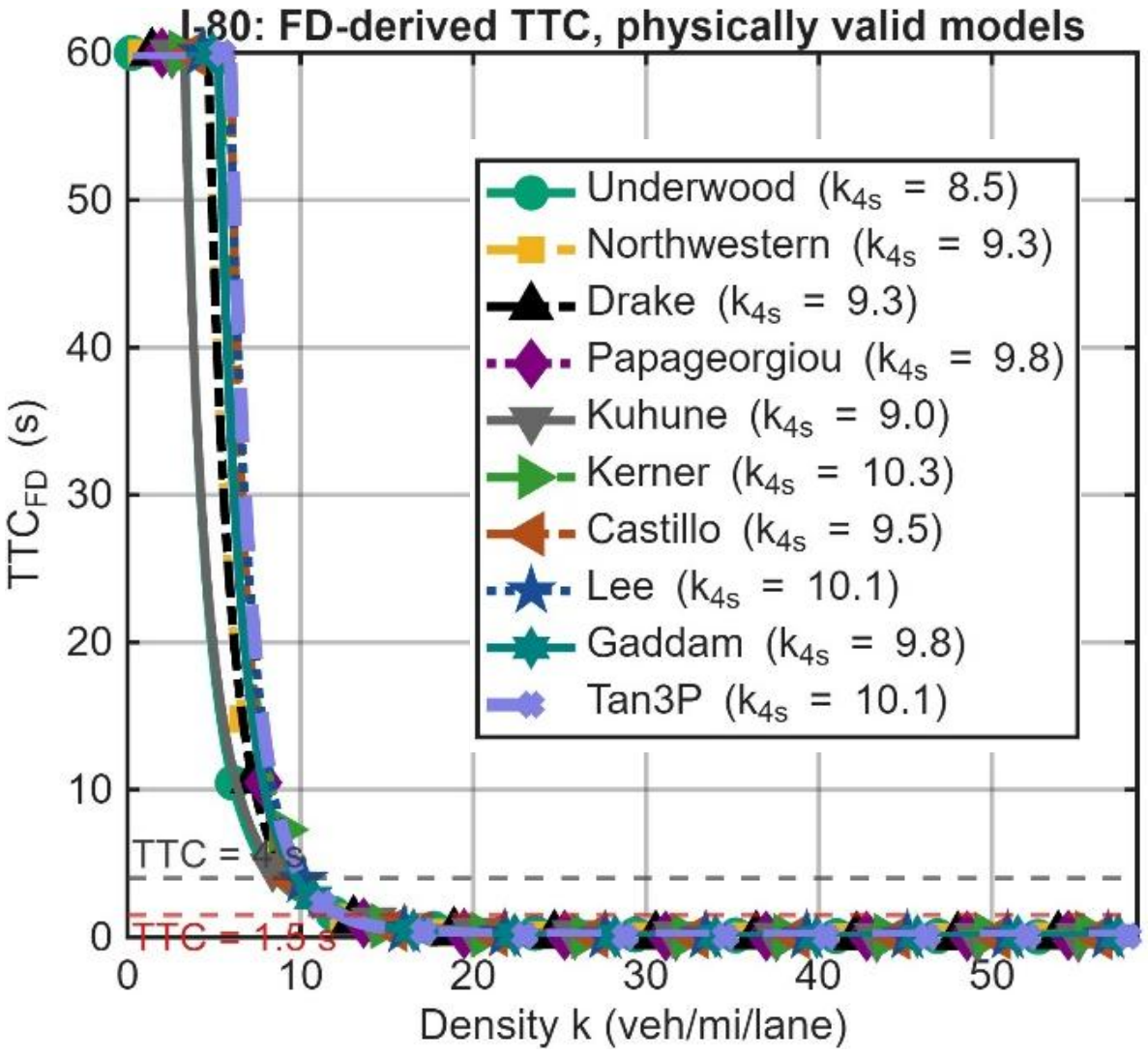

(a)

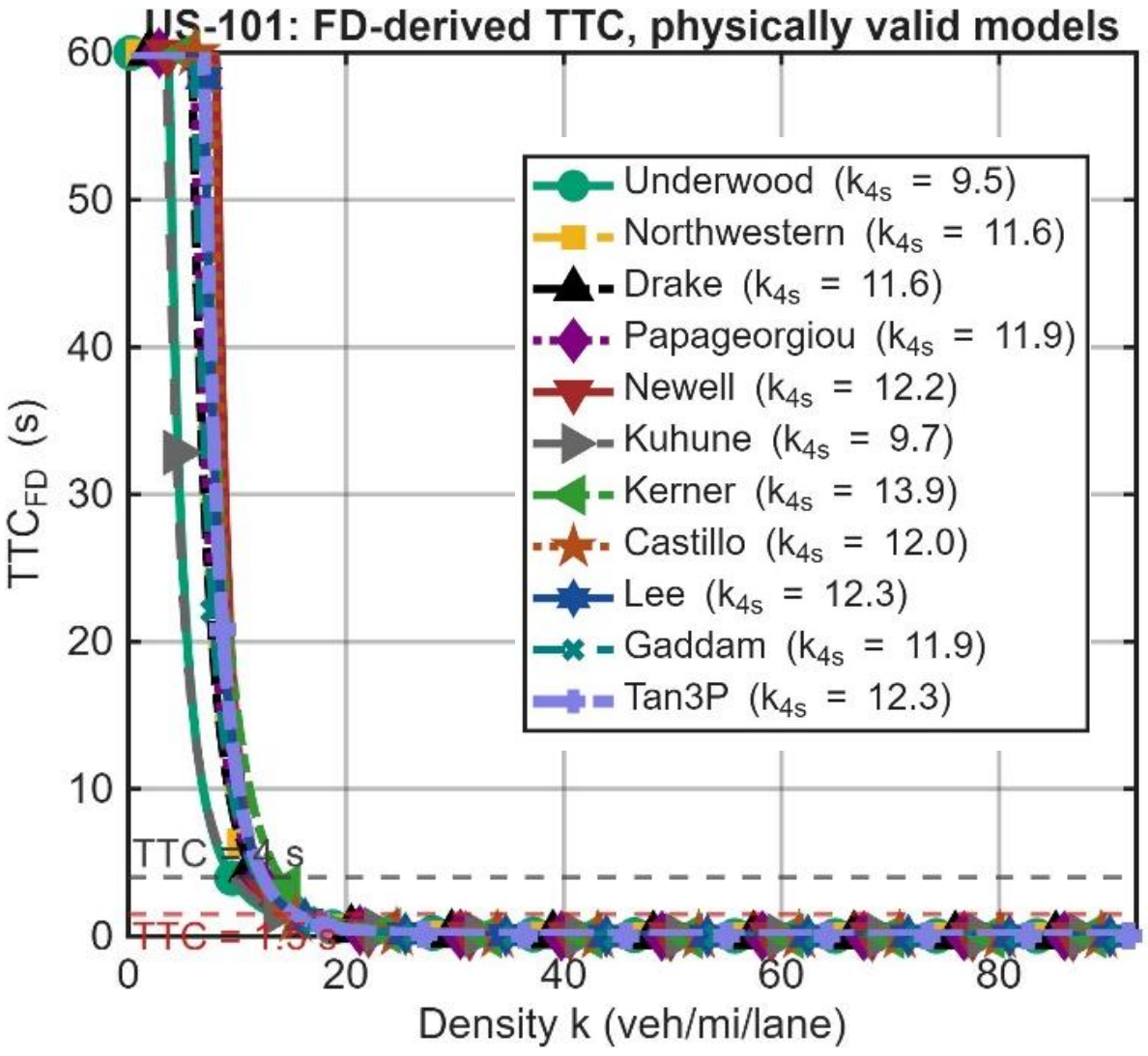

(e)

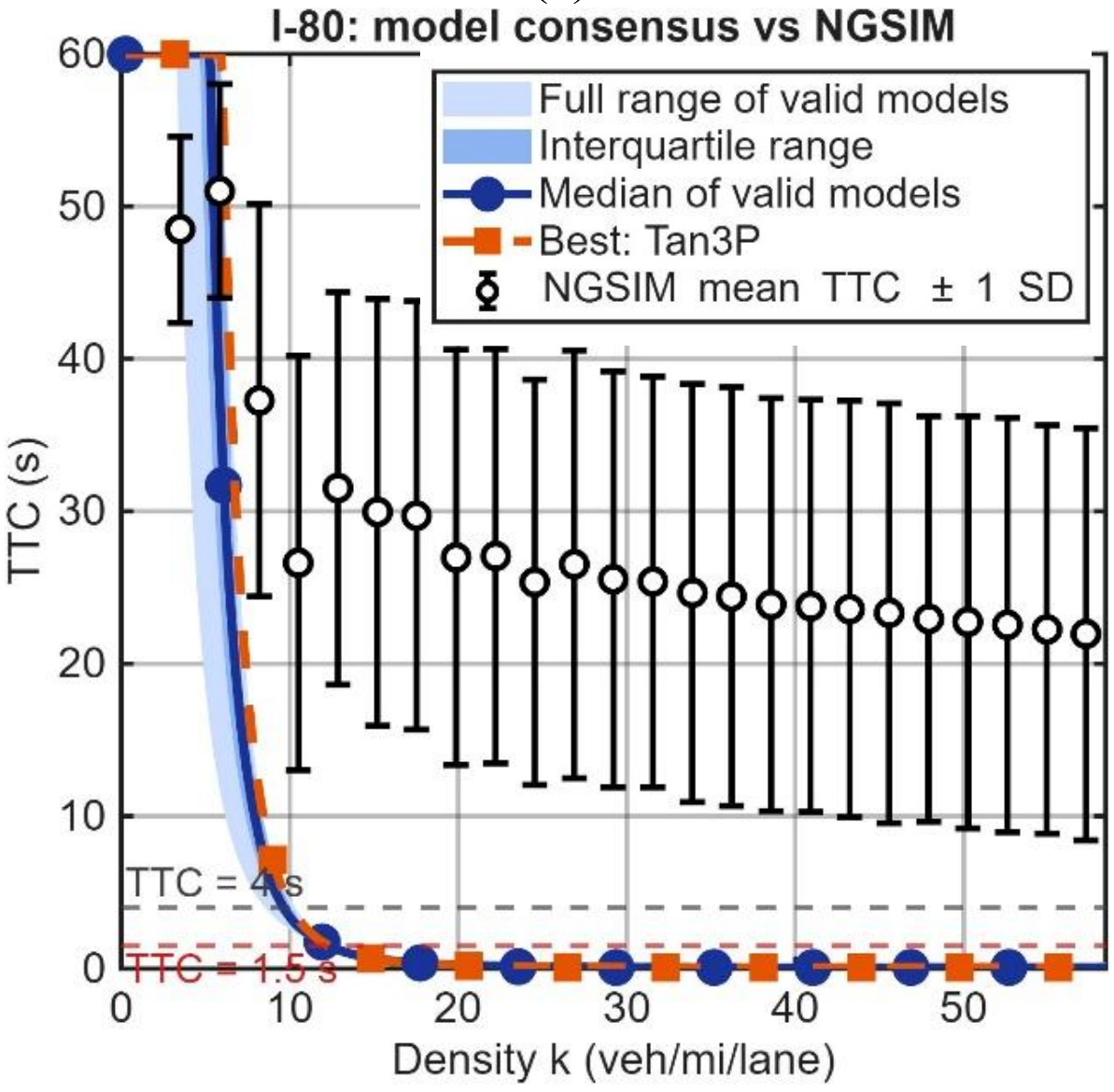

(b)

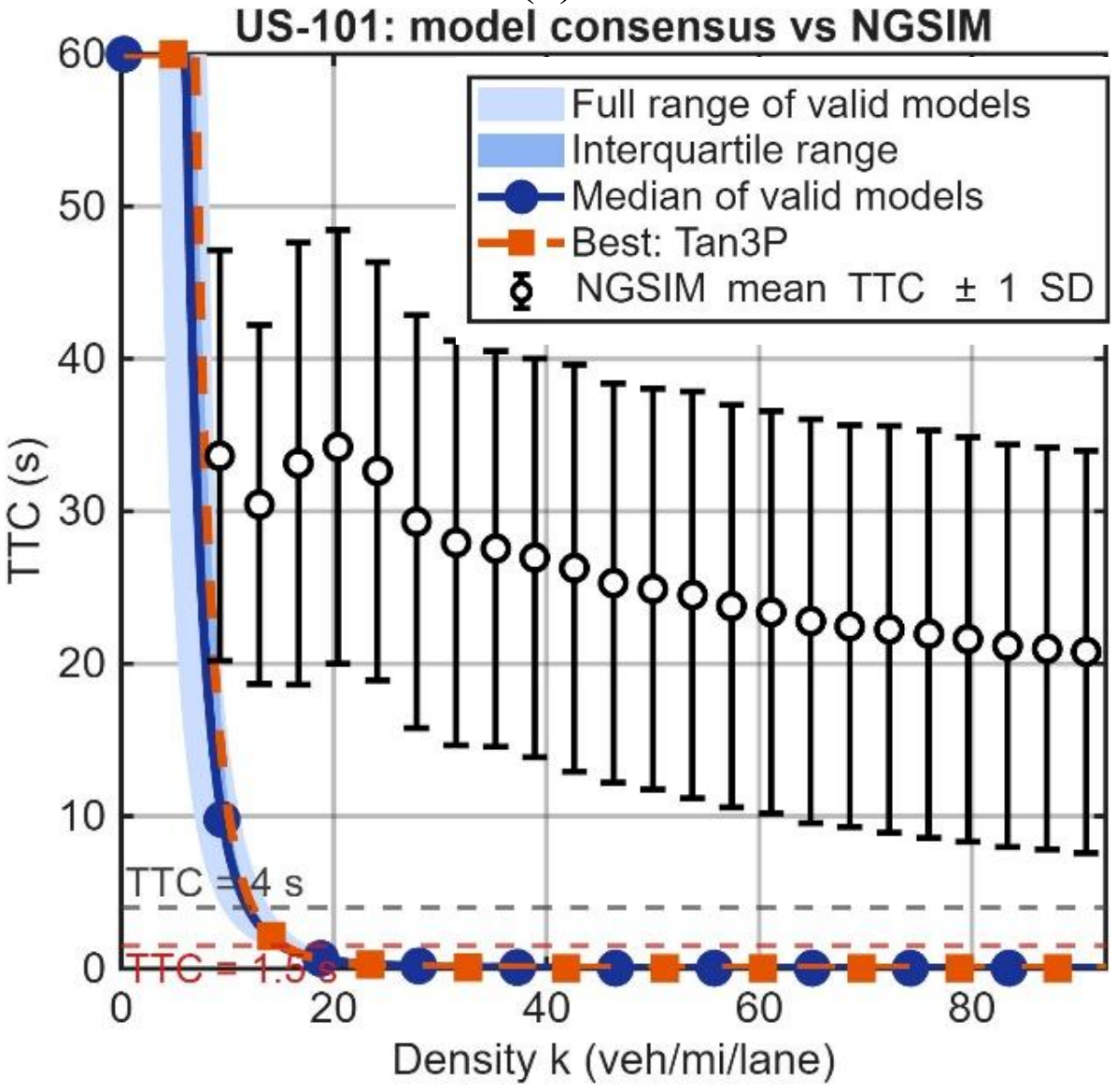

(f)

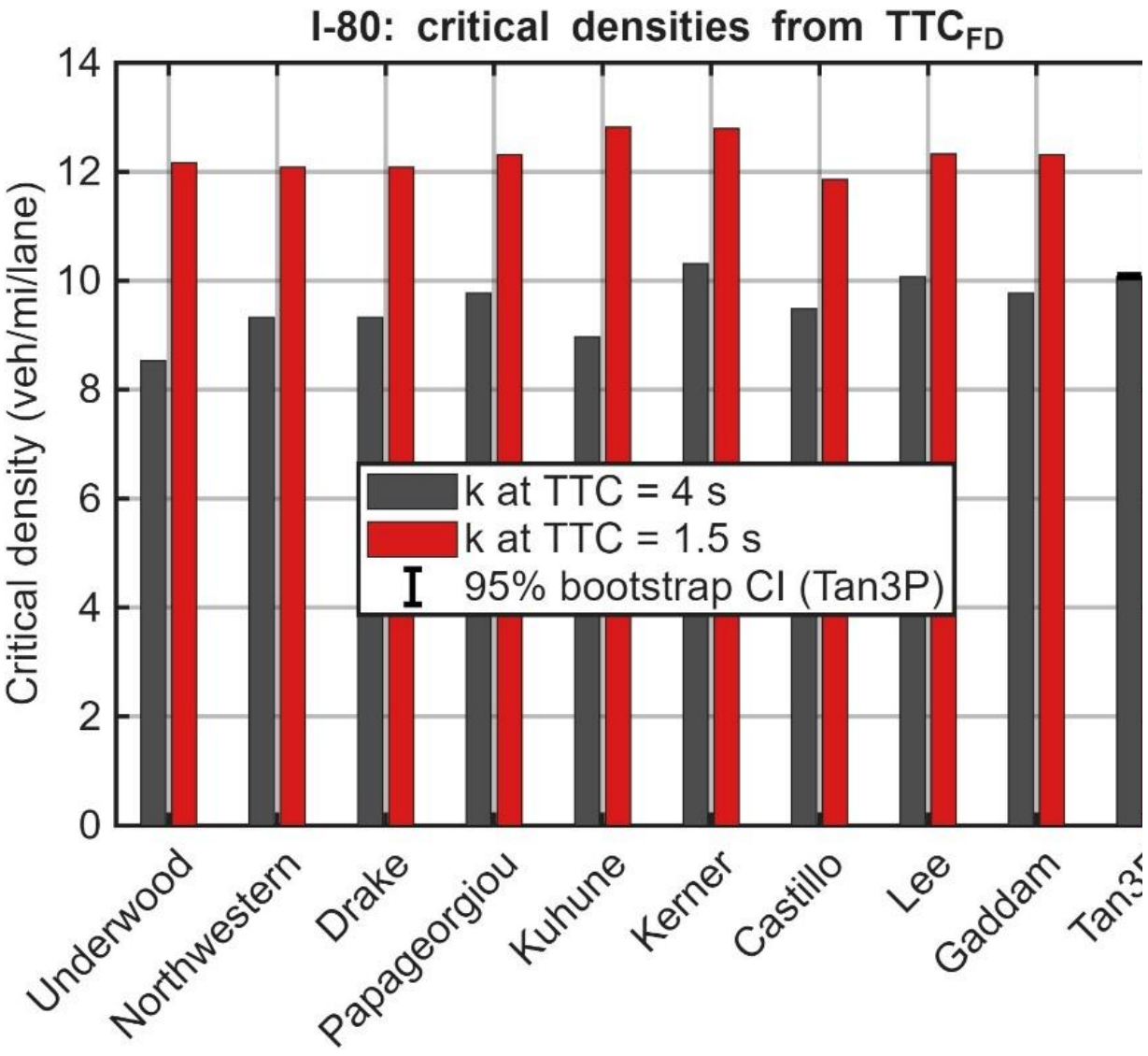

(c)

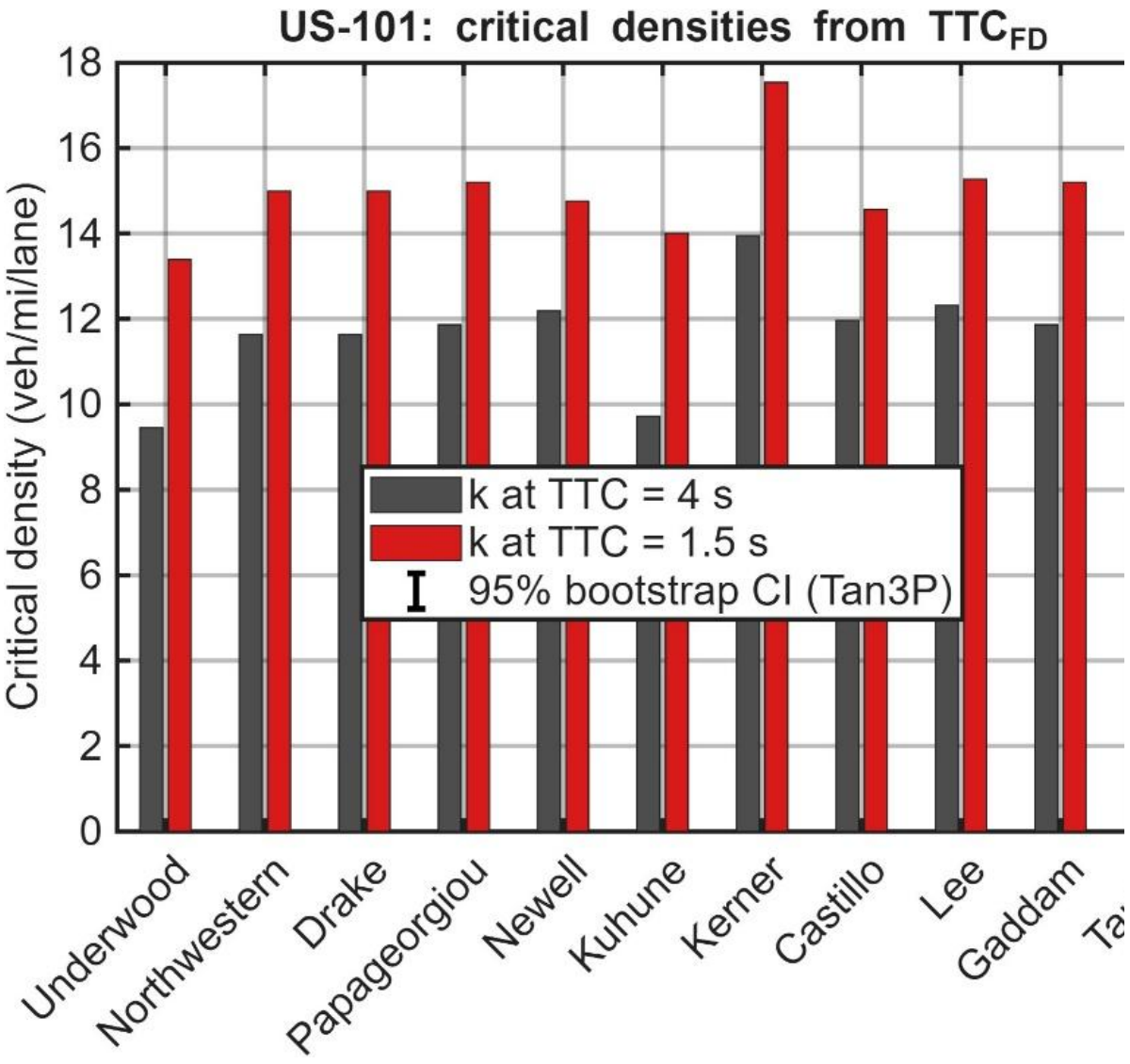

(g)

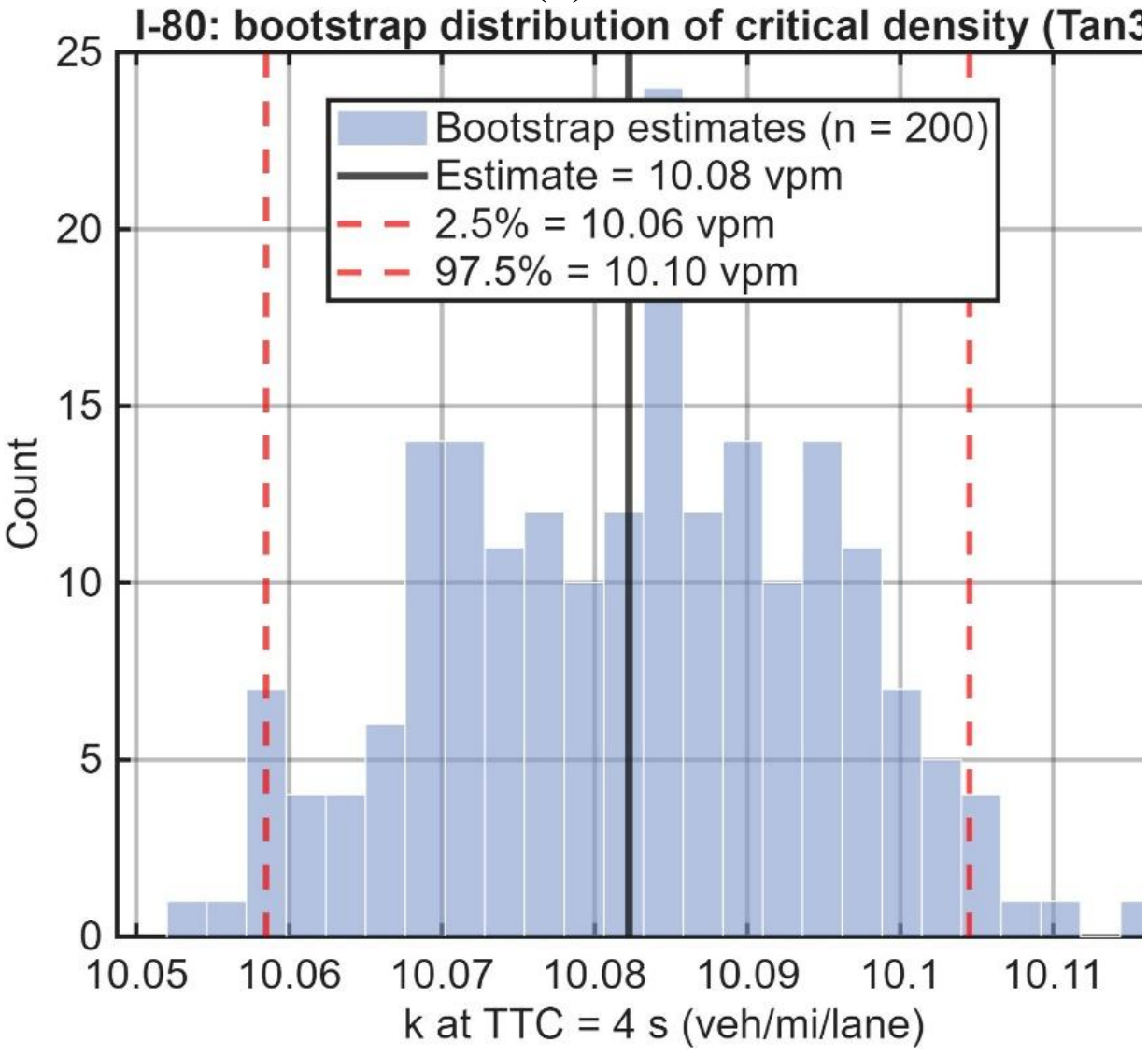

(d)

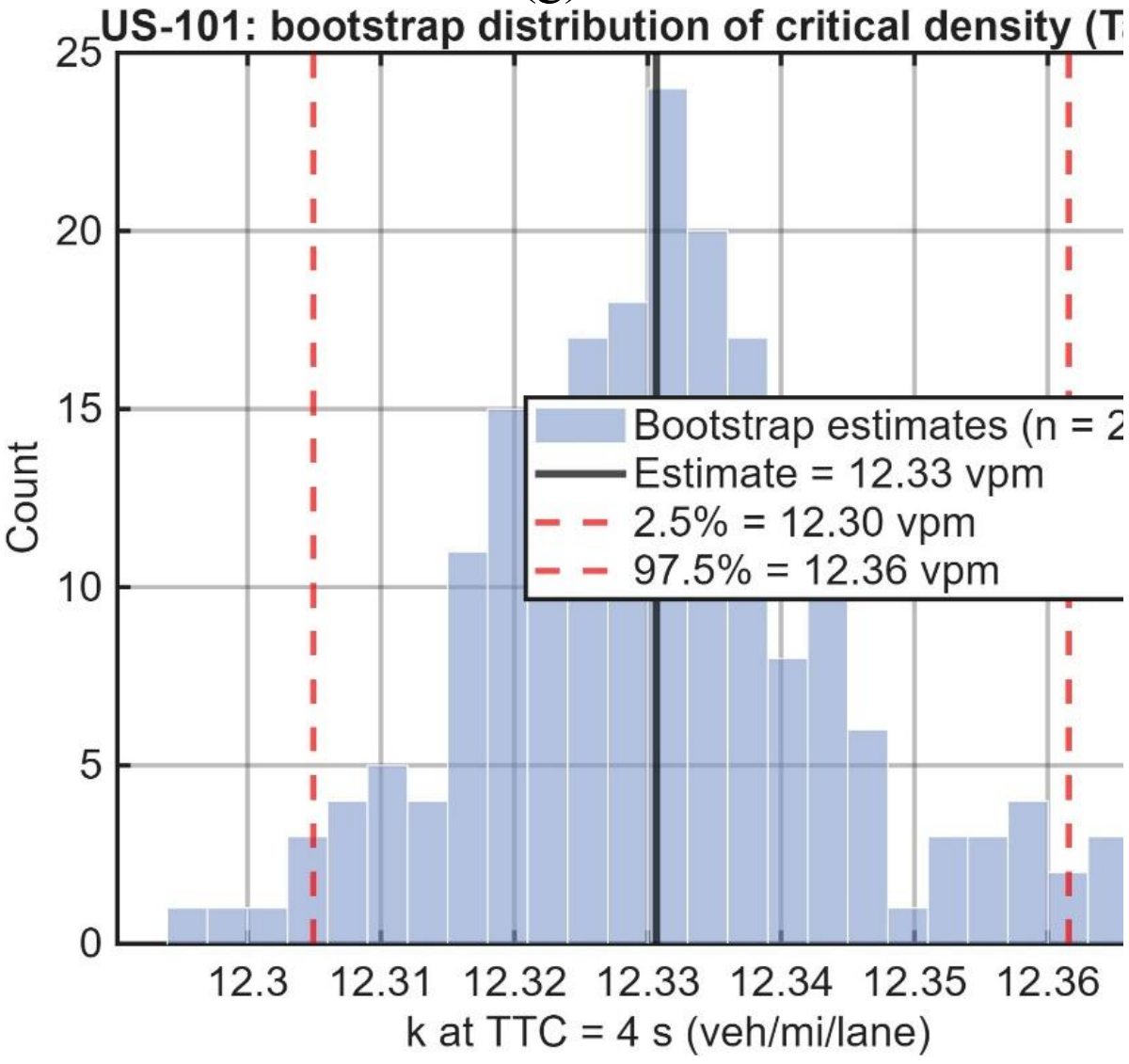

(h)

**Fig. 5.** FD-derived TTC for I-80 (a–d) and US-101 (e–h): (a, e) TTC_FD of the physically valid models; (b, f) model consensus compared with NGSIM mean TTC (± 1 SD); (c, g) critical densities at TTC = 4 s and 1.5 s; (d, h) bootstrap distributions of the Tan3P critical density at TTC = 4 s.

## 6.3 Observed TTC and its dependence on traffic state

Before the FD-derived $TTC$ is corrected, the observed NGSIM data are looked at to see how TTC varies with traffic conditions. Fig. 6 shows the relationship between closing pair $TTC$ and local density, follower speed and local flow on I-80 (Fig. 6(a-d)) and US-101 (Fig. 6(e-h)). The binned means and medians are used to summarise the large scatter in the individual interactions.

**TTC and density.** On both freeways $TTC$ clearly and consistently decreases with density (Figs. 6(a), 6(e)). On I-80 the binned mean goes from around 38 seconds at the lowest densities down to around 25 seconds at 50 veh/mi and about 15 seconds at 250 veh/mi. US-101 is very similar, going from around 40 seconds to around 14 seconds. The drop is very steep at low density and then progressively flattens out in the congestion regime, which is consistent with a power law or exponential decay rather than a linear one. At the level of individual vehicle pairs the correlation is very weak: on I-80 Pearson $r = -0.156$ and Spearman $\rho = -0.196$; on US-101: $r = -0.237$ and $\rho = -0.296$. Spearman's $\rho$ is in fact greater in magnitude than Pearson's r on both freeways which is indicative of a monotonic but non-linear relationship. The combination of a very weak individual correlation and a very strong aggregate trend is of course important. There is a great deal of variation in $TTC$ between vehicle pairs at any given density, but the density conditioned average follows a very well defined curve. That average is precisely the kind of thing a macroscopic FD based model would be expected to reproduce.

**TTC and speed.** Follower speed is pretty much unrelated to TTC on I-80 ($r = 0.006$, $\rho = 0.010$) and only very weakly and positively related on US-101 ($r = 0.140$, $\rho = 0.187$) (Figs. 6(b), 6(f)). Aside from the lowest speed bins the binned means stay pretty much between 16 and 23 seconds across the speed range observed. The weak positive relationship on US-101 is due to the congested conditions in which the NGSIM was recorded. At low speeds you have stop and go traffic with a lot of closing in at very short headways. At higher speeds the flow is more stable and the gaps are longer. The regular oscillations in the US-101 binned values are almost certainly due to the way the speeds are discretised in the trajectory data rather than any actual driver behaviour. Speed on its own is therefore a very poor predictor of rear-end conflict risk and density should be the explanatory variable.

**TTC and flow.** $TTC$ decreases with local flow on I-80 ($r = -0.171$, $\rho = -0.183$), going from around 38 s at very low flows down to around 13 s above 3,500 veh/h (Fig 6(c)). On US-101 the relationship is much weaker ($r = -0.084$, $\rho = -0.052$) (Fig 6(g)). After a sharp initial drop the binned mean stays near 20 s right up to about 2,500 veh/h before declining slowly. As the same flow occurs in both uncongested and congested states, flow mixes in conditions with very different spacing and this weakens the relationship with $TTC$. The lower envelope visible in both of the flow scatter plots is the bound on closing speed at a given spacing.

**TTCs by density quartile.** The cumulative distributions in Figs 6(d) and 6(h) clearly show a systematic shift towards shorter TTC as density increases. On I-80 the median $TTC$ drops from 18.6s in the lowest density quartile to 15.2s, 13.8s and 12.2s in the subsequent quartiles. On US-101 it falls from 21.8s to 17.4s, 15.1s and 11.8s. The Kruskal-Wallis test rejects the null hypothesis of equal distributions across the quartiles on both freeways (H = 58,064 on I-80 and 104,151 on US-101; $p < 0.001$). The Kolmogorov-Smirnov test comparing the distributions below and above the median gives $D = 0.148$ and 0.238 respectively (both $p < 0.001$). With such large samples statistical significance is guaranteed but the magnitude of D is such that the shift is also very substantial in practice, particularly on US-101. In each quartile the mean is greater than the median, confirming the right skew of the TTC distribution. The shift is at the short end of the distribution: the proportion of interactions below 10s increases substantially from Q1 to Q4.

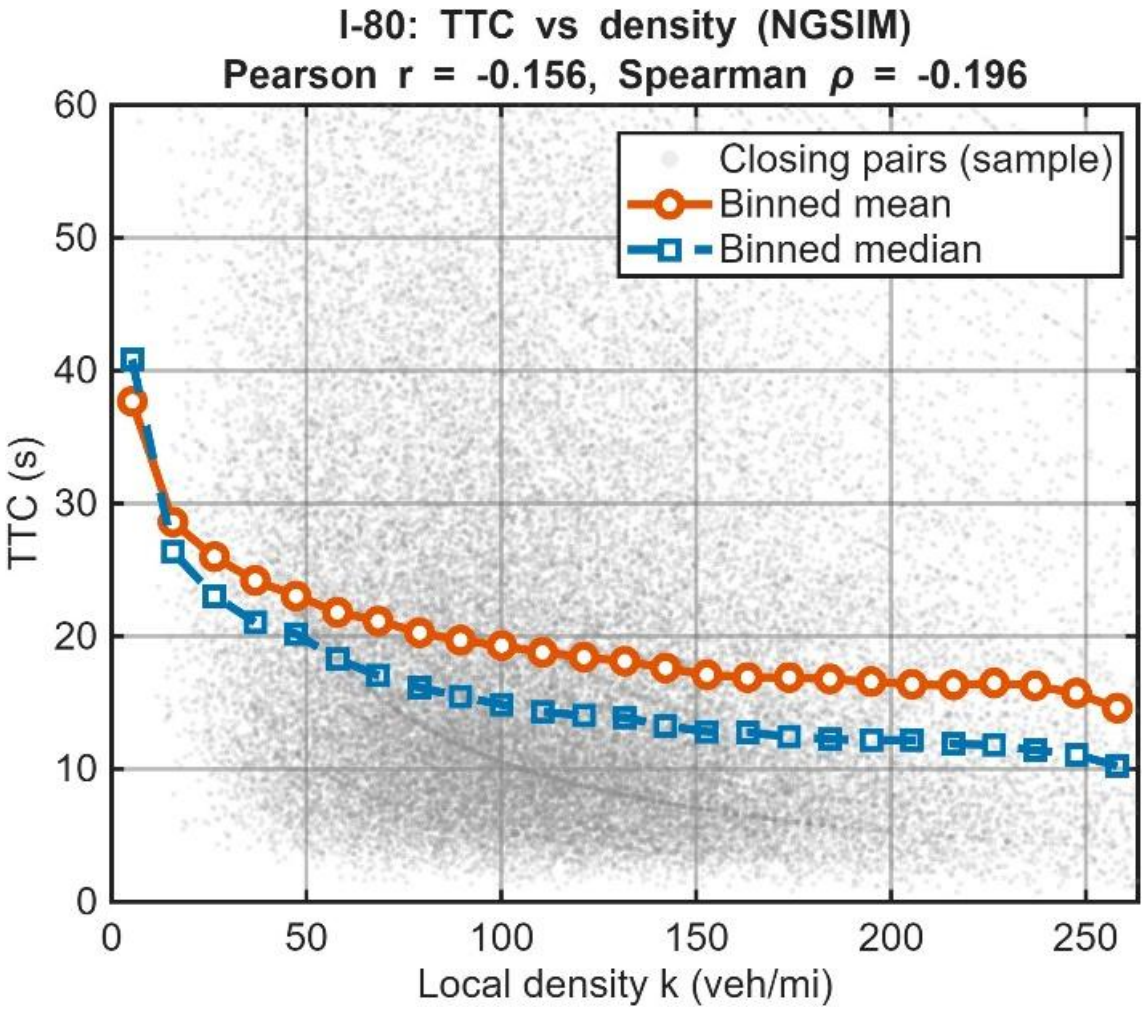

(a)

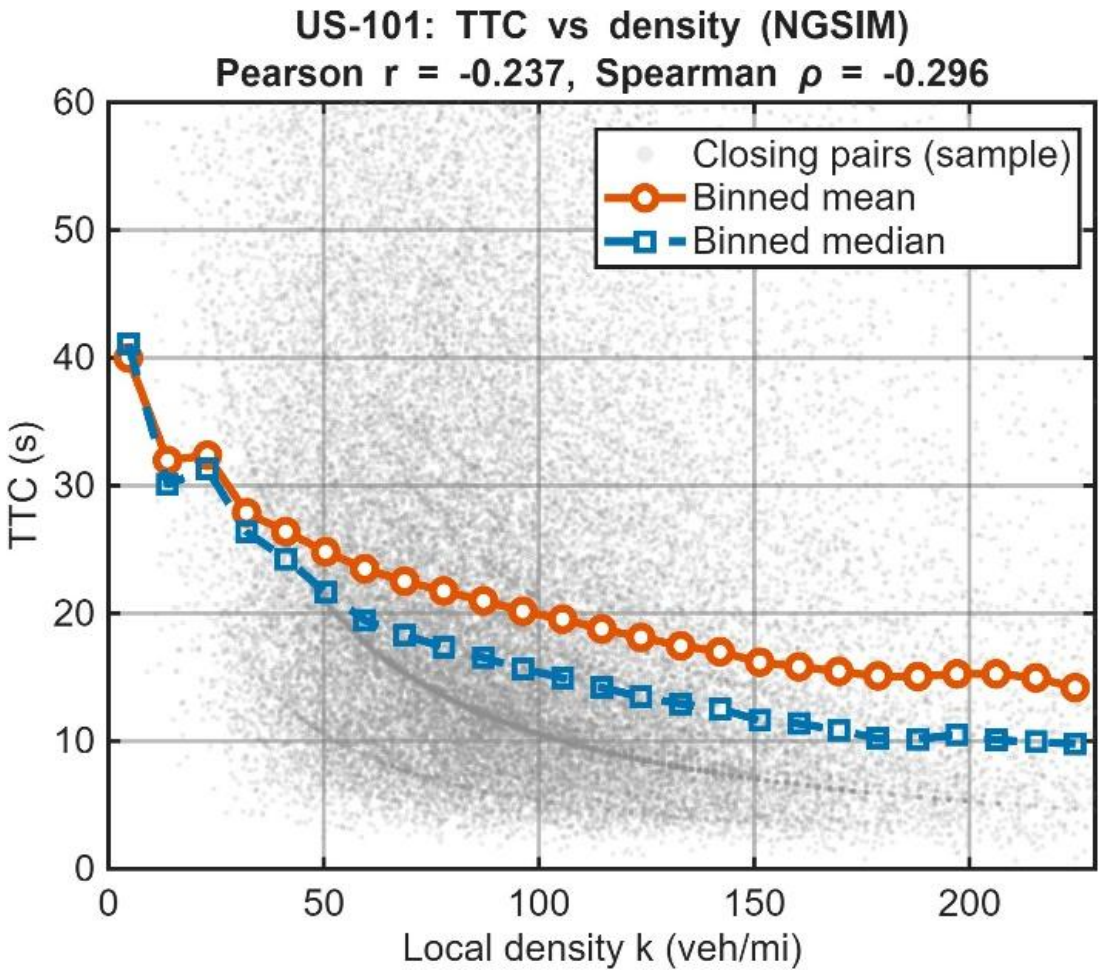

(e)

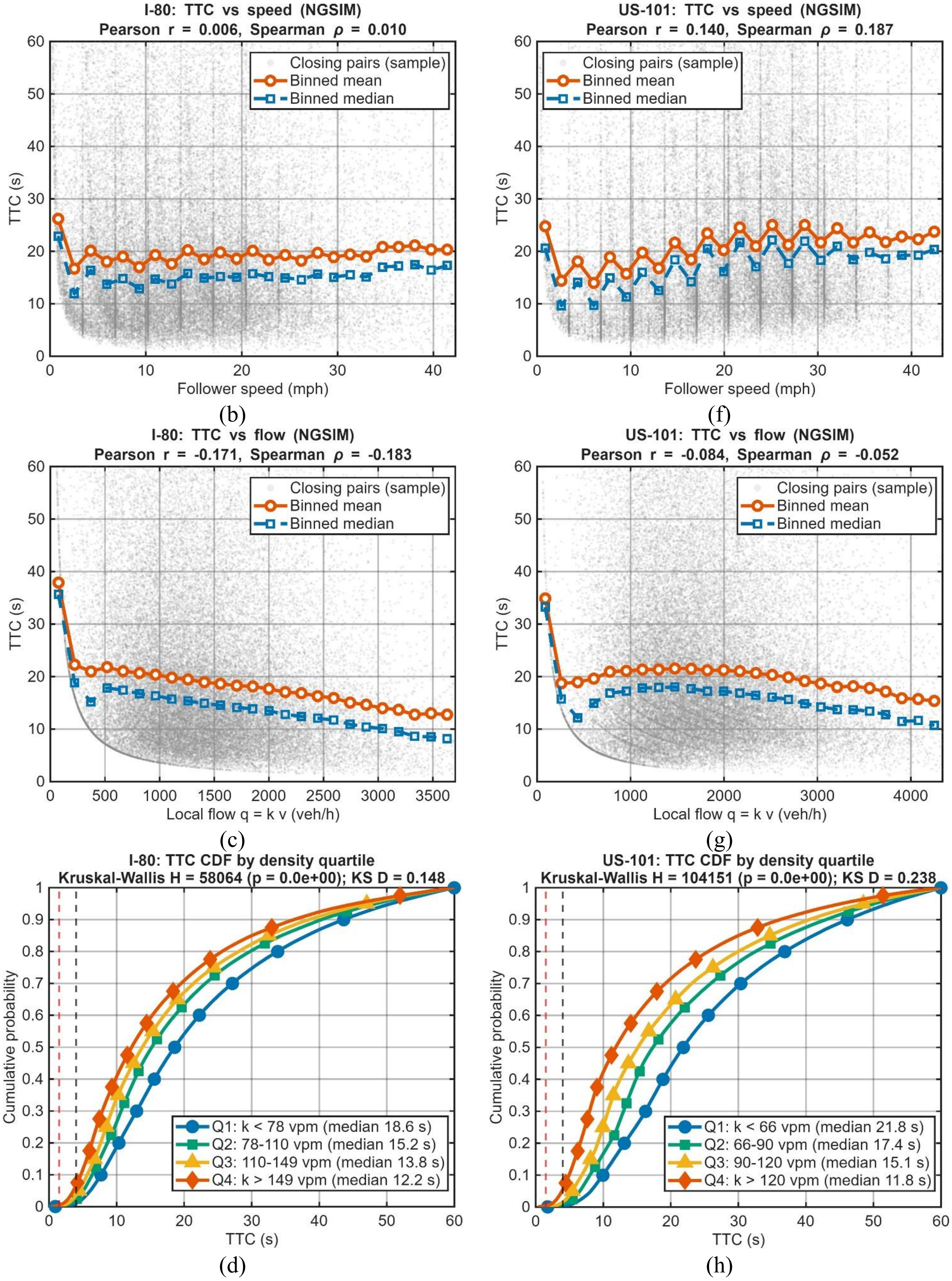

**Fig. 6.** Observed NGSIM TTC for I-80 (a–d) and US-101 (e–h): TTC against (a, e) local density, (b, f) follower speed and (c, g) local flow, with binned means and medians; (d, h) cumulative TTC distributions by density quartile, with Kruskal–Wallis and Kolmogorov–Smirnov test statistics.

**Implications.** There is a clear decline in observed $TTC$ with density on both freeways, though this is far more gradual than the FD-derived $TTC$ which plummets to near zero within about 15 veh/mi. Drivers are therefore operating with margins well above the equilibrium minimum and these margins increase as the traffic gets denser. The power law analysis and the gap acceptance correction in the following sections quantify this systematic difference.

## 6.4 Power-law structure of FD-derived and observed TTC

Fig 7 looks at the functional form of the $TTC$-density relationship on log axes. It shows the FD-derived $TTC$s of the physically valid models, the binned NGSIM $TTC$ and a comparison of the fitted exponents for I-80 (Fig 7(a-c)) and US-101 (Fig 7(d-f)).

FD derived TTC. On log-log axes the FD derived $TTC$ curves of all the valid models lie very close to straight lines, parallel to the reference slope of b = -3 (Figs 7(a), 7(d)).

I. **I-80.** The fitted exponents range from −3.15 (Del Castillo–Benítez) to −2.57 (Underwood) and Tan3P gives b = −2.94.
II. **US-101.** Range is −3.19 (Newell) to −2.55 (Underwood), b = −2.96 for Tan3P.

The vast majority of the models achieve $R^2$ values in the range 0.86 to 0.999. The lowest $R^2$ is Kerner-Konhäuser on I-80 at 0.744, whose curve is the one that bends most sharply in the immediate vicinity of its sharp transition. The log-log form is clearly superior to the log-linear form for all of the valid models. The AIC is reduced by 631 to 2923 on I-80 and by 934 to 3041 on US-101 (that's well beyond the conventional 10 AIC threshold). The FD-derived $TTC$ therefore decays as a power of density rather than as an exponential.

The clustering of the exponents around -3 is perfectly understandable. The k^3 term in equation (19) is by far the most important term in the density dependence, the speed sensitivity |dv/dk| varying very slowly. Underwood's slightly shallower exponent (around -2.55) is a direct result of his exponential speed function which becomes increasingly sensitive as density falls and this in part offsets the k^3 term. The biggest departures from the straight lines are seen above about 40 veh/mi on I-80 and 70 veh/mi on US-101 where the curves either level off or actually start to bend slightly upwards. That's precisely what we'd expect given the minimum in the $TTC_{FD}$.

We observed the TTC. The binned NGSIM means behave very differently (Figs 7(b), 7(e)). They do also decline with density on log axes, but with a much shallower slope and their 95% CIs are very narrow.

I. **I-80.** The power law $TTC = 66.56k^{(-0.281)}$ fits extremely well ($R^2$ = 0.883) and is a far superior fit to the exponential form ($R^2$ = 0.691).
II. **US-101.** The power law $TTC = 63.72k^{-}0.243$ gives $R^2$ = 0.909, the exponential form fits slightly better ($R^2$ = 0.942).

The US-101 bins cover only a single decade of density (roughly 9 to 91 veh/mi). Over such a short range a power law and an exponential are very difficult to tell apart and both describe the data adequately. The power law is retained in both cases for consistency and because it is combined multiplicatively with the FD-derived power law (Eq 44).

For individual vehicle pairs neither form accounts for much of the variance ($R^2$ = 0.04 on I-80 and $R^2$ = 0.10 on US-101). The power law signal only emerges when the large amount of variability between individual interactions is averaged out.

**Comparison of exponents.** Figs 7(c) and 7(f) summarise the key result of this subsection. All valid models give an FD-derived exponent in the range of approximately −2.5 to −3.2 (very close to the Greenshields value of −3). The observed exponents are −0.281 on I-80 and −0.243 on US-101 (roughly an order of magnitude shallower). In practical terms a 1% increase in density leads to a 3% reduction in equilibrium $TTC$, but only a 0.25% reduction in observed $TTC$.

**Interpretation:** Eq (19) is for steady state traffic in which every vehicle maintains precisely the spacing that its equilibrium speed permits. Real drivers don't do this. They maintain margins in excess of the minimum and in fact increase those margins relative to the equilibrium value as the density increases, which more than compensates for the deterioration that equilibrium theory would otherwise predict.

The difference in the exponents (about 2.7 on both freeways) is a measure of the strength of this gap acceptance behaviour. It shows that a density dependent correction which grows as $k^{2.4}$ to $k^{2.9}$ is required to bring the FD derived TTC into line with observation. Estimating that correction is the subject of the next subsection.

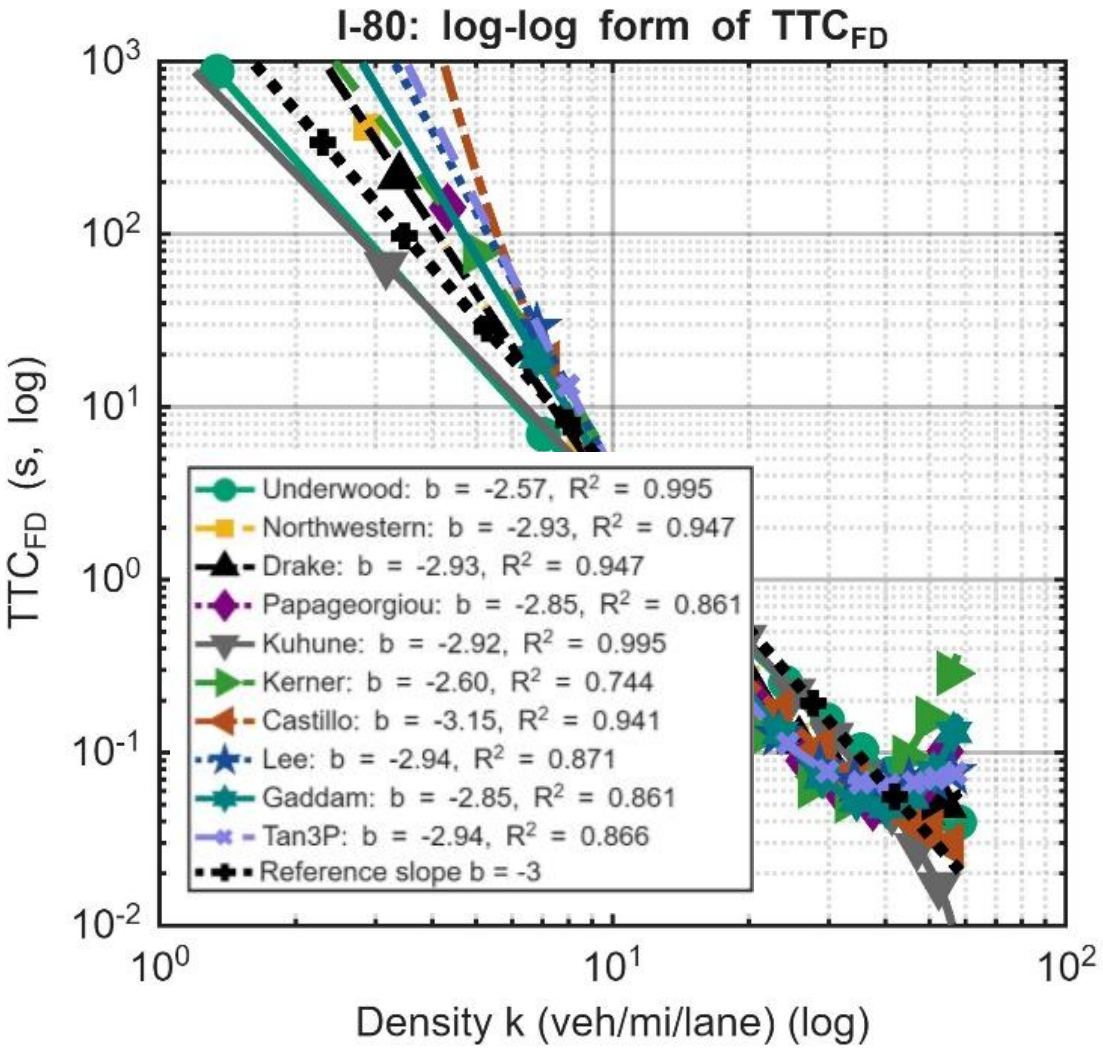

(a)

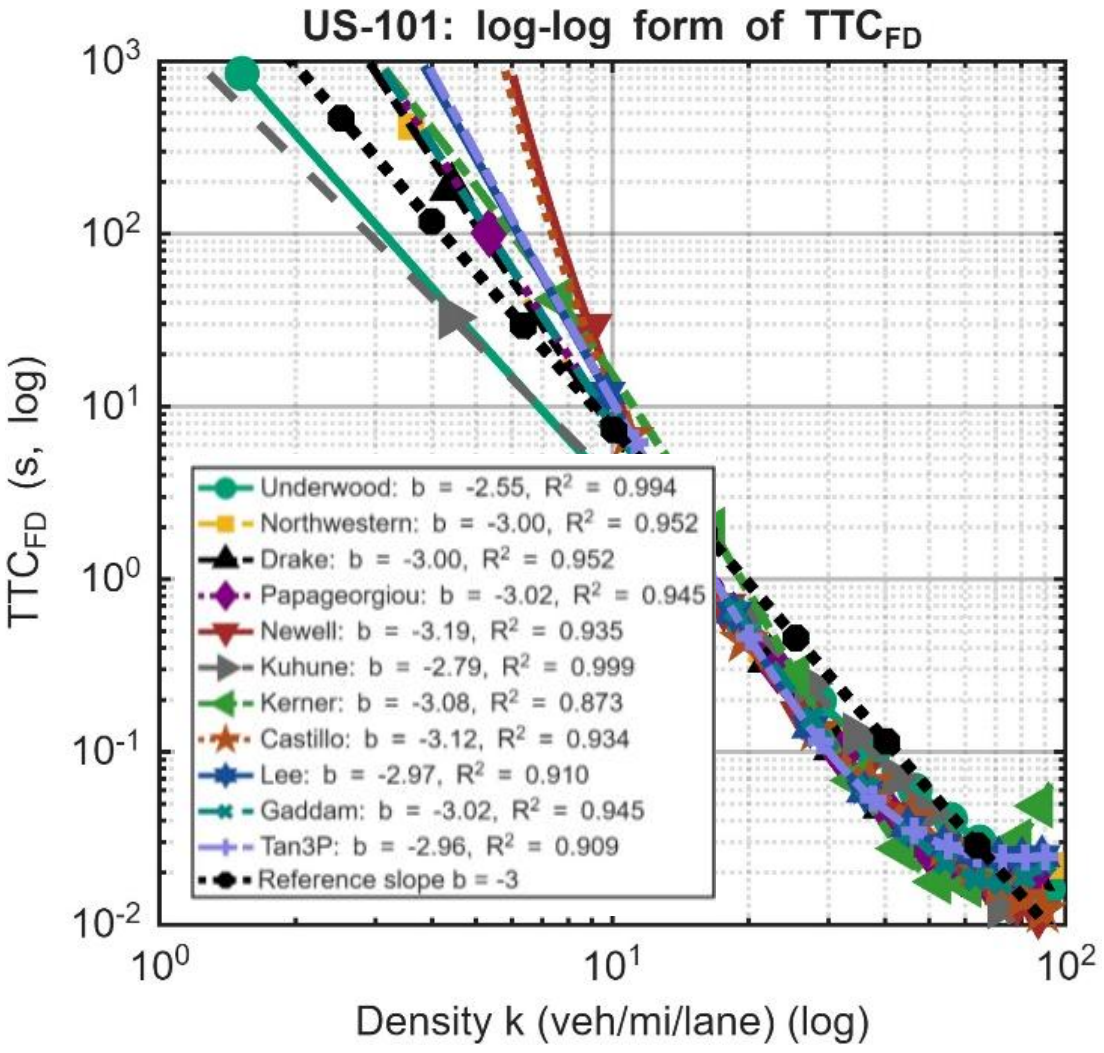

(d)

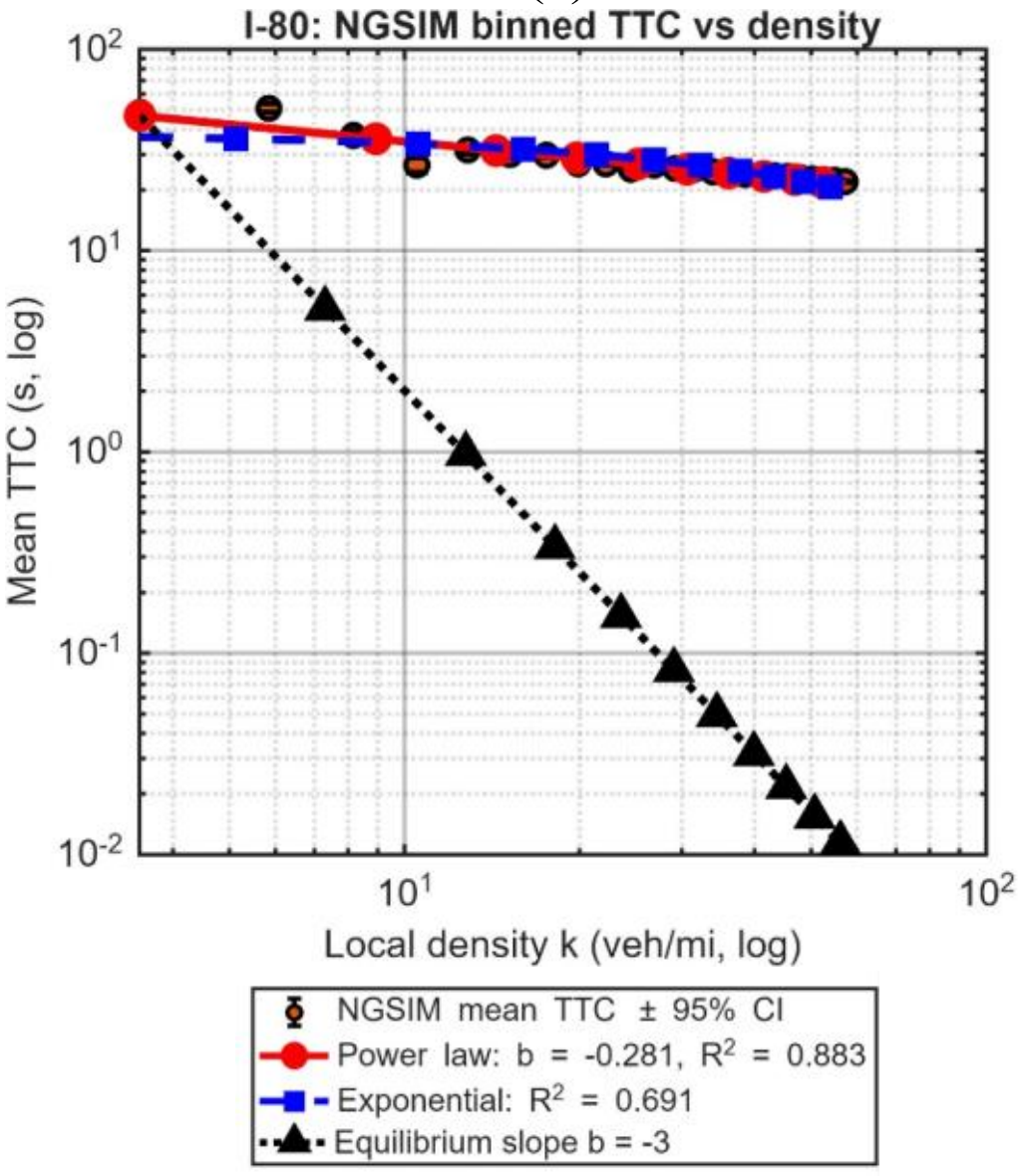

(b)

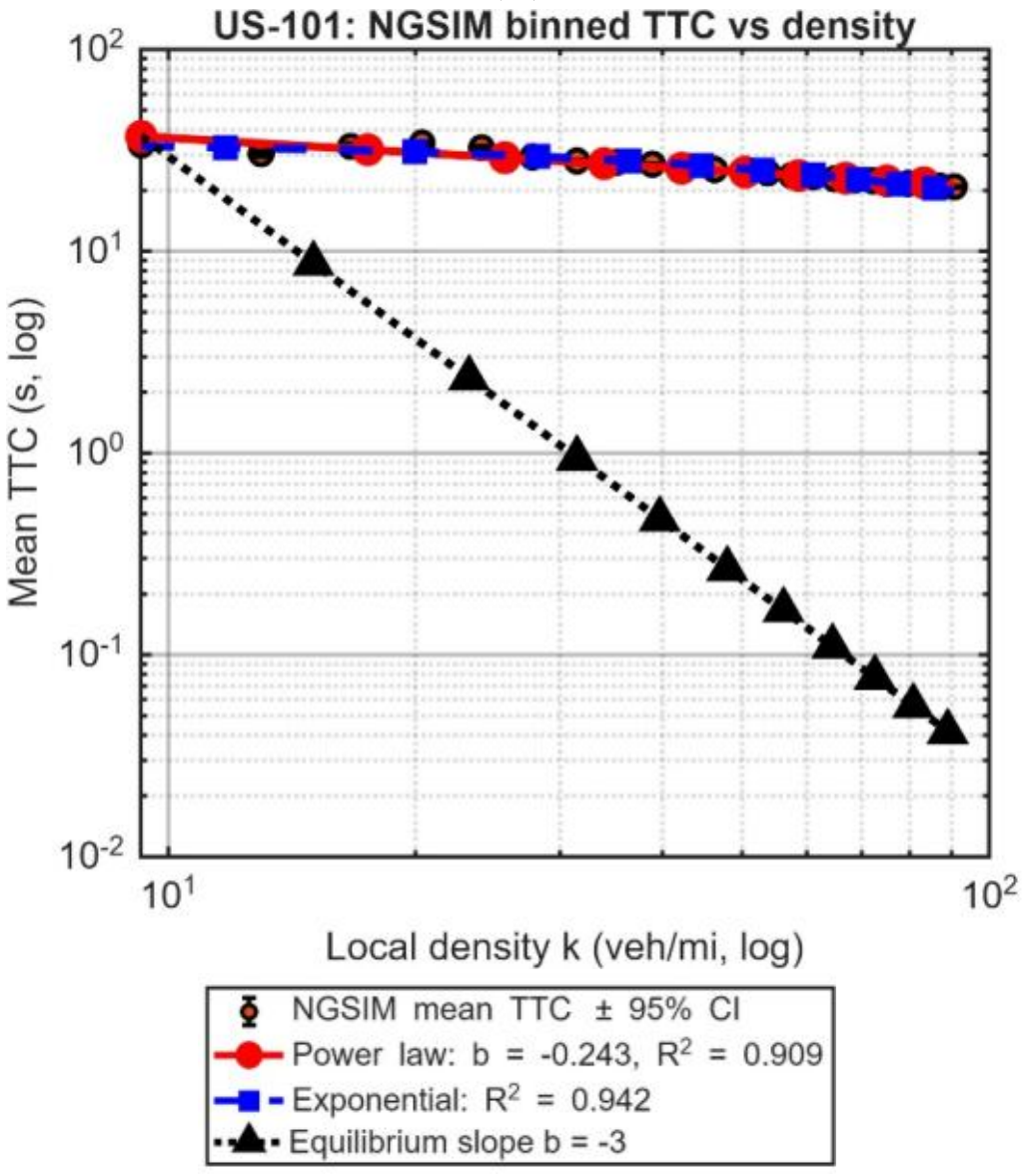

(e)

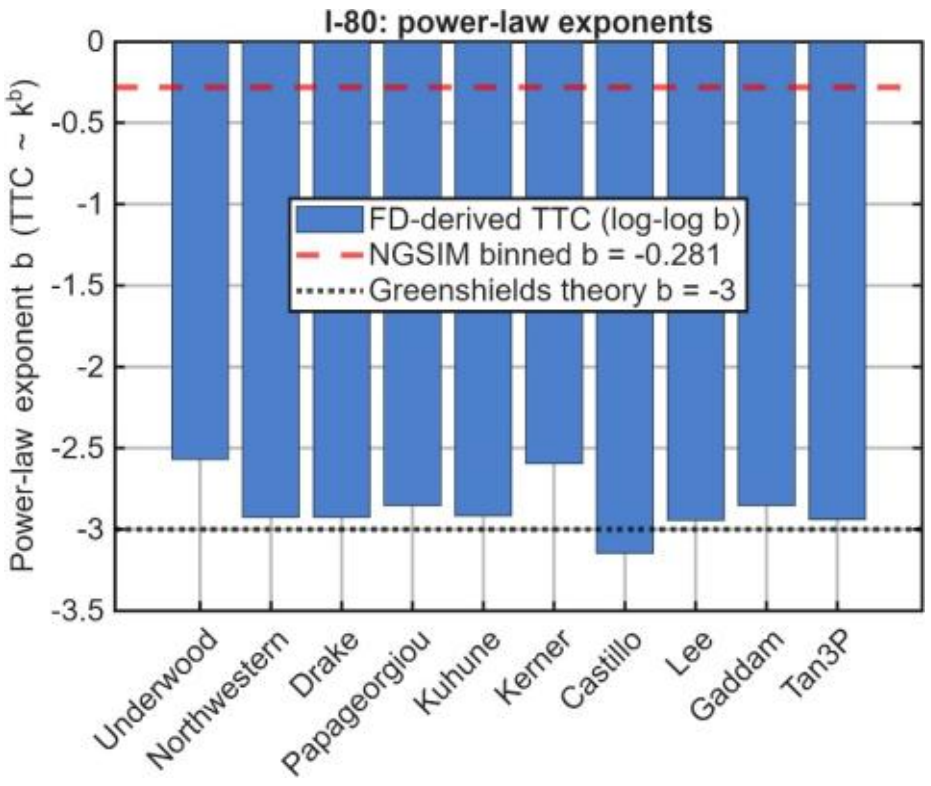

(c)

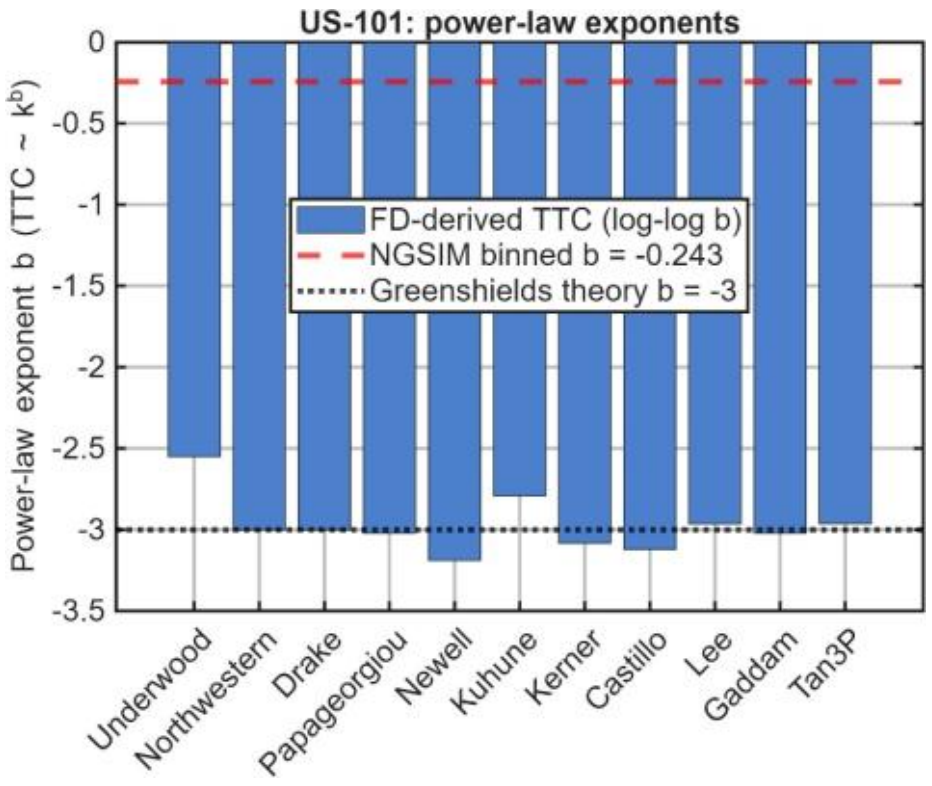

(f)

**Fig. 7.** Power-law structure of FD-derived and observed $TTC$ for I-80 (a–c) and US-101 (d–f). (a, d) FD-derived TTC of the physically valid models on log–log axes, with fitted exponents b, $R^2$ values and the reference slope $b = -3$. (b, e) Binned NGSIM mean TTC (± 95% CI) with power-law and exponential fits, compared with the equilibrium slope $b = -3$. (c, f) FD-derived power-law exponents of the valid models, compared with the NGSIM binned exponent (dashed line) and the Greenshields value $b = -3$ (dotted line).

## 6.5 Gap-acceptance correction factor: form, magnitude and robustness

Fig. 8 shows the gap acceptance factor $G(k) = TTC_{NGSIM}/TTC_{FD}$ (Eq. 38) for I-80 (Fig. 8(a,b)) and US-101 (Fig. 8(c,d)). It's a comparison of the candidate functional forms using Tan3P and the factor obtained with each physically valid model (comparison is also shown in **Table 5**).

**Magnitude and shape.** The empirical factor calculated using Tan3P increases by several orders of magnitude over the range of densities observed (Figs 8(a), 8(c)).

I. **I-80:** G rises from around 0.05 at 3.5 veh/mi, goes through the equilibrium value of $G = 1$ at about 6 veh/mi and exceeds 100 beyond about 20 veh/mi. It levels off at around 300-400 in congestion (median 295).

II. **US-101.** The first bin at 9.3 veh/mi already gives $G \approx 2$. It then climbs to about 100 at 25 veh/mi and approaches 1,000 above 60 veh/mi (median 790).

The very low I-80 values at the lightest densities don't imply that drivers are following any closer than the equilibrium would allow. They're due to $TTC_{FD}$ becoming extremely large as density approaches zero, whilst the observed $TTC$ is capped at 60 seconds. Above that range the observed $TTC$ is well above the equilibrium value and the factor by which it exceeds it increases rapidly with density. In reality drivers maintain margins far above the theoretical minimum and this gap increases as density increases.

**Functional form.** Of the three candidate forms, the generalised power–exponential form describes G(k) best on both freeways:

I. I-80: $G(k) = 4.623 \times 10^{-5} k^{5.936} exp(-0.1484k)$ $R^2 = 0.998$

II. US-101: $G(k) = 2.335 \times 10^{-5} k^{5.522} exp(-0.0844k), R^2 = 0.998$ both on the log scale.

LOO cross-validation confirms the ordering without any doubt. The generalised form gives LOO-RMSE values of 3.56s on I-80 and 2.62s on US-101. The power law gives 173.3s and 51.1s respectively and the exponential form 2551s and 239s. The power law is utterly incapable of capturing the curvature of G(k) at all. It underestimates the factor through the transition zone and overestimates it in the heavy congestion. The exponential form is completely wrong in terms of the shape.

The two terms in the general form play very different roles. The power term is what drives the rapid growth of the safety buffer as density increases and the exponential term is what causes the safety buffer to eventually saturate in the congested state. The fitted curves peak at $k = -B/C$(around 40 veh/mi on I-80 ($G \approx 400$) and around 65 veh/mi on US-101 ($G \approx 1{,}000$)) and then just start to fall off afterwards. Physically the safety buffer that drivers will add to the equilibrium margin increases quite steeply as you go from free flow into the congested state. Once you're in the congested state the observed and equilibrium $TTCs$ both decrease at roughly the same rate so the ratio stops increasing.

Stated as a single power law the factor is $k^{2.869}$ on I-80 and $k^{2.356}$ on US-101. The FD derived exponents over the same density range are -3.150 and -2.599 respectively and these almost exactly cancel the $G(k)$ exponents. The effective exponents of the corrected $TTC$ are therefore -0.281 and -0.243 which are precisely the observed values (Eq. 44). $G(k)$ therefore accounts completely for the difference in slope between equilibrium theory and observation.

**Robustness across models.** Figs 8(b) and 8(d) show $G(k)$ calculated using every valid model. In the transition zone and through into the early congestion (up to about 40 veh/mi on I-80 and 70 veh/mi on US-101) the curves are essentially the same and the shaded region across models in Figs (a) and 8(c) is very narrow. In this region which contains the safety thresholds $G(k)$ is a reflection of driver behaviour rather than the choice of speed-density model.

The curves only really start to part at the highest densities (where there are very few observations to constrain the models). Kühne's factor increases quite dramatically as it becomes increasingly sensitive to speed near jam density, which in turn causes a depression in $TTC_{FD}$. Kerner–Konhäuser's factor on the other hand decreases as its sensitivity effectively vanishes past the transition.

**Transferability: t**he generalised form works just as well on both freeways, the coefficients are quite different though. The maximum factor on US-101 is more than double that on I-80 and the power law exponents differ by about 0.5. The form of the correction is therefore transferable, the parameters just have to be site calibrated.

**Table 5.** Gap-acceptance factor: comparison of functional forms and validation of the corrected TTC (Tan3P).

| | US-101 | I-80 |
| --- | --- | --- |
| *Functional forms: $R^2(\ln G)$ / LOO-RMSE (s)* | | |
| Power law | 0.859 / 51.15 | 0.869 / 173.31 |
| Exponential | 0.612 / 239.44 | 0.571 / 2,551.37 |
| Generalised (selected) | 0.998 / 2.62 | 0.998 / 3.56 |
| Selected G(k) | $2.335 \times 10^{-5}\ k^{5.522}\ e^{(-0.0844k)}$ | $4.623 \times 10^{-5}\ k^{5.936}\ e^{(-0.1484k)}$ |
| Power-law equivalent | $0.0490\ k^{2.356}$ | $0.0094\ k^{2.869}$ |
| *Validation against NGSIM bin means* | | |
| Density bins used | 23 (9.3–90.7 veh/mi) | 24 (3.5–57.3 veh/mi) |
| Uncorrected $TTC_{FD}$: MAE / RMSE (s) | 25.08 / 25.40 | 62.31 / 191.44 |
| Corrected, in-sample: MAE / RMSE (s) | 1.79 / 2.12 | 2.21 / 2.97 |
| Corrected, in-sample: r / $R^2$ | 0.879 / 0.756 | 0.918 / 0.841 |
| Corrected, leave-one-out: MAE / RMSE (s) | 2.16 / 2.62 | 2.63 / 3.56 |
| Corrected, leave-one-out: r / $R^2$ | 0.839 / 0.627 | 0.880 / 0.771 |
| MAE reduction, out-of-sample (%) | 91.4 | 95.8 |

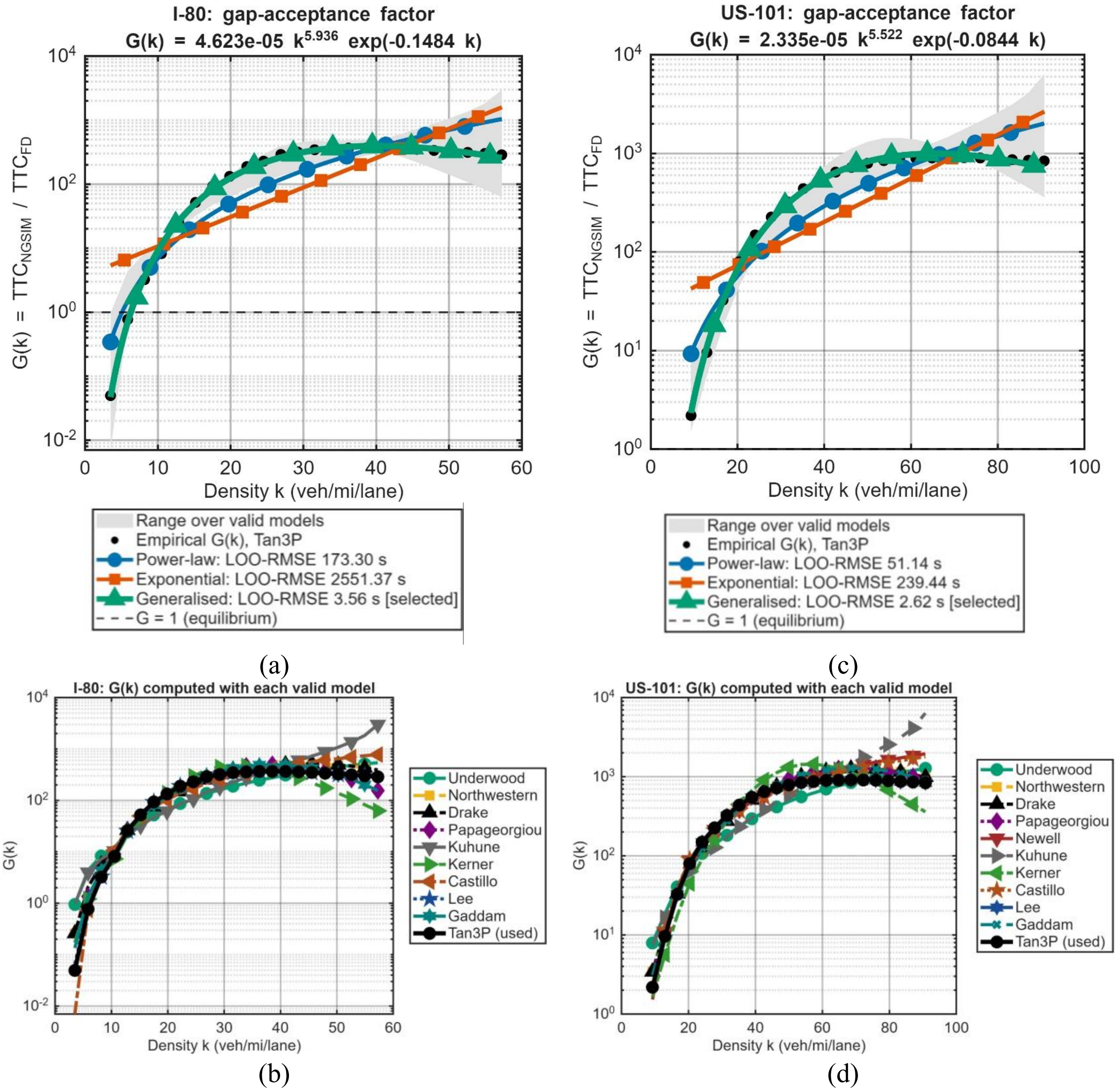

**Fig. 8.** Gap-acceptance factor G(k) = TTC_NGSIM/TTC_FD for I-80 (a, b) and US-101 (c, d). (a, c) Empirical $G(k)$ computed with Tan3P, with the power-law, exponential and generalised fits and their LOO-RMSE values. The shaded band shows the range across the physically valid models, and the dashed line marks $G = 1$ (equilibrium). (b, d) $G(k)$ computed with each physically valid model.

## 6.6 Validation of the corrected TTC against observed trajectories

Fig 9 compares the equilibrium estimate TTC_FD with the corrected estimate $TTC_{real} = TTC_{FD} \times G(k)$ to the NGSIM bin means for I-80 (Fig 9(a,b)) and US-101 (Fig 9(c,d)). **Table 6** summary of the main results for both freeways.

**Performance of the uncorrected estimate**. On its own $TTC_{FD}$ is absolutely nothing like the observed TTC. On both freeways it plummets to below 1s in the region of 15 veh/mi, the observed bin means remain in the 20s and 50s right across the whole density range. In the predicted versus observed plots (Figs 9(b) and 9(d)) the $TTC_{FD}$ points form an almost vertical column. The observed means all lie in a very narrow band between 20 and 50s. The $TTC_{FD}$ points on the other hand span four orders of magnitude: 0.07 to 1000s on I-80 and 0.02 to 15s on US-101.

On I-80 the errors go in both directions. $TTC_{FD}$ overestimates $TTC$ at the low densities (where it becomes massively overestimated) and underestimates it at all other densities. The end result is an $MAE$ of 62.3s and an $RMSE$ of 191.4s. On US-101 (where the first bin is at 9.3 veh/mi) $TTC_{FD}$ underestimates throughout (MAE 25.1s, RMSE 25.4s). The error changes sign with density so again no constant scaling factor could be found to bring the two together. The correction has to be a function of density.

**Performance of the corrected estimate.** Application of $G(k)$ to the estimate gives a curve on I-80 which rises to approximately 47s at 5 veh/mi, drops to around 30s at 15 veh/mi and then levels off near 25s through congestion. This gives both the steep drop at low density and the long plateau of the observed data (Fig. 9(a)). On US-101 it drops from about 35s at 9 veh/mi to about 26s between 35 and 60 veh/mi and then to about 20s at 90 veh/mi, tracking the observed means very closely (Fig. 9(c)). The corrected points in the predicted versus observed plots lie extremely close to the 1:1 line on both freeways.

Quantitatively the out of sample $MAE$ goes from 62.3s to 2.63s on I-80 (a 95.8% reduction) and from 25.1s to 2.16s on US-101 (a 91.4% reduction). The leave one out $R^2$ is 0.771 and 0.627 and the Pearson correlation is 0.880 and 0.839.

The out of sample errors are only very slightly higher than the in sample errors (in sample $MAE$ 2.21s, $r = 0.918$ on I-80 and 1.79s, $r = 0.879$on US-101). It therefore generalises quite nicely to the density bins it wasn't fitted on rather than just fitting the data it was derived from. The corrected curve gives the observed power law exponents exactly ($b_{eff}$ = -0.281 and -0.243) so that does confirm that = does in fact capture the difference in slope between the equilibrium and the observed.

The major residuals are in the transition zone (approx 10 veh/mi on I-80 where one of the bins is way below the curve and approx 20 veh/mi on US-101). Traffic in that range is the least stable and driver behaviour is the most variable so you can't have a smooth function of density that captures all the wiggles. The lower leave-one-out $R^2$on US-101 is due to the much flatter observed profile (leaves very little to explain) rather than any larger errors.

**Range of validity and interpretation:** the dotted segments and the vertical jumps to the 60s cap are the extrapolated densities outside the range used to fit $G(k)$ (approximately 3.5 to 57 veh/mi on I-80 and 9 to 91 veh/mi on US-101). These extrapolated values should not be used.

Within the validated range the corrected $TTC$ is well above the 4s threshold on both freeways. The corrected critical densities are therefore not reached. That's precisely what the data show: only 2-3% of the interactions are below 4s. The corrected model is the expected margin at a given density. The safety critical events are in the tail of the distribution.

The two figures therefore serve rather different purposes. $TTC_{FD}$ is the figure which tells you the density at which the equilibrium safety margin is being consumed. $TTC_{real}$ is the figure which tells you the amount of safety margin that the driver is actually maintaining.

**Table 6.** Summary of the main results for both freeways.

| Quantity | US-101 | I-80 |
| --- | --- | --- |

| Quantity | US-101 | I-80 |
| --- | --- | --- |
| Best physically valid model ($R^2$) | Tan3P (0.877) | Tan3P (0.744) |
| Fitted jam density (veh/mi) | 218.3 | 106.9 |
| k at $TTC_{FD}$= 4 s (95% CI) (veh/mi) | 12.33 (12.30–12.36) | 10.08 (10.06–10.10) |
| k at $TTC_{FD}$= 1.5 s (veh/mi) | 15.27 | 12.32 |
| NGSIM valid $TTC$ records | 1,311,262 | 1,625,718 |
| NGSIM median $TTC$ (s); share < 4 s (%) | 16.77; 2.0 | 14.98; 3.4 |
| FD log–log exponent $b$ (Tan3P) | −2.96 | −2.94 |
| NGSIM binned exponent $b(R^2)$ | −0.243 (0.909) | −0.281 (0.883) |
| Power-law exponent of G(k), $B_G$ | 2.36 | 2.87 |
| Effective exponent of TTC_real, $b_{eff}$ | −0.243 | −0.281 |
| MAE: uncorrected → corrected, out-of-sample (s) | 25.08 → 2.16 | 62.31 → 2.63 |
| MAE reduction (%) | 91.4 | 95.8 |

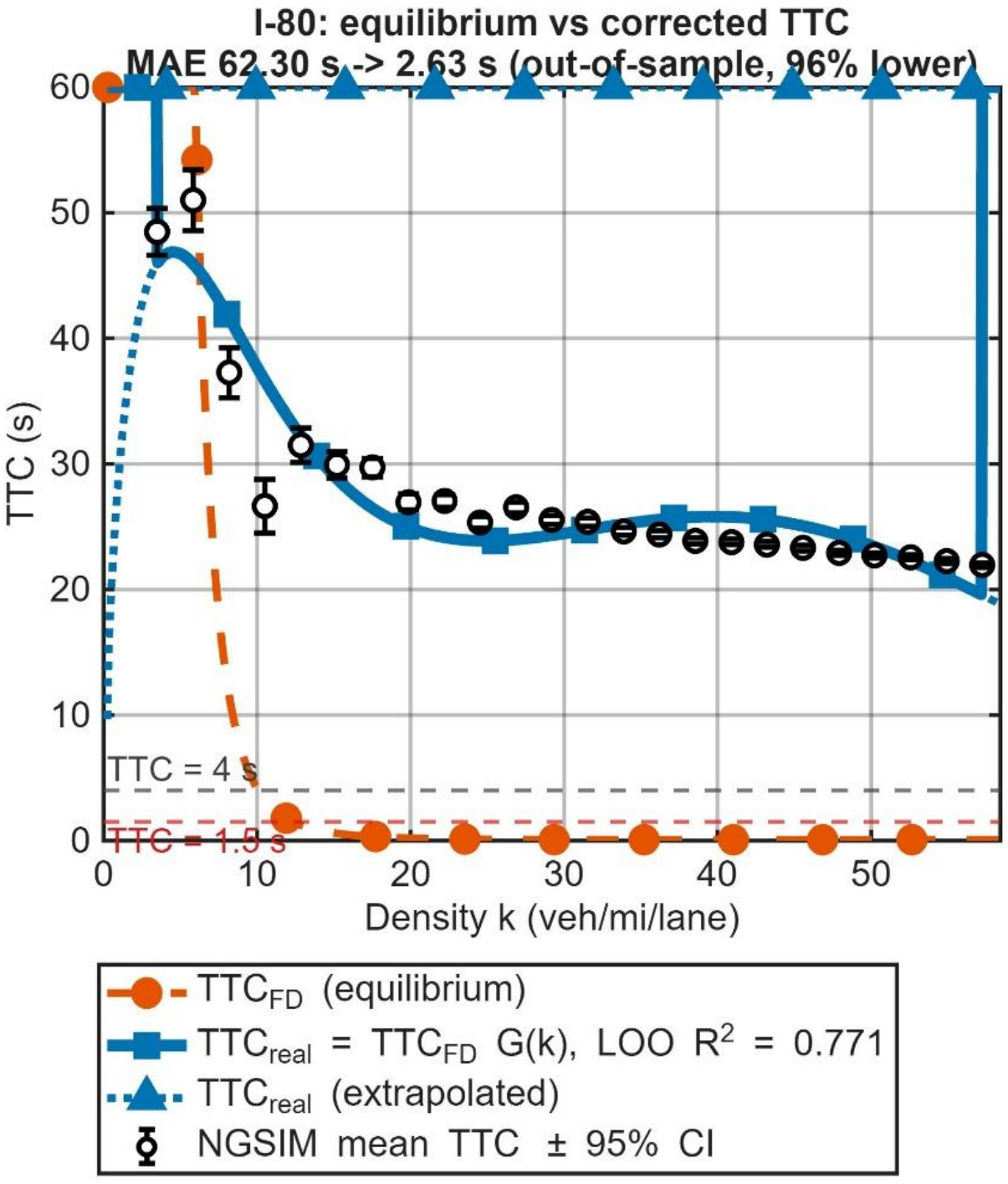

(a)

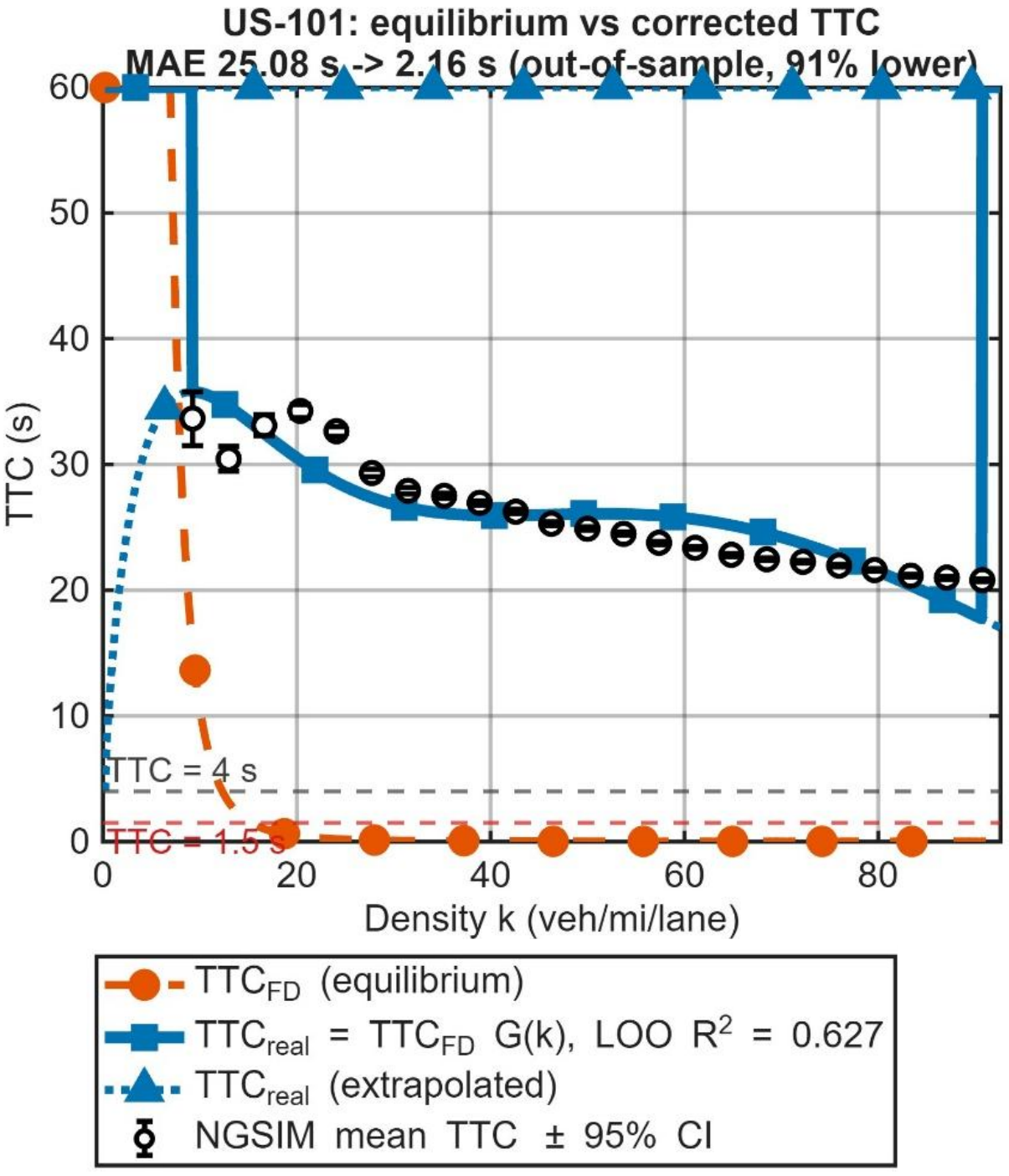

(c)

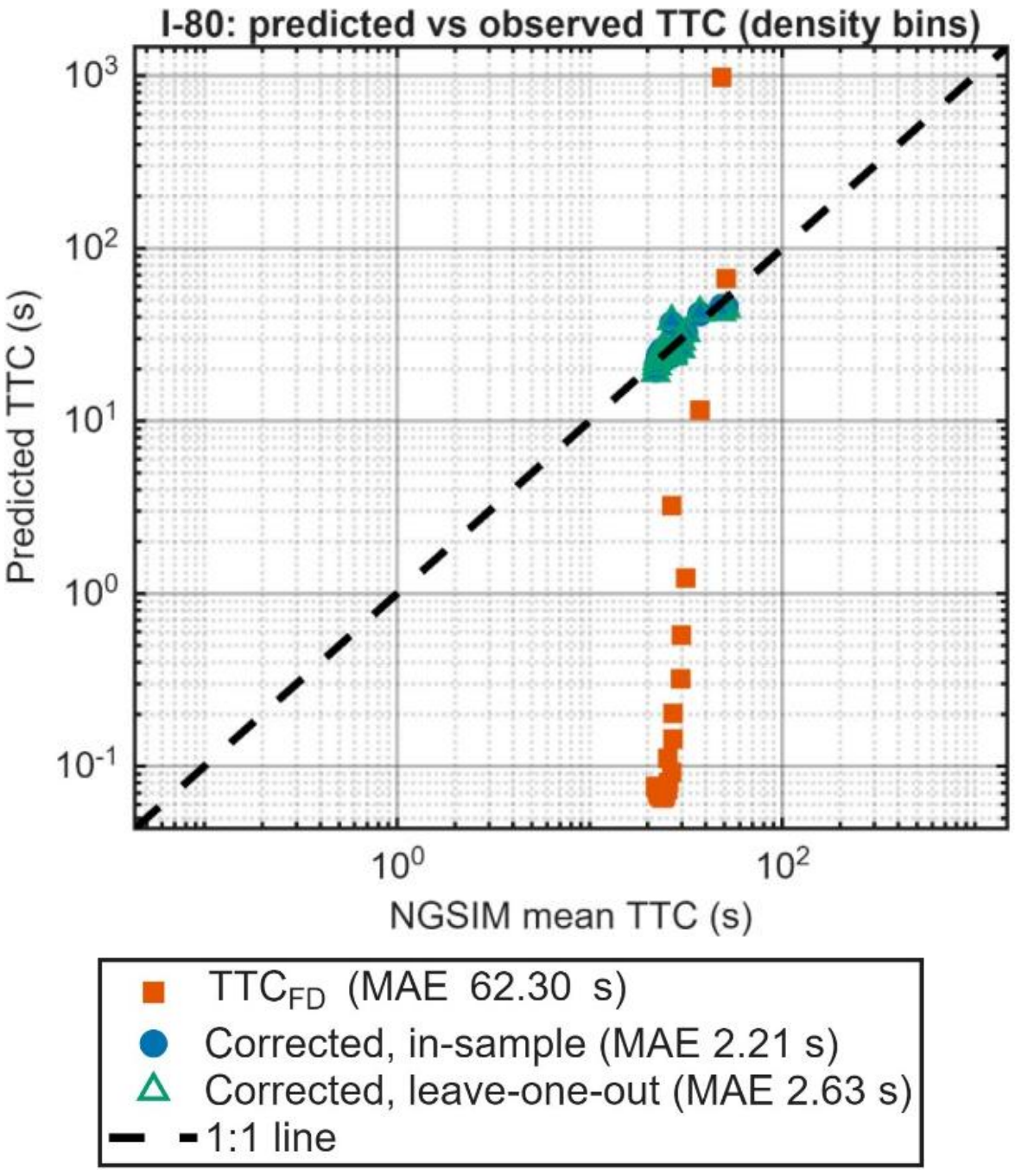

(b)

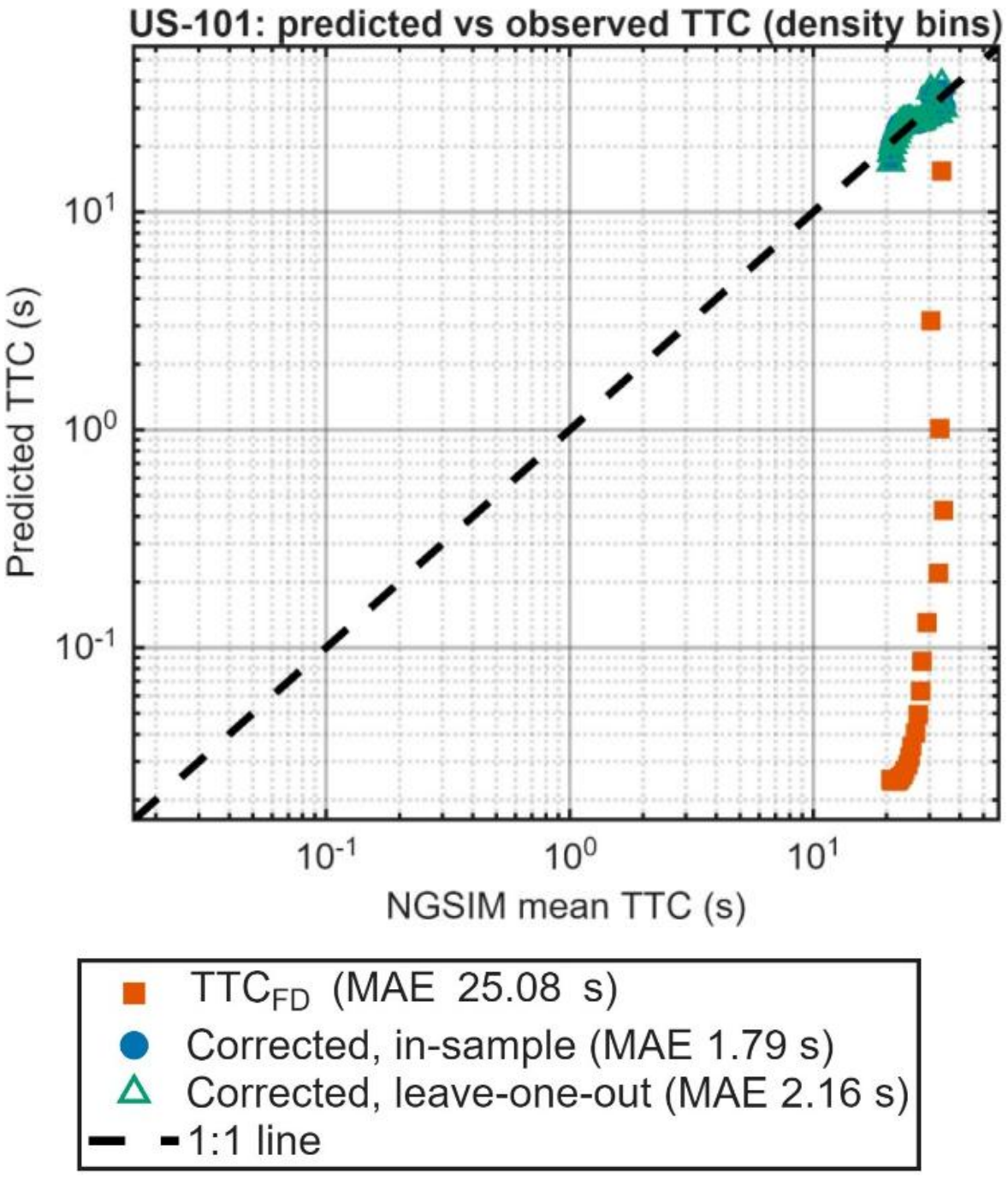

(d)

**Fig. 9.** Validation of the corrected TTC against NGSIM observations for I-80 (a, b) and US-101 (c, d). (a, c) Equilibrium TTC_FD and corrected $TTC_{real} = TTC_{FD} \times G(k)$ against density, compared with NGSIM mean $TTC$ (± 95% CI). Dotted segments show $TTC_{real}$ extrapolated beyond the density range used to fit $G(k)$. (b, d) Predicted against observed $TTC$ for each density bin, for $TTC_{FD}$ and for the corrected estimate (in-sample and leave-one-out), with the 1:1 line.

# 7 Practical Application

Fig. 10 shows how the framework estimates $TTC$ directly from loop detector density. It's a five-step procedure.

*Step 1:* read density $k$ from the detector.

*Step 2:* evaluate the speed sensitivity $|dv/dk|$ of the calibrated, physically valid speed-density model (here Tan3P).

*Step 3:* compute the equilibrium $TTC_{FD}$ from Eq. (19).

*Step 4:* apply the site specific gap acceptance factor $TTC_{real} = TTC_{FD} \times G(k)$, with $G(k) = 4.623x10^{-5}k^{5.936}exp(-0.1484k)$ on I-80 and $G(k) = 2.335x10^{-5}k^{5.522}exp(-0.0844k)$ on US-101.

*Step 5:* compare the result to the 4s and 1.5s thresholds. No trajectory data are required once $G(k)$ has been calibrated.

The two estimates are for different things: $TTC_{FD}$ is a worst-case figure: it's the margin that would remain if every driver were maintaining just the equilibrium spacing. It's in the caution band at 10.1 veh/mi on I-80 and 12.3 veh/mi on US-101 and in the danger band at 12.3 and 15.3 veh/mi respectively. $TTC_{real}$ is the expected margin under real world driving. On both freeways it tracks the NGSIM bin means very closely, going from around 45 to 35 seconds at low density down to around 20 seconds in the heavy congestion and it's always in the safe zone over the range of densities observed.

Average conditions are therefore not dangerous at all even in congestion. The danger arises in the small minority of interactions that fall below the thresholds (around 2-3% of closing pairs below 4s). The FD derived critical densities are the point at which the system has lost its equilibrium safety margin. Above that point conflict free operation is entirely dependent on the drivers' own voluntary buffers and any disturbance (hard braking, sudden lane change etc.) can easily push an individual interaction into the danger zone.

This points to a two-pronged use in traffic management. Crossings of the $TTC_{FD}$ critical densities can act as an early, conservative trigger for proactive measures (e.g. variable speed limits, ramp metering) as they occur prior to both speed breakdown and capacity. $TTC_{real}$ in turn provides an estimate of the expected safety margin for monitoring and evaluating the interventions.

The framework only needs density and a calibrated speed/density relationship in order to be able to be incorporated into macroscopic traffic flow simulation models such as the Cell Transmission Model (CTM) (Daganzo, 1994) or METANET (Messmer and Papageorgiou, 1990). The CTM and METANET type models will go cell by cell along the corridor and time step by time step to produce an estimate of density. You then apply Eqs (19) and (53) to that output to generate space time maps of $TTC_{FD}$ and $TTC_{real}$ from which corridor level safety indicators can be derived (e.g. vehicle miles travelled or the number of cell time steps in which $TTC$ is in the caution or danger range).

Transport planners could use such indicators to provide a consistent macroscopic basis on which to compare the safety performance of different design and operational options. Examples would be lane additions, ramp metering schemes, variable speed limits and work zone configurations. That would be a very useful addition to the standard efficiency metrics (travel time, delay etc) without the requirement for any microscopic simulation or trajectory data.

The integration is simplest in METANET (its speed function is the Papageorgiou model, one of the physically valid models in this study). The standard CTM uses a triangular or trapezoidal fundamental diagram with a constant speed in free flow ($dv/dk = 0$). Eq (19) is undefined in that case so the simulated densities would have to be post-processed with a smooth physically valid speed-density function which had been calibrated for that particular corridor.

Two caveats. $G(k)$ has to be calibrated at each site as the coefficients vary significantly between the two freeways. The corrected estimate is only valid within the density range used to fit $G(k)$ (approx 3.5 to 57 veh/mi on I-80 and 9 to 91 veh/mi on US-101). The sharp jumps at the ends of the $TTC_{real}$ curves in Fig 10 are where the correction is being extrapolated beyond that range and those values should not be used.

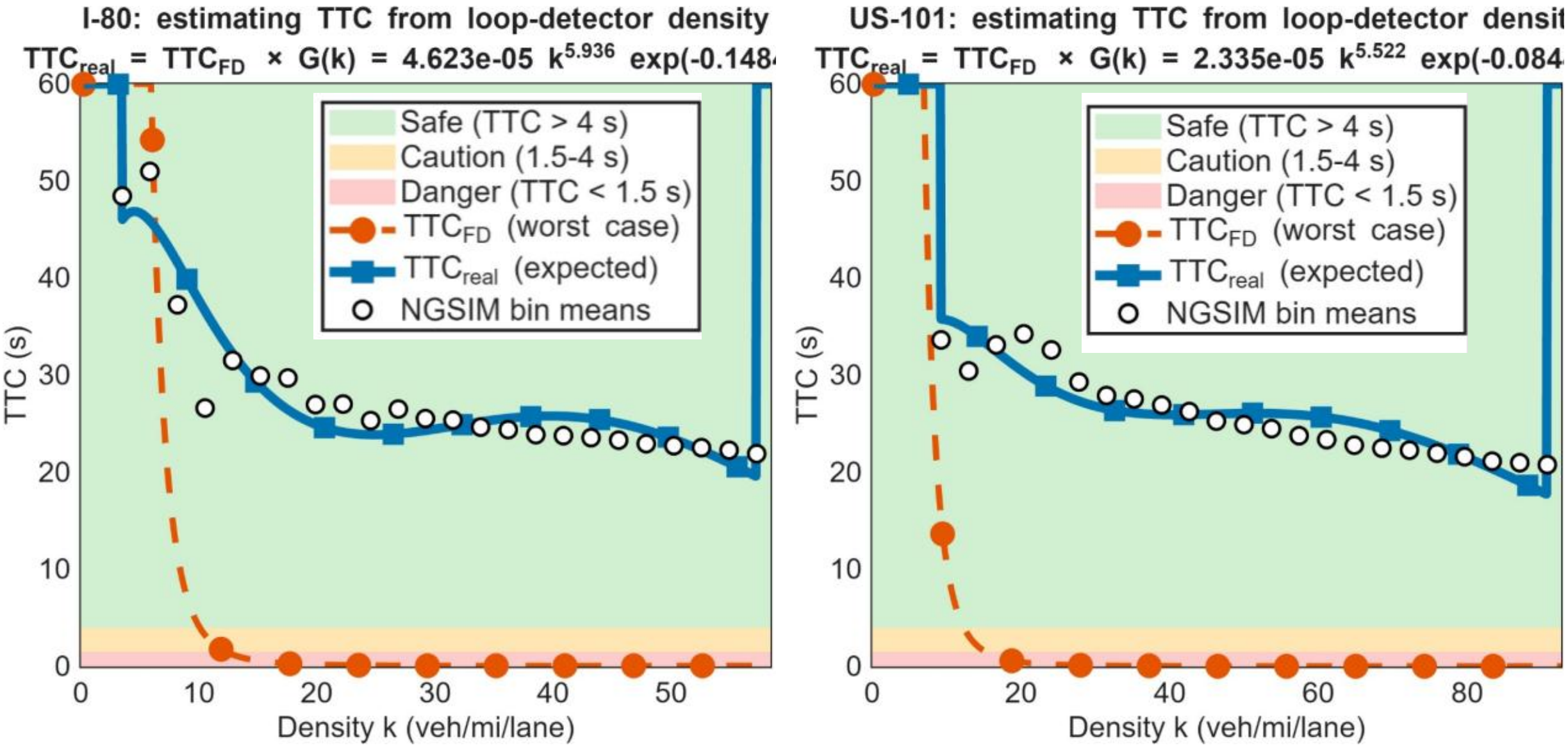

(a) (b)

**Fig. 10.** TTC estimated from loop-detector density for (a) I-80 and (b) US-101: worst-case TTC_FD and expected TTC_real compared with NGSIM bin means, with safe, caution and danger zones.

# 8 Discussion

The results show that the slope of the speed–density relationship carries direct information about rear-end collision risk. Existing work has linked macroscopic traffic states to safety empirically. Golob et al. (2004) related crash patterns to traffic regimes, Kuang and Qu (2015) obtained surrogate measures from simulation, and Mohammadian et al. (2021) mapped speed–density states to conflict exposure using machine learning. The present framework instead derives TTC analytically from the calibrated fundamental diagram. This makes explicit why safety deteriorates with density: the factor $k^3$ shrinks spacing, while the growing speed sensitivity on the approach to capacity increases closing speeds. Because the expression applies to any physically valid speed–density model, it transfers to any freeway where detector data allow such a model to be calibrated.

The FD-derived TTC should be interpreted as an equilibrium lower bound, not as a prediction of individual interactions. On both freeways the observed mean $TTC$ lies far above it. The critical densities, 10.08 veh/mi on I-80 and 12.33 veh/mi on US-101 at $TTC = 4$ s, mark where the margin implied by equilibrium spacing is exhausted. They occur in the accelerating part of the speed decline, before the inflection of the speed–density curve and well before breakdown. This gives the thresholds practical value as early, conservative triggers: they flag a loss of safety reserve that speed-based congestion indicators would detect only later.

The gap-acceptance factor quantifies how far real drivers depart from equilibrium behaviour. The FD-derived exponents (−2.96 on US-101 and −2.94 on I-80 for Tan3P) and the observed exponents (−0.243 and −0.281) differ by about 2.7. $G(k)$ closes this gap almost exactly, so the corrected $TTC$ reproduces the observed exponents. This behaviour is consistent with the stochastic view of the fundamental diagram (Qu et al., 2017). Drivers do not sit on the mean equilibrium curve; they keep spacings that grow relative to equilibrium as density rises. The generalised form also indicates that this buffer grows strongly through the transition and then levels off in congestion, where observed and equilibrium TTC decline at similar relative rates. Because the coefficients differ markedly between the freeways ($B_G = 2.36$ versus 2.87), the form of the correction appears transferable, but its parameters reflect local driver populations and geometry and must be calibrated for each site.

The choice of speed–density model is the dominant source of uncertainty. The bootstrap intervals for the critical density are narrower than 0.1 veh/mi, yet across valid models the 4 s threshold ranges from 9.46 to 13.95 veh/mi on US-101 and from 8.53 to 10.31 veh/mi on I-80. Goodness of fit is an unreliable guide to this choice. Greenshields reaches $R^2 = 0.817$ on US-101 but predicts negative speeds within the data, and 5PL fits best on both freeways but never reaches a jam state. Screening for physical validity is therefore essential. Within the valid set, Tan3P (Haque et al., 2025) offers the best fit on both freeways with physically interpretable parameters.

Several caveats qualify these conclusions.

- **Equilibrium assumption.** The framework assumes steady state, which is least accurate in stop-and-go conditions, precisely where the largest residuals of the corrected model occur.

- **Scope of the trajectory data.** The NGSIM data cover short, congested peak periods. Their local densities, computed from spacing (medians of 90 and 110 veh/mi), are far higher than typical detector densities. $G(k)$ is therefore estimated mainly from congested conditions and is valid only within the density range of the bins used to fit it.

- **Functional form of observed TTC.** On US-101 the exponential form fits the binned observed TTC slightly better than the power law ($R^2 = 0.942$ versus 0.909). Over the roughly one decade of density observed there, the two forms are difficult to distinguish.

- **Expected margin versus tail risk.** The corrected $TTC$ stays above 4 s throughout the observed range. It describes the expected margin, whereas the safety-relevant events are the 2.0% (US-101) and 3.4% (I-80) of interactions in the tail. Extending the framework to model the full TTC distribution at each density, rather than only its mean, is a natural next step.

# 9 Conclusions

This study shows that time-to-collision ($TTC$), the principal surrogate safety measure in traffic engineering, can be derived analytically from the macroscopic speed–density fundamental diagram and corrected for real driver behaviour, so that it can be estimated from loop-detector density without trajectory data. The equilibrium expression $TTC_{FD}(k) = 3600/(k^3|dv/dk|)$ applies to any physically valid speed–density model, but it represents a lower bound, because drivers keep safety margins well above the equilibrium minimum. The density-dependent gap-acceptance factor G(k) of Eq. (43) accounts for this difference.

Four main findings emerge. First, physical validity screening is essential. Only 11 of the 17 calibrated models on US-101 and 10 on I-80 behave correctly at their boundaries, as a well-defined TTC requires. The best-fitting model, 5PL, must be discarded because it never reaches a jam state. Among the valid models, Tan3P fits best on both freeways. Second, FD-derived TTC follows a power law in density with exponents between about −2.6 and −3.2, close to the Greenshields value of −3. Observed TTC, once averaged by density, follows a far shallower power law, with exponents of −0.281 on I-80 and −0.243 on US-101. The difference between the two exponents measures the gap-acceptance buffer that drivers maintain. Third, $G(k)$ is captured accurately by a generalised power–exponential form. This form outperforms both the simple power law and the exponential form under leave-one-out cross-validation, and it is consistent across speed–density models over the density range that contains the safety thresholds. Correcting $TTC_{FD}$ with $G(k)$ reduces the out-of-sample error against NGSIM observations by 95.8% on I-80 and 91.4% on US-101, and it reproduces the observed power-law exponents exactly. Fourth, the FD-derived $TTC$ falls below 4 s at 10.08 veh/mi on I-80 and 12.33 veh/mi on US-101, corresponding to flows of about 640 and 830 veh/h per lane. It falls below 1.5 s at 12.32 and 15.27 veh/mi. Bootstrap confidence intervals for the 4 s thresholds are narrower than 0.1 veh/mi, so the choice of speed–density model is a far larger source of uncertainty than sampling variability. On both freeways safety-critical following therefore begins well before capacity is reached. The corrected $TTC$, which represents the expected margin, stays above 4 s throughout the observed range. The FD-derived thresholds should accordingly be read as the densities at which the equilibrium safety margin is exhausted, beyond which conflict-free operation depends on drivers' voluntary buffers.

The framework has limitations. It assumes steady-state equilibrium, an approximation that becomes less accurate in stop-and-go traffic and other transient conditions. The $G(k)$ parameters differ markedly between the two freeways, so the functional form transfers between sites but its coefficients must be calibrated locally. The trajectory data used to estimate $G(k)$ were recorded during peak-period congestion on short freeway sections, and the correction is valid only within the density range used to fit it. Future work should calibrate $G(k)$ at additional sites and across a wider range of traffic regimes. It should also update the correction in real time from streaming detector and probe-vehicle data and incorporate the corrected $TTC$ into traffic management strategies such as variable speed limits and ramp metering. Finally, it should examine whether the same analytical approach extends to other surrogate measures, such as the proportion of stopping distance, which Mohammadian et al. (2021) found to describe macroscopic safety more completely than event-based measures.

# 10 Declaration of competing interest

The authors declare that they have no known competing financial interests or personal relationships that could have appeared to influence the work reported in this paper.

# 11 Data availability

The microscopic NGSIM trajectory data are publicly available from the US Department of Transportation. (https://data.transportation.gov/stories/s/Next-Generation-Simulation-NGSIM-Open-Data/i5zb-xe34/ ). The corresponding macroscopic aggregated traffic data used in this study were obtained from the California Department of Transportation (Caltrans) Performance Measurement System (PeMS) (https://dot.ca.gov/programs/traffic-operations/mpr/pems-source ).